\documentclass[
  aps,
  prmaterials,     % Sets layout for Physical Review Materials
  reprint,         % Clean 2-column camera-ready layout
  amsmath,amssymb, % Core math
  amsfonts
]{revtex4-2}

\usepackage[T1]{fontenc}
\usepackage[utf8]{inputenc}
\usepackage{graphicx}
\usepackage{siunitx}
\graphicspath{{figures/}} 
\usepackage{float}
\usepackage[version = 4]{mhchem} % Safe to keep for chemical formulas like \ce{AlN}
\usepackage{xcolor}
\usepackage{bm}                  % Bold math characters
\usepackage{enumerate}
\usepackage{booktabs}
\usepackage{tabularx}
\usepackage{makecell}
\usepackage{threeparttable}
\usepackage{multirow}

\usepackage[caption=false]{subfig} 

\usepackage{hyperref}
\hypersetup{
  pdftitle={Electronic Screening, Interfacial Bond Softening, and Thermal Transport},
  pdfauthor={Raid Mohammed; William T. Reynolds Jr.; Michael R. von Spakovsky},
  colorlinks=true,
  citecolor=blue,
  linkcolor=blue,
  urlcolor=blue
}

\begin{document}

\title{Electronic Screening, Interfacial Bond Softening, and Thermal Transport in Al(111)/AlN(0001) and SiC(111)/AlN(0001) Heterostructures}

\author{Raid Mohammed}
\email{raidmohammed@vt.edu}
\affiliation{Department of Mechanical Engineering, Virginia Tech, Blacksburg, Virginia, USA 24060}

\author{William T. Reynolds Jr.}
\affiliation{Department of Materials Science and Engineering, Virginia Tech, Blacksburg, Virginia, USA 24060}

\author{Michael R. von Spakovsky}
\affiliation{Department of Mechanical Engineering, Virginia Tech, Blacksburg, Virginia, USA 24060}

\begin{abstract}
Interfacial thermal transport limits the reliability of high-power wide-bandgap microelectronics.  Research traditionally focused on two distinct types of microelectronic interfaces: boundaries between metal-semiconductor layers and semiconductor-semiconductor layers. This study presents a mechanistic deconstruction of the heat flow path by isolating the role of the local electronic environment in mediating vibrational transport. Using a ``Structurally Analogous'' interface approach, we evaluated cross-plane bonding environments across two distinct heterostructures: epitaxial Al(111)$\parallel$AlN(0001) and 3C--SiC(111) $\parallel$ AlN (0001), while holding the structural variables constant. First-principles calculations show that the metallic side of the first heterostructure produces a charge spillover ($\Delta Q = 0.19$~$e$) and a significant dipole moment ($\mu = 16.8$~Debye) at the interface. This delocalized environment screens the interatomic potential, inducing a $23\%$ softening in orbital binding energy as characterized by values of integrated crystal orbital Hamiltonian populations, $|\text{iCOHP}|$, that results in a large $81\%$ reduction in the mechanical vertical spring stiffness ($K_{zz} = 0.10$ vs. $0.54\mathrm{~eV/\text{\AA}^2}$). This reduction opens a distinct intermediate spectral transmission gap from $45.5$ to $86.9$ meV  ($11$ to $21$~THz), cutting the phonon spectral overlap in half (from $0.63$ to $0.30$) and causing a macroscopic Landauer thermal conductance penalty of $99.3\mathrm{~MW~m^{-2}~K^{-1}}$ ($34.5\%$). The interfacial bond--coupling constant, $\alpha = K_{zz} / |\text{iCOHP}|$, is introduced to combine electronic and vibrational effects, It reveals limitations of classical continuum models by demonstrating that significant thermal performance can occur even when the relative  atomic mass difference across the boundary is negligible ($\Delta m_{\mathrm{Si-Al}} \approx 4\%$). This work establishes a predictive, quantum-chemical framework for nanoscale thermal boundary management, and the findings reveal that electronic screening acts as a key upstream factor governing interfacial bond stiffness, phonon transmission, and thermal boundary conductance.

\end{abstract}

\maketitle % This generates the front page layout natively

\section*{Keywords}

Electronic screening; Interfacial bond-coupling constant; Electronic bond softening; Thermal boundary conductance (TBC); Structurally Analogous Interface Approach; Electrostatic polarization; Wide-band-gap microelectronics; AlN interfaces.

\section{Introduction}\label{sec:intro}

Thermal transport across solid-solid interfaces remains one of the most persistent bottlenecks limiting the performance, reliability, and operational lifetime of next-generation wide-band-gap and ultra-wide-band-gap microelectronics. Although the foundational physics of interfacial heat flow traces back to early formulations of thermal boundary resistance~\cite{stonerKapitzaConductanceHeat1993}, modern high-power devices demand a more nuanced understanding. In these systems, electron-phonon coupling, interfacial electronic structure, and metal-semiconductor transport pathways  dictate thermal performance~\cite{joStructuralMeasurementElectronphonon2022}. Parallel advances in engineered interlayers have demonstrated that thermal boundary conductance can be enhanced through targeted structural design~\cite{liEnhancedThermalBoundary2024}, reinforcing a growing consensus: interfacial heat flow is not a fixed material constant but an emergent property of the local structural and electronic environment~\cite{adnanThermalBoundaryConductance2024}.

Despite this progress, it remains difficult to decouple interface chemistry from interface structure effects on thermal conductance. Changing the material on one side of an interface generally changes the chemistry and the structure together. What is missing is a direct comparison between two interfaces with the same structure but with different types of chemical bonding.

The largely independent approaches to investigating thermal conductance of interfaces exacerbates this gap~\cite{stonerKapitzaConductanceHeat1993,swartzThermalBoundaryResistance1989}. Semiconductor-semiconductor interfaces are typically analyzed through a structural lens focusing on lattice vibrations, acoustic impedance, and phonon spectral matching. Within this domain, exceptionally high thermal boundary conductance ($G$) has been reported across directly bonded heterogeneous systems~\cite{muHighThermalBoundary2019}, enabled by advanced manufacturing techniques such as surface-activated bonding and plasma-assisted wafer bonding~\cite{chengPerspectivethermalconductance2022}. Research in this space emphasizes the significant thermal degradations caused by structural disorder, amorphous interlayers, and point-defect complexes such as $V_{\mathrm{Al}} + O_{\mathrm{N}}$~\cite{sekerbayevEnhancedInterfacialThermal2025,fengCriticalReviewThermal2023}. Consequently, semiconductor-semiconductor studies rely heavily on harmonic lattice dynamics, molecular dynamics, and atomistic Green's functions, describing thermal resistance exclusively through phonon-phonon scattering and spectral mismatch.

Metal-semiconductor interfaces, by contrast, introduce highly mobile electronic carriers that require transport models extending beyond acoustic or diffuse mismatch approximations~\cite{luMetalDielectricThermal2016}. Here, energy transfer involves competing heat-carrier interactions: a free-electron gas in the metal deposits energy near the interface before phonons transmit it across the boundary~\cite{liInelasticphonontransport2022}. Studies in this domain probe epitaxial metal-dielectric planes~\cite{kohThermalBoundaryConductance2020}, dielectric thin-film constraints~\cite{lambropoulosThermalConductivityDielectric1989}, and spectral phonon transmission accumulations~\cite{cheaitoThermalBoundaryConductance2015}. These interactions are simulated with a phenomenological two-temperature model that tracks non-equilibrium energy exchange between delocalized electrons and lattice vibrations via a macroscopic electron-phonon coupling coefficient ($G_{ep}$)~\cite{allenTheorythermalrelaxation1987}. However, because the two-temperature model treats electrons and phonons as independent subsystems connected by a constant coupling factor, it remains blind to the local quantum-chemical environment. These approaches rarely connect macroscopic observations to the underlying bonding landscape, overlooking how the delocalized electronic sea actively reshapes atomic interactions.

Classical continuum theories such as the acoustic mismatch model (AMM) and diffuse mismatch model (DMM)~\cite{swartzThermalBoundaryResistance1989} treat materials as isotropic elastic media and compute transmission coefficients solely from bulk constants. This simplification leads to an interesting observation: silicon (Si) and aluminum (Al) differ in atomic mass by nearly 4\%, yet real interfaces exhibit thermal boundary conductance differences exceeding $150~\mathrm{MW\,m^{-2}K^{-1}}$. Early electronic-structure studies revealed the highly localized nature of bonding across semiconductor interfaces such as SiC/AlN~\cite{lambrechtElectronicStructureBonding1991}, but classical models overlook these effects, relying instead on macroscopic parameters to describe electron-phonon coupling~\cite{majumdarRoleElectronPhonon2004} or phonon spectral accumulation~\cite{cheaitoThermalBoundaryConductance2015}.

Recent atomistic modeling has begun to expose the significant influence of local chemical bonding on interfacial heat transport~\cite{losegoEffectsChemicalBonding2012}. These frameworks identify dominant variables in metal-dielectric systems~\cite{hopkinsThermalTransportSolid2013}, quantify penalties from interfacial mixing~\cite{hopkinsInfluenceInterfacialMixing2008}, and map phonon transmissivity across interfaces with varying degrees of order~\cite{zhangImpactbondingenergy2019,obrienBondinginducedthermalconductance2013,hopkinsThermalTransportSolid2013}. However, they remain largely descriptive: they reveal correlations but do not provide a prescriptive, quantitative link between quantum-chemical bond populations and real-space lattice dynamics~\cite{dronskowskiCrystalorbitalHamilton1993}. There is a need for a framework capable of explaining how electronic environments reshape vibrational transport.

% MOVE.
% reduce this next paragraph 

A major challenge in establishing causality is that modifications to interface chemistry typically alter both the structural configuration and bonding environment simultaneously. Consequently, isolating the independent role of the electronic environment remains difficult. To overcome this barrier, we formalize and implement a \emph{controlled Structurally-Analogous-interface design} approach --- a computational paradigm designed to isolate the local electronic environment as an independent variable. Under this framework, a common interfacial plane is maintained between two structurally analogous systems, effectively fixing the structural, geometric, and mass characteristics so as to explore the influence of the underlying electronic nature of the bonding network. Specifically, by comparing epitaxial $\text{Al}(111) \parallel \text{AlN}(0001)$ with $\text{3C--SiC}(111) \parallel \text{AlN}(0001)$, the nitrogen-terminated $\text{AlN}(0001)$ surface is held fixed, while varying only the adjacent side --- from a localized covalent semiconductor ($\text{3C--SiC}$) to a delocalized metal ($\text{Al}$). This design minimizes several important structural confounding variables, including differences in cross-plane atomic mass and epitaxial geometry, thereby enabling a more direct assessment of the influence of the surrounding electronic bath.

The paper is organized as follows. Section \ref{sec:comp-details} discusses the construction and optimization of the SiC--AlN and Al--AlN heterostructures, while Section \ref{sec:computational} presents the computational procedure for determining the electron and phonon densities of states and provides details of the interfacial bonding, charge density, electrostatic potential and dipole moment, and phonon spectral overlap analyses. The interfacial force constant and bond--coupling constants are then introduced and the interfacial thermal conductance discussed. Section \ref{sec:discussion} follows with a presentation and discussion of results after which Section \ref{sec:conclusions} provides some final conclusions.

\section{Construction and Optimization of SiC--AlN and Al--AlN Heterostructures}\label{sec:comp-details}

\begin{figure*}[t!]
    \centering
    \begin{minipage}{0.48\textwidth}
        \centering
        \includegraphics[width=\textwidth]{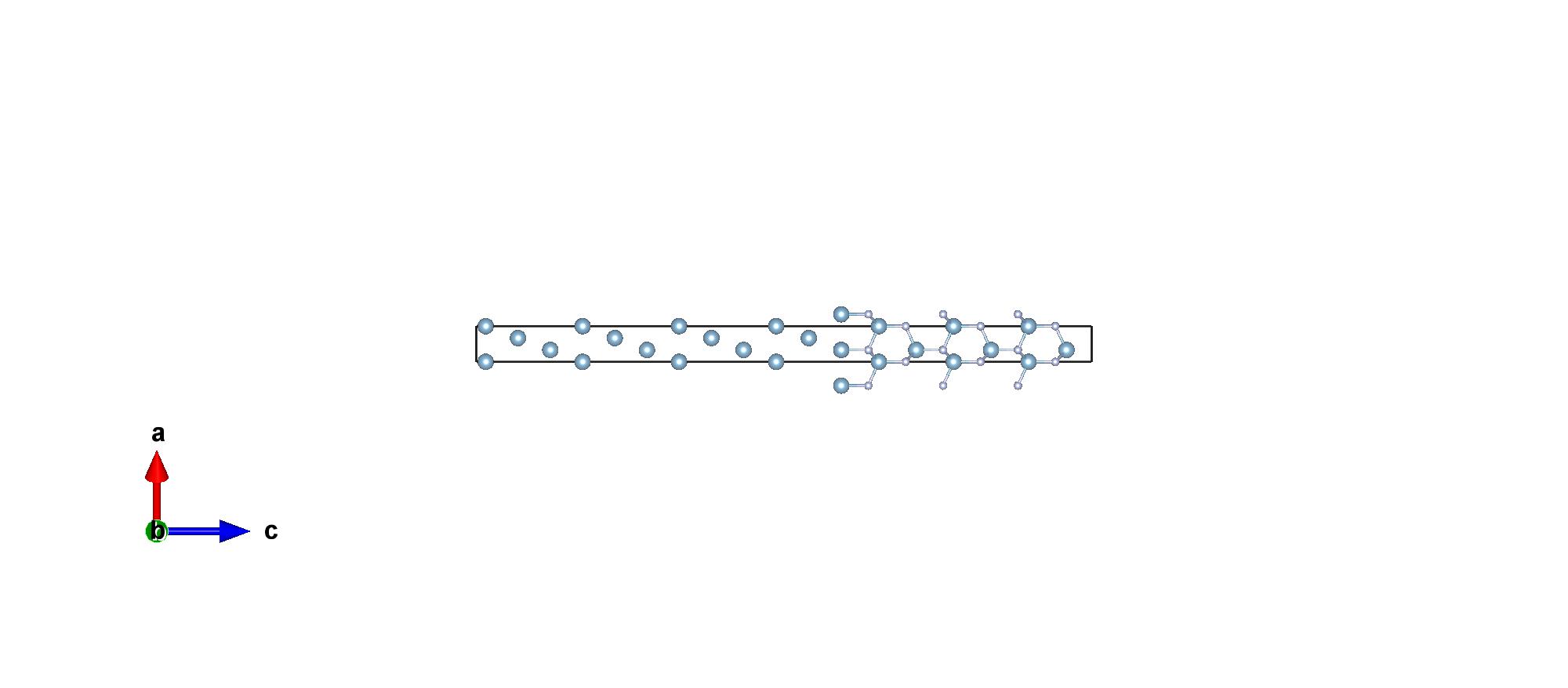}
        \caption{Optimized supercell of the Al--AlN heterostructure.}
        \label{fig:al_aln_interface}
    \end{minipage}
    \hfill
    \begin{minipage}{0.48\textwidth}
        \centering
        \includegraphics[width=\textwidth]{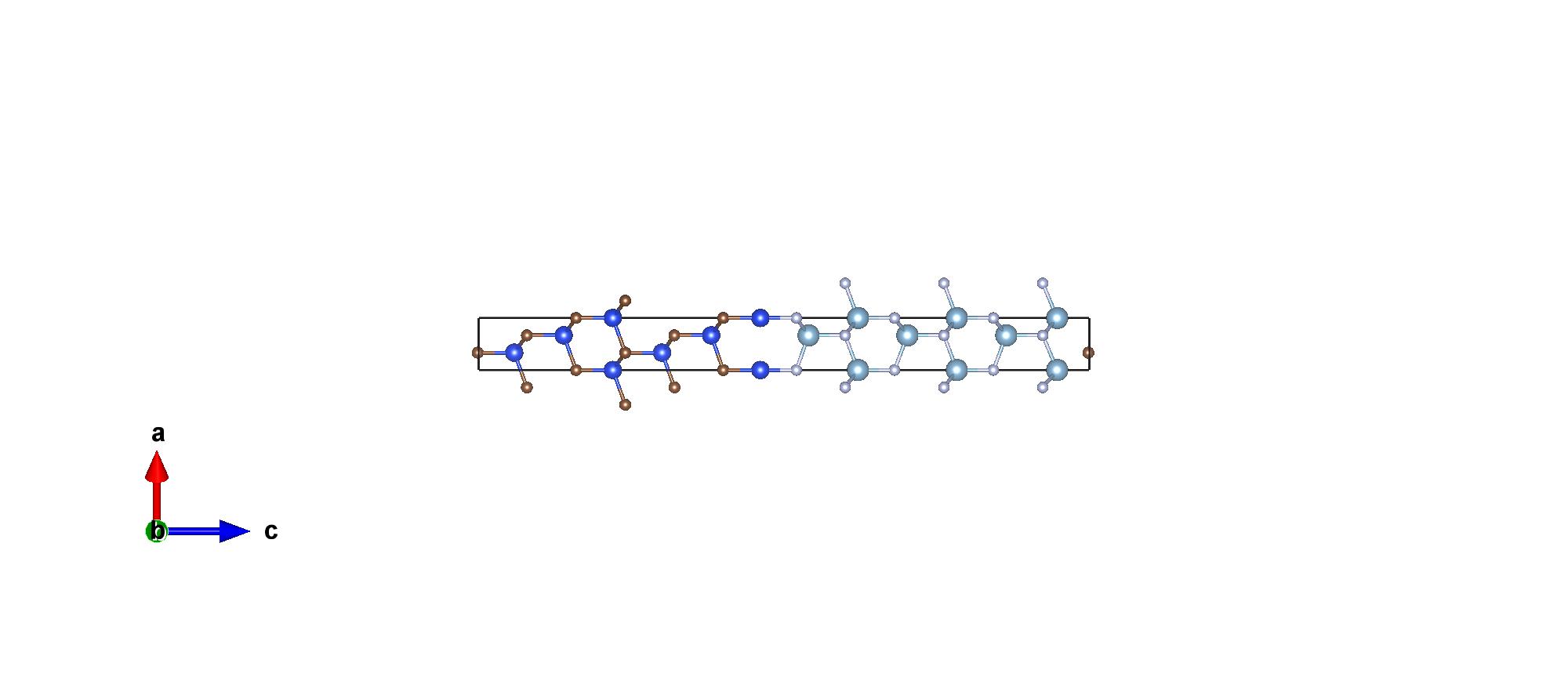}
        \caption{Optimized supercell of the SiC--AlN heterostructure.}
        \label{fig:sic_aln_interface}
    \end{minipage}
\end{figure*}

The DFT calculations that form the basis of this work employ two types of simulation cells which are designated here as ``slabs'' and as ``heterostructures.''  A slab is a DFT supercell of one material (Al, AlN, or SiC). Each slab is made up of multiple crystallographic unit cells in a carefully selected orientation. The slab is meant to approximate the electronic and vibrational properties of a bulk material (an infinite, perfect crystal).  A heterostructure is a periodic supercell composed of slabs of two different materials (for example, Al:AlN or AlN:3C--SiC). The orientations of the slab supercells are chosen to represent the orientations of the component crystals of the two heterostructures of this study shown in Figures~\ref{fig:al_aln_interface} and \ref{fig:sic_aln_interface}. 

Figure~\ref{fig:al_aln_interface} places the (111) plane of metallic aluminum (face-centered cubic structure) parallel to the (0001) plane of AlN (hexagonal wurtzite structure) with the interface plane perpendicular to the crystallographic ``$c$'' axis indicated in the figure. The unit cells of the crystals that make up the two sides of the  heterostructure are chosen such that, in both phases, $a$ and $b$ are lattice vectors that connect nearest-neighbor sites in a plane parallel to the interface (in-plane lattice constants), and $c$ is a basis vector perpendicular to the interface plane. The other heterostructure, Figure~\ref{fig:sic_aln_interface}, pairs the (111) plane of SiC ($\beta$ or 3C structure) with the (0001) AlN plane (again, the interface plane is perpendicular to the crystallographic ``$c$'' axis). Prior first-principles studies have shown that Al--N and Si--N terminations used in these two heterostructures are the thermodynamically preferred bonding configurations at AlN-- and SiC--based nitride interfaces~\cite{lambrechtElectronicStructureBonding1991}. The AlN phase of both heterostructures is terminated by a nitrogen plane. This plane bonds to metallic aluminum in Figure~\ref{fig:al_aln_interface} and to a terminating Si plane in Figure~\ref{fig:sic_aln_interface}.  The common nitrogen plane makes it possible to probe how the adjacent electronic structure and bonding environment affects vibrational energy transport. The optimized Al(111)\,$\|$\,AlN(0001) interface of Figure~\ref{fig:al_aln_interface} reflects Al--N bonding across the interface, while the optimized 3C--SiC(111)\,$\|$\,AlN(0001) interface of  Figure~\ref{fig:sic_aln_interface} has Si--N bonding across the interface. These two interfaces, therefore, preserve the same nitrogen-terminated AlN(0001) surface but ``flip'' the opposing bonding partner from metallic Al to covalent SiC, enabling a controlled comparison of how the surrounding electronic environment modifies the stiffness of the interfacial M--N bond (M = Al or Si).

% ROW 1: Heterostructures side-by-side

The Al(111) surface is the close-packed termination of face-centered cubic aluminum, exhibiting hexagonal symmetry and high atomic coordination and has been extensively characterized through both experiment and DFT~\cite{fangGermaneneGrowthAl1112018,borgExperimentaltheoreticalsurface2004}. In contrast, AlN(0001) is the polar surface of the wurtzite structure where the intrinsic polarity and stacking sequence lead to either Al- or N-termination depending on growth conditions and chemical potential~\cite{miaoReconstructionsoriginsurface2009,liuResearchStabilityDifferent2024,wrightElasticpropertieszincblende1997}. The 3C--SiC(111) surface exposes a hexagonal bilayer stacking analogous to wurtzite but with strong directional Si--C covalent bonding, and its structural and electronic properties have been well documented in both experimental and theoretical studies~\cite{laviathinfilmbulk2018,hernandezStudysurfacedefects2003,yangRobustSiCcoated2026}. Together, these materials span metallic %ionic, 
and covalent bonding regimes, enabling a systematic investigation of how the local electronic bath influences interfacial stiffness and phonon transmission.

A central challenge in constructing these interfaces is the lattice mismatch between the constituent materials. Experimental and DFT studies report an in-plane lattice constant of approximately 2.86\,\AA{} for Al(111)~\cite{erwinEpitaxialInterfacesCrystallographically2011}, while AlN(0001) and 3C--SiC(111) exhibit in-plane lattice constants near 3.11\,\AA{} and 3.08\,\AA{}, respectively~\cite{stockmeierlatticeparameterssilicon2009}. Directly forcing one bulk lattice to fully match the other would introduce unphysical biaxial strains exceeding 5--8\%, which is known to distort interfacial bonding, modify phonon spectra, and artificially alter thermal transport~\cite{xiaStraincontrolledthermal2024, wangeffectbiaxialstrain2025}. 

To avoid these artifacts and establish structural compatibility at the interface, a strain-sharing strategy is adopted. The conventional cubic unit cells of metallic Al (bulk $a_{\text{cubic}} = 4.05$\,\AA{}) and 3C--SiC (bulk $a_{\text{cubic}} = 4.36$\,\AA{}) were transformed into a hexagonal setting with a (111) plane orthogonal to the $c$ axis and parallel to the interface plane. This geometric transformation yields in-plane hexagonal lattice constants of $a_{\text{hex}} = b_{\text{hex}} = a_{\text{cubic}}/\sqrt{2}$, which correspond to $\approx 2.86$\,\AA{} for Al(111) and $\approx 3.08$\,\AA{} for 3C--SiC(111). These transformed crystallographic constants serve as the physical baseline for the models and directly match the non-Cartesian hexagonal motif of the wurtzite $\text{AlN}(0001)$ basal plane.

Using these hexagonal unit cells, the final heterostructure simulation cells were constructed under full three-dimensional periodic boundary conditions. During geometric relaxation, the shape and volume of the simulation box were kept fixed (via the VASP \texttt{ISIF = 2} tag) to lock the designated strain profiles, allowing only the internal ionic positions to fully relax. The optimized in-plane supercell lattice constants are $a = b = \text{2.86}\,\text{\AA}$ for $\text{Al}(111) \parallel \text{AlN}(0001)$ and $a = b = \text{3.08}\,\text{\AA}$ for $\text{3C--SiC}(111) \parallel \text{AlN}(0001)$. The corresponding out-of-plane DFT supercell dimensions are $c = 42.8$\,\AA{} and $c = 31.3$\,\AA{}, respectively. These large $c$ values define the total vertical period of the simulation box along the stacking axis, which encompasses the multi-layer atomic slabs, the interface regions, and the necessary interfacial spacing. These values confirm that the strain-sharing procedure produces a physically meaningful hexagonal atomic motif in the interface planes.

\begin{figure*}[t!]
    \centering
    \begin{minipage}{0.34\textwidth}
        \centering
        \includegraphics[width=\textwidth]{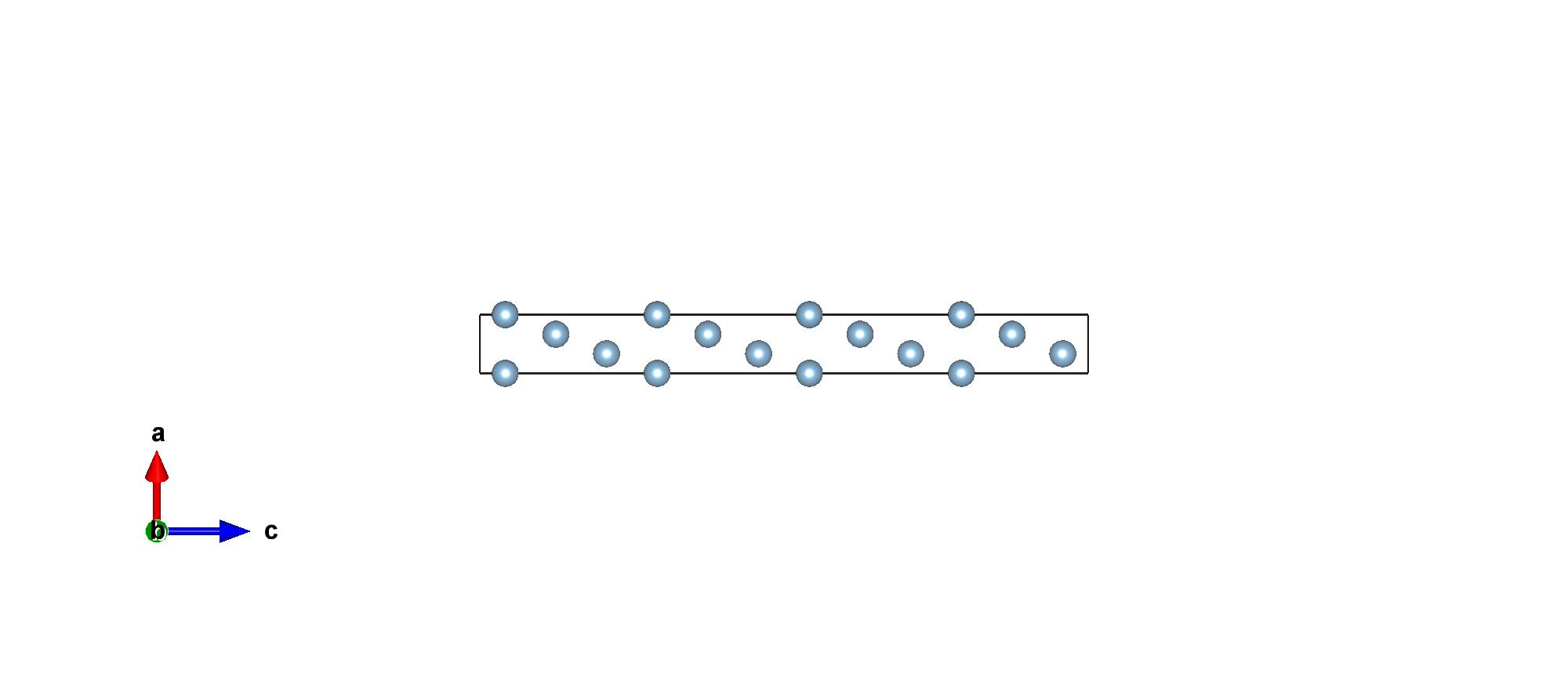}
        \caption{Optimized standalone multi-layer atomic slab of metallic Al(111).}
        \label{fig:al_slab}
    \end{minipage}
    \hfill
    \begin{minipage}{0.32\textwidth}
        \centering
        \includegraphics[width=\textwidth]{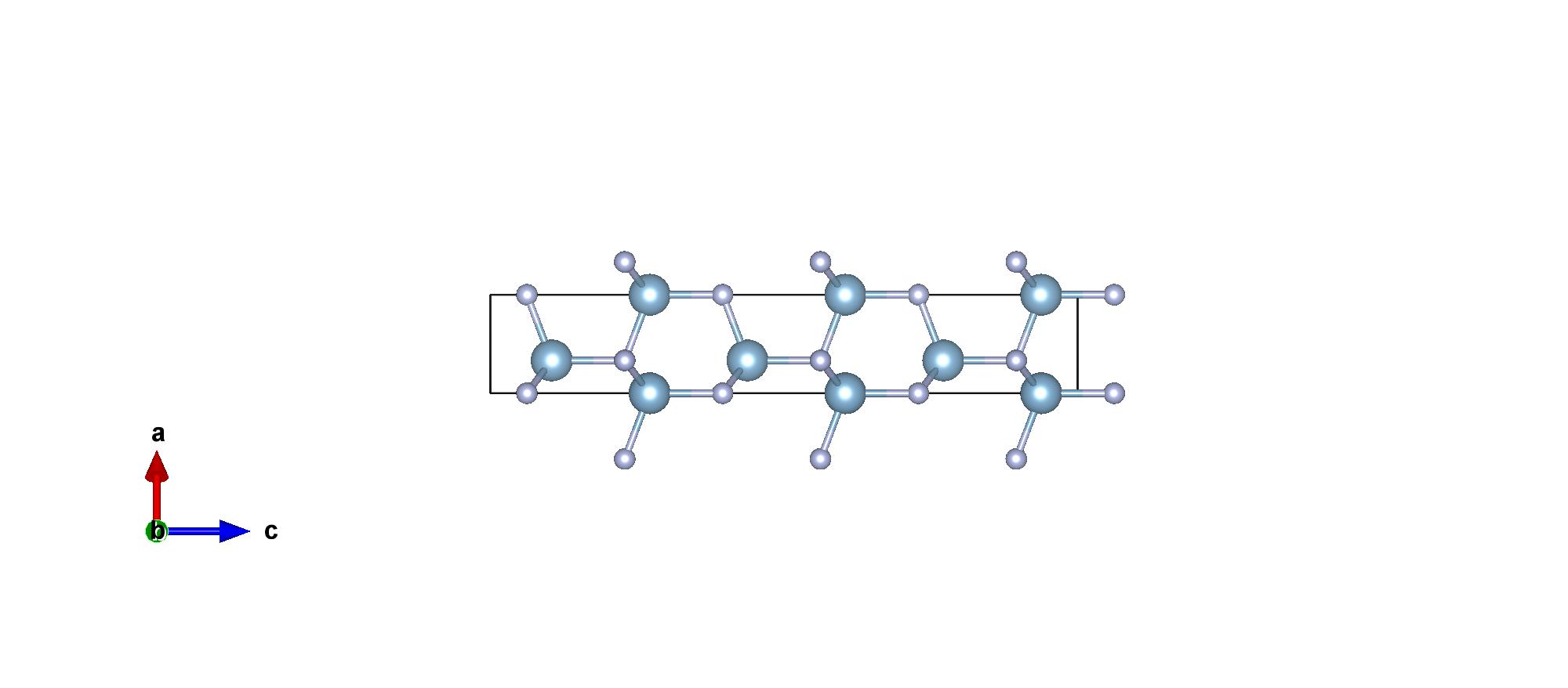}
        \caption{Optimized standalone multi-layer atomic slab of polar, nitrogen-terminated wurtzite AlN(0001).}
        \label{fig:aln_slab}
    \end{minipage}
    \hfill
    \begin{minipage}{0.32\textwidth}
        \centering
        \includegraphics[width=\textwidth]{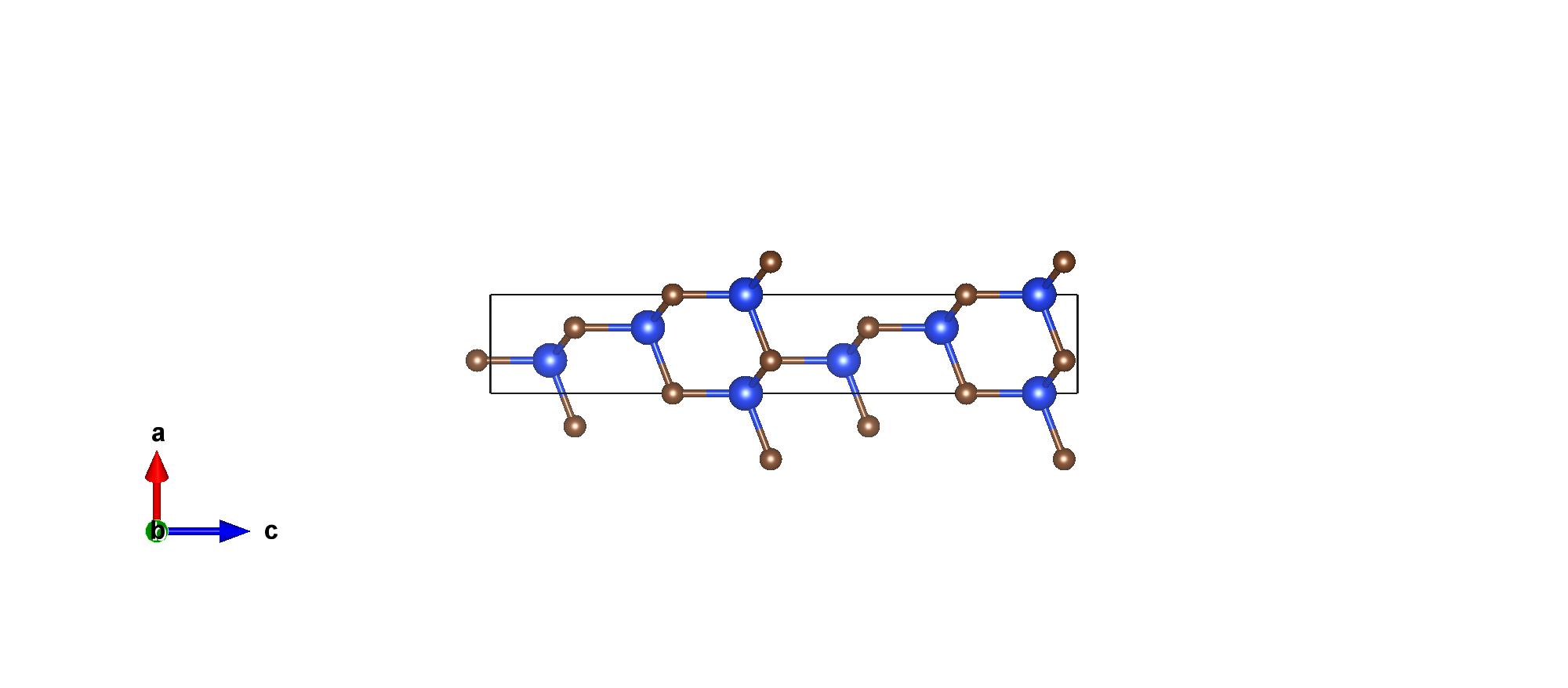}
        \caption{Optimized standalone multi-layer atomic slab of covalent 3C--SiC(111).}
        \label{fig:sic_slab}
    \end{minipage}
\end{figure*}

Stand-alone slabs of each material are constructed and relaxed independently before stacking. The relaxed Al, AlN, and 3C--SiC slabs used for interface construction are shown in Figures~\ref{fig:al_slab}, \ref{fig:aln_slab}, and \ref{fig:sic_slab}, respectively. This approach is widely used in first-principles interface modeling because it allows each slab to recover its intrinsic relaxation and charge distribution prior to bonding~\cite{neugebauerAdsorbatesubstrateadsorbateadsorbateinteractions1992,kresseEfficientiterativeschemes1996,nogueraPolaroxidesurfaces2000}. It also enables independent validation of the electronic density of states (eDOS) and phonon density of states (pDOS) for each material, ensuring that the computational parameters reproduce bulk-like behavior in the slab interior. Only after this validation are the slabs stacked along the out-of-plane direction to form the final heterostructures shown in Figures~\ref{fig:al_aln_interface} and \ref{fig:sic_aln_interface}, preserving the optimized atomic positions and reducing artificial interface forces. Artificial forces are the unphysical, highly localized force spikes that arise as a computational artifact when two un-relaxed, bulk-terminated crystal planes are abruptly placed into close chemical proximity, causing significant electronic cloud overlap and artificial electrostatic repulsion before the system can properly adjust. Pre-relaxing the surfaces prevents these numerical artifacts from causing ionic optimization instabilities or trapping the interface in metastable, nonphysical local energy minima.

% ROW 2: Standalone Slabs side-by-side across the page

Both interfaces are constructed using the elongated, high-aspect-ratio (``cigar-shaped'') supercell of Figures~\ref{fig:al_slab} -- \ref{fig:sic_slab}, with the long axis aligned along the interface normal. This geometry suppresses spurious interactions between periodic images, provides sufficient buffer layers for the slab interior to recover bulk-like electronic and vibrational properties, and enables clean extraction of the interfacial force constant, $K_{zz}$, (defined in Section~\ref{sec:InterfacialForceConstant}) along a well-defined Cartesian direction. High-aspect-ratio supercells are widely recommended in interface modeling to ensure electrostatic and mechanical decoupling between periodic images~\cite{kolpakInterfacestructurefilm2012,stengelFirstprinciplesmodelingferroelectric2009, taucherFinalStateSimulationsCoreLevel2020}. The final supercell lengths are 42.77\,\AA{} for Al(111)\,$\|$\,AlN(0001) and 31.32\,\AA{} for 3C--SiC(111)\,$\|$\,AlN(0001), consistent with the optimized POSCAR structures.

Each heterostructure is constructed by directly stacking un-relaxed ($1\times1$) bulk-terminated slabs along the out-of-plane direction to form the initial interface templates. The entire stacked system --- comprising 12 atomic layers of metallic Al(111) joined with 6 atomic bilayers of either semiconductor AlN(0001) or 3C--SiC(111) --- is then subjected to a full, unconstrained structural relaxation. This simultaneous optimization allows the interplanar distances, local atomic positions at the interface, and the out-of-plane cell vector to dynamically co-relax. The approach ensures that the resulting bonding configurations across the heterostructure interface, local charge distributions, and strain states represent the true global minimum energy profile of the interface. Layer-projected electronic density of states (eDOS) and phonon density of states (pDOS) evaluations of the optimized heterostructures confirm that this thickness is sufficient. The interior layers of each slab cleanly screen out the interfacial potential and recover bulk-like characteristics away from the interface plane. This validation step ensures that subsequent quantities --- Crystal Orbital Hamilton Population (COHP), Integrated COHP (iCOHP), charge density, pDOS, and $K_{zz}$ --- are not contaminated by finite-size effects.

Termination ambiguity is resolved by enforcing nitrogen-termination on the AlN(0001) surface, which in turn produced Al--N bonding at the Al\,$\|$\,AlN interface and Si--N bonding at the SiC\,$\|$\,AlN interface. These terminations are consistent with prior first-principles studies demonstrating that Al--N and Si--N linkages are the most stable bonding configurations at AlN- and SiC-based nitride interfaces~\cite{lambrechtElectronicStructureBonding1991}. Together, these treatments ensure that the constructed heterostructures are physically meaningful and suitable for subsequent electronic, bonding, and vibrational analysis.

\section{Computational Procedure}\label{sec:computational}

The computational framework developed in this work integrates electronic-structure theory, chemical-bonding analysis, and lattice-dynamical modeling into a unified workflow designed to illucidate the role of the electronic environment on interfacial vibrational transport. All DFT calculations are performed using the Vienna \emph{ab initio} Simulation Package (VASP), which provides self-consistent charge density, total energy, and interatomic forces for both bulk and interfacial configurations. Structural relaxation, charge density evaluation, and force-constant extraction are carried out within this VASP-based framework.

To quantify the quantum-chemical origin of interfacial bonding, the LOBSTER package is used to compute the COHP and their integrated form, the iCOHP, and quantify the bonding and antibonding orbital populations at the interface. Charge density differences and electrostatic potential profiles are then extracted using VASPKIT to visualize electron redistribution across the Al--N and Si--N bonds at the interface. The eDOS calculations are used to validate supercell size, identify interfacial hybridization, and assess the degree of metallic screening.

Vibrational properties are computed using finite-displacement force constants generated by VASP and processed with the Phonopy package. This results in the phonon density of states (pDOS) for each heterostructure and enables construction of the phonon overlap spectrum, which quantifies the vibrational compatibility between the two materials forming the interface. Interfacial mechanical stiffness is evaluated by computing the out-of-plane force constant $K_{zz}$ from frozen-phonon displacements of the interfacial atom pairs. Finally, the interfacial thermal conductance is computed within the harmonic Landauer formalism using the mode-resolved phonon transmission spectrum derived from the force-constant matrices and related to macroscopic thermal conductance. To connect the electronic bonding analysis to phonon transport calculations, we introduce an interfacial bond--coupling constant, $\alpha$, defined in Section~\ref{sec:InterfacialBondCouplingConstant}.

\subsection{The eDOS}

All eDOS calculations are carried out as static, single-point runs using the relaxed interface geometries (CONTCAR) and their corresponding charge densities (CHGCAR) to ensure the analysis reflects the fully relaxed atomic configurations without further ionic motion. These static density of states calculations employ the  Perdew-Burke-Ernzerhof (PBE) exchange-correlation functional,  projector augmented-wave (PAW) pseudopotentials (e.g., \texttt{PAW\_PBE Al 04Jan2001}), and a plane-wave cutoff of 520~eV, which exceeds the maximum ENMAX value in the POTCAR files. Real-space projection is disabled (\texttt{LREAL = .FALSE.}) to ensure high-quality wavefunctions suitable for a subsequent bonding analysis.

A high-resolution $\Gamma$-centered Monkhorst-Pack mesh of $10\times10\times3$ is used for all interface supercells to provide dense Brillouin-zone sampling along the in-plane directions. The eDOS is obtained from non-self-consistent calculations using the pre-converged charge density (\texttt{ICHARG = 2}) and no ionic updates (\texttt{NSW = 0}, \texttt{IBRION = -1}). Gaussian smearing with \texttt{ISMEAR = 1} and \texttt{SIGMA = 0.2}~eV is employed to smooth the spectral features, while retaining sufficient resolution near the Fermi level. The projected DOS is enabled via \texttt{LORBIT = 11}, allowing site- and orbital-resolved analysis of the interfacial atoms. The number of bands (\texttt{NBANDS}) is increased (e.g., 180 for Al(111) $\parallel$ AlN(0001) and 105 for 3C--SiC(111) $\parallel$ AlN(0001)) to ensure that unoccupied and antibonding states relevant to interfacial screening are fully captured. Symmetry is explicitly disabled (\texttt{ISYM = -1}) to maintain compatibility with subsequent LOBSTER calculations and to avoid artificial symmetry constraints on the interfacial electronic structure. The total local potential (\texttt{LVTOT = .TRUE.}), charge density (\texttt{LCHARG = .TRUE.}), and wavefunctions (\texttt{LWAVE = .TRUE.}) are written for use in charge-density, electrostatic, and bonding analyses.

Before computing the eDOS of the heterostructures, which in are used as interfaces between slabs, the eDOS of each of the isolated slabs, i.e., Al, AlN, and 3C--SiC, are generated using the same static-DOS settings and a consistent $10\times10\times3$ $\Gamma$-centered mesh under fully periodic boundary conditions. The interior-layer eDOS of each slab is then compared directly against published bulk reference spectra for Al~\cite{linElectronphononcouplingelectron2008}, AlN~\cite{rubioQuasiparticlebandstructure1993}, and 3C--SiC~\cite{karchinitiocalculationstructural1994}. This comparison serves as a stringent validation step. in each case, the slab thickness is increased until the core-layer eDOS reaches a strict plateau and matches the corresponding bulk reference profiles. Achieving this plateau demonstrates that the interior region of each slab is entirely free from boundary contamination and has recovered bulk-like electronic character. This validation is important to ensure the calculated charge density differences, pDOS, and interfacial force constant, $K_{zz}$, are not affected by finite-size artifacts.

After validating slab thickness, the eDOS of the full Al(111) $\parallel$ AlN(0001) and 3C--SiC(111) $\parallel$ AlN(0001) heterostructures are computed and projected onto atomic species and orbital channels. This projection enables identification of interfacial hybridization between Al--N and Si--N bonds, quantification of metallic screening at the Al-terminated interface, and detection of interface-induced states near the Fermi level. For the Al(111) $\parallel$ AlN(0001) system, particular attention is given to the occupation of antibonding states near the Fermi energy, $E_F$, which directly influences the bond-softening mechanism quantified later through the COHP/iCOHP analysis. For the 3C--SiC(111) $\parallel$ AlN(0001) heterostucture, the eDOS shows no evidence of metallic spillover and verifies that the covalent electronic environment preserves a rigid bonding landscape.

All eDOS spectra are post-processed using VASPKIT to extract total and projected DOS, align the Fermi levels, and ensure consistent energy referencing across bulk, slab, and interface calculations. This multi-stage validation procedure guarantees that the electronic structure used in subsequent bonding and vibrational analyses is both converged and physically reliable. Additional discussion regarding the influence of the PBE functional on the absolute band-gap values and the isolation of this effect from the interfacial descriptors employed in this work is provided in Appendix~\ref{app:functional_sensitivity}.

\subsection{The pDOS}

The pDOS calculations are performed using the finite-displacement method within the Phonopy framework to extract harmonic interatomic force constants from first-principle forces computed with VASP. The phonon calculations are carried out using fully relaxed heterostructure geometries to ensure that the vibrational properties reflect the equilibrium bonding environment of each heterostructure.

For both Al(111) $\parallel$ AlN(0001) and 3C--SiC(111) $\parallel$ AlN(0001) heterostructures, interatomic force constants are obtained from symmetry inequivalent atomic displacements applied to a $2\times2\times1$ supercell expansion of the relaxed heterostructures. The VASP force calculations for each displaced configuration employs a high-precision static setup with \texttt{PREC = Accurate}, a plane-wave cutoff of 520~eV, \texttt{EDIFF = 1E-8}, and \texttt{LREAL = .FALSE.} A $\Gamma$-centered $2\times2\times2$ Monkhorst-Pack mesh is used for all supercell force evaluations, providing sufficient Brillouin-zone sampling for the enlarged real-space cell. Gaussian smearing (\texttt{ISMEAR = 1}, \texttt{SIGMA = 0.2}) ensures stable force convergence for both metallic and semiconducting environments. Wavefunction and charge-density outputs are disabled (\texttt{LWAVE = .FALSE.}, \texttt{LCHARG = .FALSE.}) because only forces are required for interatomic force constant extraction.

After assembling the interatomic force constants, the pDOS is computed on a dense reciprocal-space mesh to obtain smooth and well-resolved vibrational spectra. Both total and atom-projected pDOS are extracted, enabling detailed analysis of interfacial vibrational modes and the contributions of Al--N and Si--N bonding environments at the interface.

Importantly, the accuracy of the phonon calculations is validated by comparing the computed bulk phonon DOS of Al, AlN, and 3C--SiC against established experimental and first-principles references. Bulk phonon spectra for Al are benchmarked against neutron-scattering measurements and first-principle calculations~\cite{jinStudypropertiesvacancies2017,togoFirstprinciplesphonon2015}. The vibrational properties of wurtzite AlN are validated against canonical lattice-dynamics studies~\cite{sedmidubskyHeatcapacityphonon2009,fuFirstprinciplestudiesphonons2015}. For 3C--SiC, the computed pDOS is compared with well-established {\it ab initio} results~\cite{wangStrongeffectelectronphonon2017,liuElectronicStructuresOptical2010}. These validations confirm that the computational settings used in this work accurately reproduce the characteristic acoustic and optical features of each bulk material, providing confidence that each heterostructure pDOS reflects genuine interfacial vibrational physics rather than methodological artifacts.

The resulting pDOS for each heterostructure serves as the foundation for constructing the phonon overlap spectrum and the mode-resolved phonon transmission used in the Landauer thermal conductance calculations described in later sections.

\subsection{COHP and iCOHP Bonding Analysis}

The COHP method and its integrated iCOHP form are widely used in solid-state chemistry and computational materials science to analyze the electronic origins of crystal stability, phase transformations, and bonding-driven mechanical responses~\cite{dronskowskiCrystalorbitalHamilton1993,steinbergCrystalOrbitalHamilton2018}. These tools are particularly valuable when density-based descriptors --- such as charge density differences, Bader charges, or electron localization functions --- cannot distinguish whether electronic states near the Fermi level are bonding, non-bonding, or antibonding. Researchers employ iCOHP because it decomposes the global electronic eigenvalue spectrum into localized, pair-wise Hamiltonian contributions~\cite{dronskowskiCrystalorbitalHamilton1993, deringerCrystalOrbitalHamilton2011}, enabling direct identification of which atomic interactions stabilize or destabilize a structure. This orbital-resolved perspective allows correlations between macroscopic properties --- such as formation enthalpies, elastic stiffness, and structural phase transition behavior --- and the occupation of specific bonding or antibonding states.

Because standard plane-wave DFT calculations employ delocalized basis functions, they do not directly provide localized chemical descriptors such as bond order or bonding-antibonding decomposition~\cite{kresseEfficientiterativeschemes1996,maintzLOBSTERtoolextract2016}. To recover these quantities, the converged Projector Augmented-Wave  wavefunctions from VASP are projected onto a localized atomic-orbital basis using the LOBSTER package~\cite{maintzLOBSTERtoolextract2016}. This projection reconstructs the real-space Hamiltonian and density matrix, enabling computation of the COHP, which is an energy-resolved measure of bonding between specific atomic pairs.

For two atomic orbitals $\chi_{\mu}$ and $\chi_{\nu}$, the COHP at energy $E$ is defined as,
\begin{equation}
    \mathrm{COHP}_{\mu\nu}(E) = H_{\mu\nu} \, \,P_{\mu\nu}(E) \quad .
\end{equation}
where $H_{\mu\nu}$ is the Hamiltonian matrix element and $P_{\mu\nu}(E)$ is the corresponding energy-resolved density matrix (overlap population) element~\cite{dronskowskiCrystalorbitalHamilton1993}. Negative COHP values correspond to stabilizing bonding interactions, whereas positive ones indicate antibonding character. Following the standard convention, LOBSTER plots $(-\mathrm{COHP})$ so that bonding contributions appear positive~\cite{deringerCrystalOrbitalHamilton2011}.

Integrating the COHP up to the Fermi level yields the iCOHP expressed as
\begin{equation}
    \mathrm{iCOHP}_{ij} = \int_{-\infty}^{E_F}
\sum_{\mu \in i} \sum_{\nu \in j}
\mathrm{COHP}_{\mu\nu}(E) \, dE \quad.
\end{equation}
The iCOHP provides a quantitative measure of the net bond strength between atoms $i$ and $j$. More negative iCOHP values correspond to stronger bonding, while less negative ones indicate weakened or antibonding interactions.

To isolate the bonding characteristics of the primary interfacial bonds, COHP and iCOHP are computed for the specific atom pairs forming the interface of each heterostructure. For 3C--SiC(111) $\parallel$ AlN(0001), the interfacial Si--N bond is analyzed using the 17$^{th}$ and 23$^{rd}$ atom pair. For Al(111) $\parallel$ AlN(0001), the interfacial Al--N bond is examined using the 10$^{th}$ and 24$^{th}$ atom pair. A maximum bond distance of 3.0~\AA{} is imposed to restrict the analysis to nearest-neighbor interactions and ensure that the extracted iCOHP values correspond exclusively to the primary interfacial bond.

Orbital-resolved COHP analysis (\texttt{orbitalwise}) is enabled to decompose the interfacial bonding into its constituent orbital channels and to identify the specific energy ranges where bonding or antibonding interactions dominate. Both the COHP and COOP (crystal orbital overlap population) are computed to provide complementary Hamiltonian-weighted and overlap-weighted bonding information. The quality of the LOBSTER projection is verified by monitoring charge spilling values, which remained within accepted thresholds for reliable bonding analysis.

All COHP, iCOHP, and COOP data is post-processed using the \texttt{lobsterpy} toolkit, which provides automated extraction of bond-resolved iCOHP values, identification of equivalent bonds, and generation of bonding plots. This workflow enables a consistent and quantitative comparison of interfacial bond strengths across the metallic Al--N and covalent Si--N bonding environments.

The resulting COHP and iCOHP values form the foundation for the bonding analysis presented in Section~\ref{sec:discussion} where they are directly connected to interfacial stiffness, vibrational coupling, and ultimately the thermal conductance of each heterostructure. Complementary COOP spectra used to verify overlap-weighted bonding trends are provided in Appendix~\ref{app:COOP}.

\subsection{Charge Density Analysis}

Charge-density and charge-density-difference maps are computed to resolve how interfacial bonding redistributes electronic charge relative to the isolated constituents ~\cite{dongOriginJanusinducedpolarization2025}. All charge-density calculations are performed as static, single-point runs using the fully relaxed geometries of the Al(111) $\parallel$ AlN(0001) and 3C--SiC(111) $\parallel$ AlN(0001) heterostructures as well as the corresponding Al, AlN, and 3C--SiC slabs extracted from these heterostructures. Using slab structures cut directly from the converged heterostructures ensures that the reference systems share the same in-plane lattice parameters, atomic registries, and vacuum thickness as the full heterostructure, which is essential for a meaningful comparison of charge densities.

For both heterostructures, static charge-density calculations are carried out with the PBE functional, PAW potentials, and a plane-wave cutoff of 520~eV (\texttt{PREC = Accurate}, \texttt{ENCUT = 520}). The calculations are non-self-consistent with respect to the ionic positions (\texttt{NSW = 0}, \texttt{IBRION = -1}) and employ a tight electronic convergence criterion (\texttt{EDIFF = 1E-7}) and \texttt{ALGO = Normal}. Gaussian smearing with \texttt{ISMEAR = 0} and \texttt{SIGMA = 0.05}~eV is used to obtain smooth occupation near the Fermi level. Symmetry is explicitly disabled (\texttt{ISYM = 0}) to guarantee that the real-space charge density is represented on an identical FFT grid for the interface and all reference slabs.

To ensure strict consistency of the real-space grids, the FFT mesh parameters (\texttt{NGX}, \texttt{NGY}, \texttt{NGZ}, \texttt{NGXF}, \texttt{NGYF}, \texttt{NGZF}) are fixed to match those of the corresponding relaxed heterostructure calculations. For the 3C--SiC(111) $\parallel$ AlN(0001) system, a grid of $24\times24\times240$ (fine grid $48\times48\times480$) is used, while the Al(111) $\parallel$ AlN(0001) system employs a $24\times24\times320$ grid (fine grid $48\times48\times640$). Charge densities are written via \texttt{LCHARG = .TRUE.}, with \texttt{LWAVE = .FALSE.} to reduce storage, and \texttt{LASPH = .TRUE.} to include non-spherical PAW contributions to the charge density.

For each heterostructure, three charge densities are computed on the same grid: (i) the full heterostructure, (ii) the isolated slab of material A (Al or 3C--SiC), and (iii) the isolated AlN slab, all using the same supercell and with identical atomic positions as in the corresponding heterostructure. The charge density difference is then constructed as,
\begin{equation}
    \Delta \rho(\mathbf{r}) = \rho_{\mathrm{interface}}(\mathbf{r})
- \rho_{\mathrm{slab\,A}}(\mathbf{r})
- \rho_{\mathrm{slab\,AlN}}(\mathbf{r}) \quad.
\end{equation}
This isolates the charge rearrangement induced purely by interfacial bonding and polarization ~\cite{zhouTwodimensionalarseneneHfNBr2025}. Positive values of $\Delta \rho(\mathbf{r})$ indicate charge accumulation, while negative values indicate charge depletion relative to the non-interacting superposition of the constituent slabs.

All charge density and charge-density-difference maps are post-processed using VASPKIT to generate planar-averaged and isosurface visualizations. These representations are used to identify regions of interfacial charge accumulation and depletion, to distinguish between metallic screening and covalent charge sharing, and to provide a real-space counterpart to the bonding trends inferred from the COHP/iCOHP and eDOS analyses.

\subsection{Electrostatic Potential and Dipole Moment Analysis}

Planar-averaged electrostatic potentials and dipole-density profiles are computed to quantify the redistribution of electronic charge across the Al(111) $\parallel$ AlN(0001) and 3C--SiC(111) $\parallel$ AlN(0001) heterostructures. These quantities provide a real-space measure of interfacial polarization and screening, complementing the charge-density-difference maps and the COHP/iCOHP bonding analysis. Planar averaging of the charge density and electrostatic potential is a standard approach for analyzing polarization and interface dipoles in slab geometries~\cite{junqueraNanoscalesmoothinganalysis2007,wangVASPKITuserfriendlyinterface2021,fallDerivingaccuratework1999, baldereschiBandOffsetsLatticeMatched1988, neugebauerAdsorbatesubstrateadsorbateadsorbateinteractions1992, bengtssonDipolecorrectionsurface1999}.

All of the electrostatic potentials are obtained from static charge-density calculations performed on the relaxed heterostructure geometries. As already mentioned, the slabs of isolated Al, AlN, and 3C--SiC are  extracted directly from the converged heterostructure supercells to ensure identical in-plane lattice constants, atomic registries, vacuum thickness, and FFT grids. This approach ensures that each heterostructure and the reference slabs are strictly comparable in both real and reciprocal space, a requirement emphasized in prior studies of interface dipoles and charge redistribution~\cite{stengelFirstprinciplesmodelingferroelectric2009,zhangDisappearanceferroelectriccritical2014}.

Dipole corrections are not applied in these calculations. Instead, the dipole moment is evaluated directly from the planar-averaged charge density, which provides a physically transparent measure of charge displacement relative to the interfacial bonding plane. This approach has been used previously in interface and surface studies where the dipole is extracted from the charge-density profile rather than from the internal VASP dipole estimator~\cite{meyerinitiostudyBaTiO2001,feibelmanPartialDissociationWater2002}. For each heterostructure, the planar-averaged charge density $\rho(z)$ is aligned along the out-of-plane coordinate, $z$, and the interface position $z_0$ is identified from the midpoint of the interfacial bond (between Si and N for 3C--SiC$\parallel$AlN and between Al and N for Al$\parallel$AlN). The local dipole density is then computed as
\begin{equation}
    \mu(z) = \rho(z)\,(z - z_0) \quad,
\end{equation}
and the total dipole moment per unit area is obtained by integration such that
\begin{equation}
    \mu = \int \rho(z)\,(z - z_0)\,dz \quad.
\end{equation}
This formulation corresponds to the standard definition of the dipole moment in slab geometries~\cite{neugebauerAdsorbatesubstrateadsorbateadsorbateinteractions1992,bengtssonDipolecorrectionsurface1999} and isolates the net charge displacement induced by interfacial bonding.

All dipole moments and dipole-density profiles are extracted from the planar-averaged charge-density output using custom post-processing scripts. The resulting electrostatic profiles form a key component of the interfacial bonding picture and directly support the interpretation of vibrational coupling and thermal transport presented in later sections.

\subsection{Phonon Spectral Overlap Analysis}

The phonon spectral overlap provides a quantitative measure of the vibrational compatibility between two materials joined at an interface. It is used in studies of interfacial thermal transport to assess the degree to which phonon modes on one side of the interface can couple to and transmit energy into modes on the other side~\cite{swartzThermalBoundaryResistance1989,stonerKapitzaConductanceHeat1993,songEvaluationdiffusemismatch2021}. In the harmonic limit, the overlap between the pDOS of two materials is directly related to the number of available elastic transmission channels and, therefore, serves as a predictor of interfacial thermal conductance~\cite{polancoRolecrystalstructure2015, cheaitoThermalBoundaryConductance2015}.

For two normalized phonon density of states, $D_1(\omega)$ and $D_2(\omega)$, where $\omega$ is the frequency, the spectral overlap, $S$, is defined as,
\begin{equation}
    S = \frac{\displaystyle \int_0^{\infty} D_1(\omega)\,D_2(\omega)\,d\omega}{\sqrt{\left(\displaystyle \int_0^{\infty} D_1^2(\omega)\,d\omega\right)\left(\displaystyle \int_0^{\infty} D_2^2(\omega)\,d\omega\right)}} \quad,
    \label{eq:spectraloverlap}
\end{equation}
which corresponds to the normalized inner product between the two phonon density of states. This metric has been used in the literature to quantify vibrational matching at interfaces and to rationalize trends in thermal boundary conductance~\cite{polancoRolecrystalstructure2015,cheaitoThermalBoundaryConductance2015,chalopinThermalinterfaceconductance2012}. Values of $S$ close to unity indicate strong vibrational compatibility, whereas small $S$ values indicate poor spectral matching and reduced energy transmission by phonons.

To compute the overlap for the 3C--SiC(111) $\parallel$ AlN(0001) heterostructure, the atom-projected pDOS is obtained from the Phonopy calculations and partitioned into two groups: atoms belonging to the SiC side (atoms 1--18) and atoms belonging to the AlN side (atoms 19--24). Only real, positive frequencies are retained to avoid contributions from numerical drift or imaginary modes. The pDOS for each side is normalized such that the integral over the frequency equals unity, ensuring that the overlap reflects only the shape of the spectra and not their absolute magnitudes. The spectral overlap $S$ is then computed using the normalized inner-product expression, Eq. (\ref{eq:spectraloverlap}).

For Al(111) $\parallel$ AlN(0001), the pDOS of the Al side and the AlN side are computed separately and normalized in the same manner. The overlap integral is evaluated over the full real-frequency range, and the resulting $S$ value is used to quantify the degree of vibrational matching between the metallic Al crystal of the heterostructure and the polar AlN crystal of the heterostructure.

In both of the two heterostructures, the overlap spectrum is visualized by plotting the normalized pDOS of each side and shading the point-wise minimum $\min[D_1(\omega),D_2(\omega)]$, which corresponds to the frequency-resolved transmission channel. This representation is commonly used in thermal transport literature to illustrate the vibrational modes that contribute most strongly to interfacial heat flow~\cite{chalopinThermalinterfaceconductance2012,polancoRolecrystalstructure2015,cheaitoThermalBoundaryConductance2015}. The resulting overlap values provide a direct vibrational counterpart to the bonding analysis (COHP/iCOHP) and the electrostatic dipole profiles, enabling a unified interpretation of how interfacial bond strength and electronic environment influence phonon transmission.

\subsection{Interfacial Force Constant \texorpdfstring{$K_{zz}$}{Kzz}
\label{sec:InterfacialForceConstant}}

The interfacial force constant quantifies the strength of the restoring force between two atoms across the interface when displaced along the out-of-plane direction. In the harmonic approximation, this quantity is obtained directly from the real-space interatomic force constant matrix, which relates atomic displacements to the resulting Hellmann-Feynman forces~\cite{parlinskiFirstPrinciplesDeterminationSoft1997,esfarjaniHeattransportsilicon2011}. The interatomic force constant matrix is generated using the finite-displacement method implemented in Phonopy, which constructs the second-order force constants from a set of symmetry-inequivalent atomic displacements~\cite{togoFirstprinciplesphonon2015}.

For two atoms $i$ and $j$ located on opposite sides of an interface, the interatomic force constant tensor element $\Phi_{ij}^{\alpha\beta}$ describes the force on atom $i$ along direction $\alpha$ due to a displacement of atom $j$ along direction $\beta$. The vertical interfacial stiffness is therefore given by the $z$-$z$ component expressed as
\begin{equation}
    K_{zz}^{(i,j)} = \left| \Phi_{ij}^{zz} \right| \quad,
\end{equation}
which measures the strength of the interfacial bond against out-of-plane stretching or compression. This component is directly related to the curvature of the interfacial potential-energy surface and plays a central role in determining the coupling of cross-plane vibrational modes~\cite{schellingComparisonatomiclevelsimulation2002}.

To extract $K_{zz}$ for 3C--SiC(111) $\parallel$ AlN(0001), the real-space interatomic force constant matrix is read from the \texttt{FORCE\_CONSTANTS} file generated by Phonopy. The vertical interfacial stiffness is then obtained by evaluating the absolute value of the cross-plane interatomic force constant tensor element $\left| \Phi_{17\;23}^{zz} \right|$, corresponding to the interfacial Si--N bond between atom 17 (N) and atom 23 (Si). An analogous procedure is used for Al(111) $\parallel$ AlN(0001) where the stiffness is extracted from the element $\left| \Phi_{10\;24}^{zz} \right|$, representing the interfacial Al--N bond between atom 10 (Al) and atom 24 (N).

This direct extraction of $K_{zz}$ from the interatomic force constant matrix is consistent with prior studies that relate interfacial stiffness to phonon transmission and thermal boundary conductance~\cite{schellingComparisonatomiclevelsimulation2002,polancoRolecrystalstructure2015}. A larger value of $K_{zz}$ indicates a stiffer interfacial bond, which enhances the coupling of high-frequency vibrational modes and increases the available elastic transmission channels. Conversely, a smaller $K_{zz}$ reflects a softer interfacial bond, reduced vibrational coupling, and diminished phonon transmission across the interface.

The resulting stiffness values for both interfaces provide a quantitative link between the interfacial bonding environment (as characterized by COHP/iCOHP), the real-space charge redistribution, and the vibrational overlap spectrum. Together, these quantities form a coherent picture of how interfacial chemistry governs phonon-mediated thermal transport. Evidence that the extracted interfacial force constants are free from finite-size and force-constant truncation artifacts is provided in Appendix~\ref{app:ifc_convergence}.

\subsection{
\label{sec:InterfacialBondCouplingConstant}
Interfacial Bond-Coupling Constant \texorpdfstring{$\alpha$}{alpha}
}

Electronic bonding and vibrational transport descriptors are traditionally treated within separate theoretical frameworks. Electronic structure methods quantify bond strength through energy-based metrics such as the iCOHP, which measures the stabilizing contribution of occupied bonding states~\cite{dronskowskiCrystalorbitalHamilton1993,deringerCrystalOrbitalHamilton2011}. In contrast, phonon-mediated thermal transport depends on the mechanical stiffness of interfacial bonds, encoded in the real-space interatomic force constants~\cite{parlinskiFirstPrinciplesDeterminationSoft1997,esfarjaniHeattransportsilicon2011}. To establish a direct connection between these two quantities, we propose using a figure of merit for interface conductance, $\alpha$, defined as,
\begin{equation}
    \alpha = \frac{K_{zz}}{|\mathrm{iCOHP}|},
    \label{eq:alpha}
\end{equation}
where $K_{zz}$ is the interfacial force constant defined in Section~\ref{sec:InterfacialForceConstant}
and the denominator is the absolute value of the integrated Crystal Orbital Hamilton Population. To determine $\alpha$, $K_{zz}$ is found from the interatomic force constant element $\Phi_{ij}^{zz}$ obtained from the real-space second-order force-constant matrix generated using the finite-displacement method implemented in Phonopy~\cite{togoFirstprinciplesphonon2015}. The $\alpha$ ratio is a dimensionally consistent coupling constant that measures how effectively the electronic bond strength is converted into mechanical restoring force. The values of $\alpha$ for both types of heterstructure interfaces are analyzed in Section~\ref{sec:discussion}.

This ratio is a figure of merit for thermal conductance because it directly isolates the degree to which free-carrier electronic screening uncouples localized chemical bond strength from physical mechanical stiffness. In a highly directional covalent environment, $K_{zz}$ scales proportionally with $|\mathrm{iCOHP}|$, maintaining an unscreened, rigid framework. At a metal--semiconductor interface, however, free electrons spill across the interface, and this delocalized electronic environment screens the interatomic potential, leaving the chemical orbital signature of a high $|\mathrm{iCOHP}|$ intact while inducing a disproportionate reduction in the mechanical restoring forces ($K_{zz}$). The $\alpha$ ratio, therefore, acts as a quantitative measure of this screening-induced vibrational decoupling. High values of $\alpha$ represent well-coupled, rigid bonding pathways across which lattice vibrations propagate with less attenuation; thus, large $alpha$ signals high interfacial thermal conductance. Conversely, low values of $\alpha$ correspond to systems that suffer from electronic screening. Screening softens the cross-plane restoring forces relative to the chemical backbone and opens spectral transmission gaps that degrade thermal boundary conductance. A detailed dimensional analysis and physical derivation of $\alpha$ are provided in Appendix~\ref{app:alpha_derivation}.

\subsection{Interfacial Thermal Conductance}

The interfacial thermal conductance, $G$, is computed within the harmonic Landauer formalism, which treats phonon transport across an interface as a transmission problem between two vibrational reservoirs~\cite{swartzThermalBoundaryResistance1989,stonerKapitzaConductanceHeat1993,chenNanoscaleEnergyTransport2005}. In this framework, the thermal boundary conductance is given by
\begin{equation}
    G = \frac{1}{2\pi} \int_0^\infty 
\hbar\omega \, \mathcal{T}(\omega)
\left( \frac{\partial f}{\partial T} \right) d\omega
\end{equation}
where $\mathcal{T}(\omega)$ is the phonon transmission function, $f$ the Bose-Einstein distribution, $T$ the temperature, and $\partial f/\partial T$ the thermal window that weights phonons according to their thermal occupation~\cite{mahanManyParticlePhysics2000}. The phonon transmission function is approximated using the vibrational spectral-overlap method, which has been used to estimate phonon transmission in the absence of full Green's function calculations~\cite{cheaitoThermalBoundaryConductance2015,polancoRolecrystalstructure2015,chalopinThermalinterfaceconductance2012}. For two materials with normalized phonon densities of states $D_1(\omega)$ and $D_2(\omega)$, the transmission function is written as
\begin{equation}
    \mathcal{T}(\omega) = \min[D_1(\omega), D_2(\omega)].
\end{equation}.

 The spectral-overlap transmission approximation is employed to provide a comparative assessment of vibrational coupling between the two structurally analogous interfaces rather than a rigorous determination of the absolute transmission function. This corresponds to the maximum possible elastic transmission allowed by mode availability on both sides of the interface. A comprehensive physical defense of this proxy and its boundaries within the ballistic transport limit is provided in Appendix~\ref{appendix:ballistic_limit}.

For each interface, the atom-projected phonon DOS is obtained from Phonopy and partitioned into two groups corresponding to the two materials. The DOS for each side is normalized such that $\int D(\omega)\,d\omega = 1$, ensuring that the transmission reflects only the spectral shape rather than the absolute number of modes. The Bose-Einstein derivative is evaluated analytically as
\begin{equation}
    \frac{\partial f}{\partial T} = \frac{k_B x^2 e^x}{\hbar\omega (e^x - 1)^2}\;\;, \qquad x = \frac{\hbar\omega}{k_B T}\;\;.
\end{equation}
The spectral conductance $\hbar\omega\,\mathcal{T}(\omega)\,\partial f/\partial T$ is integrated numerically over frequency using Simpson's rule, and the resulting conductance is normalized by the interfacial area of the simulation cell to obtain $G$ in units of MW\,m$^{-2}$\,K$^{-1}$. This procedure was applied to the interface of both 3C--SiC(111) $\parallel$ AlN(0001) and Al(111) $\parallel$ AlN(0001). The resulting thermal conductance values are presented and analyzed in Section~\ref{sec:discussion}.
A detailed assessment of the harmonic approximation, including its applicability to the investigated interfaces and temperature range, is provided in Appendix~\ref{app:landauer}.

\section{Results and Discussion}\label{sec:discussion}

First, the electronic and vibrational characteristics of the isolated reference slabs are validated against bulk-like core properties~\cite{blochlImprovedtetrahedronmethod1994}. Next, the full heterostructure electronic profiles are mapped where the localized covalent behavior of the 3C-SiC(111) $\parallel$ AlN(0001) interface is contrasted against the metallic spillover and anti-bonding state occupation found across the Al(111) $\parallel$ AlN(0001) boundary~\cite{emtsevAmbipolardopingquasifree2011}. The electronic variations are visualized in real space via charge density differences and cross-plane polarization dipoles, demonstrating how metallic screening affects orbital bond softening.

\begin{figure*}[t!] % Anchors cleanly at the top of the page for stable column compliance
    \centering
    \subfloat[Metallic Al slab.\label{fig:edos_al}]{\includegraphics[width=0.45\textwidth]{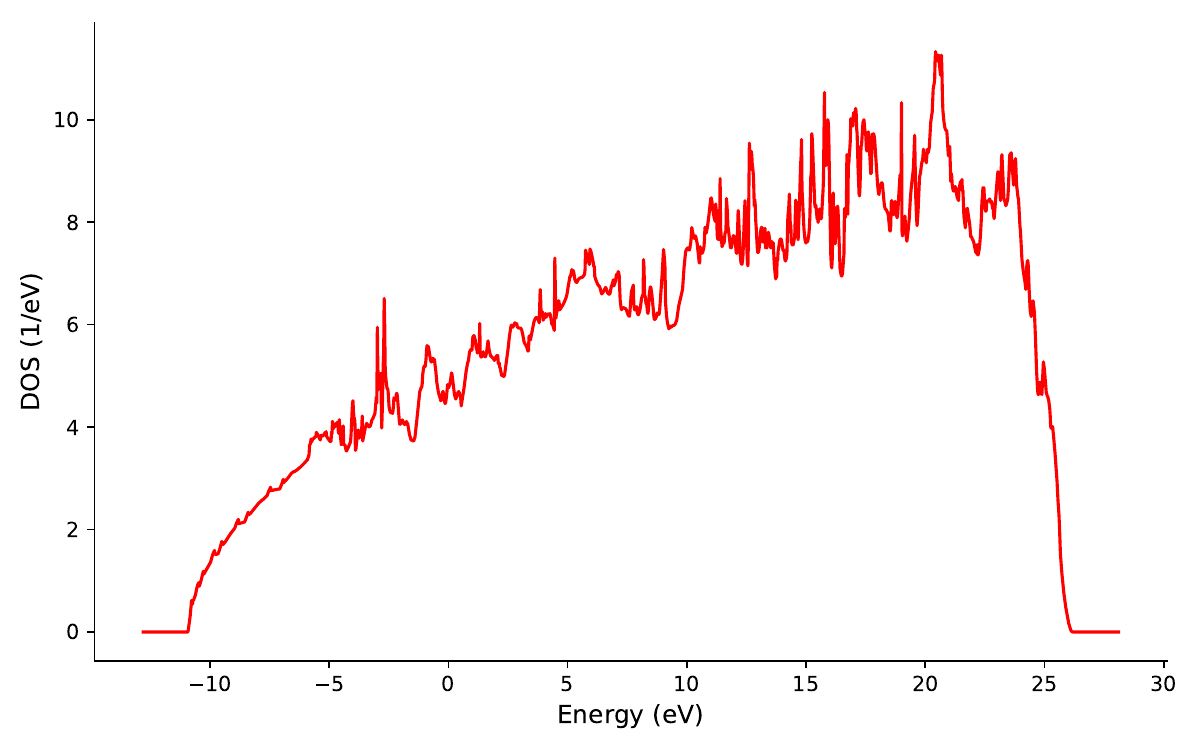}}
    \hfill
    \subfloat[Covalent 3C--SiC slab.\label{fig:edos_sic}]{\includegraphics[width=0.45\textwidth]{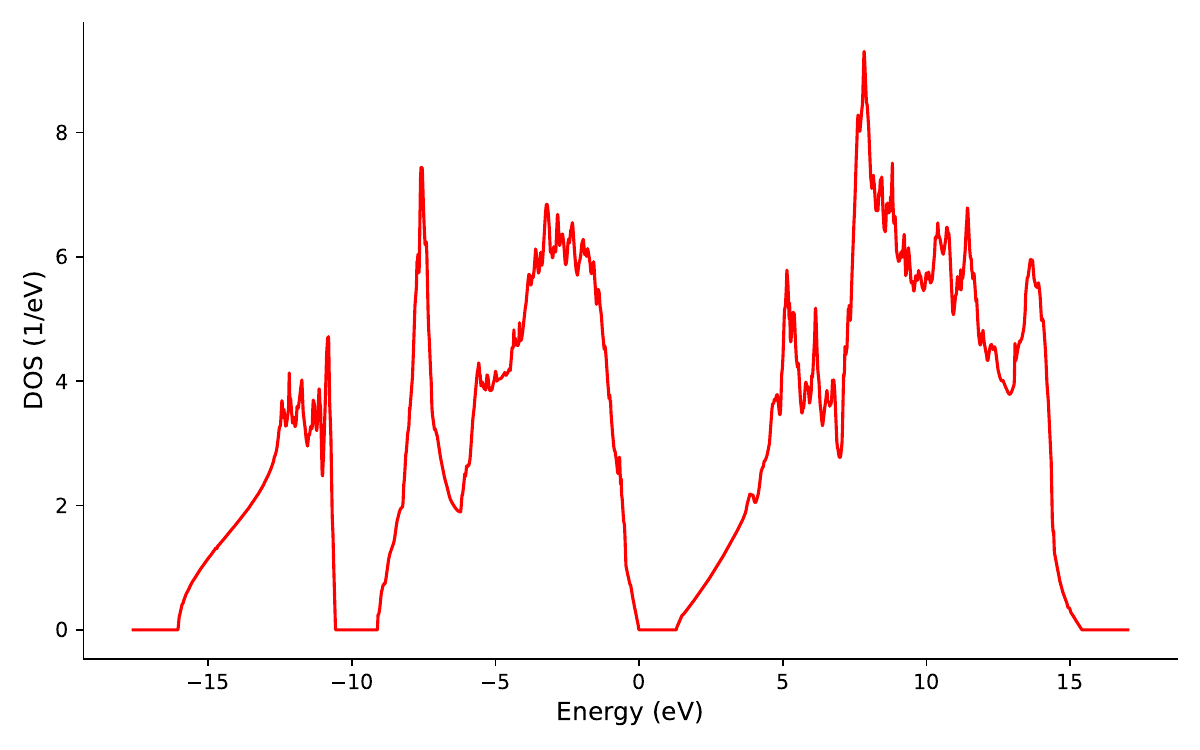}}
    \caption{Calculated total electronic density of states (eDOS) for two of the optimized 12-atom independent reference slabs used in the structurally-analogous-interface design: (a) metallic Al and (b) covalent 3C--SiC. All energies are aligned relative to the respective system Fermi energy ($E_{\text{F}} = 0$~eV). The comparison highlights the continuous state availability at the Fermi level for the metallic bath ($\sim 5.2$~states/eV) in contrast to the well-defined electronic band gap of the semiconducting component ($E_g \approx 1.3$~eV for 3C--SiC), demonstrating bulk-like core recovery free from surface truncation artifacts.}
    \label{fig:edos_combined_slabs}
\end{figure*}

% \clearpage % Forces the page break clean

% PAGE 2: Third panel and your complete final caption
\begin{figure}[t!] % Converted to a single-column block to match single-plot column standards
    \centering
    \includegraphics[width=\columnwidth]{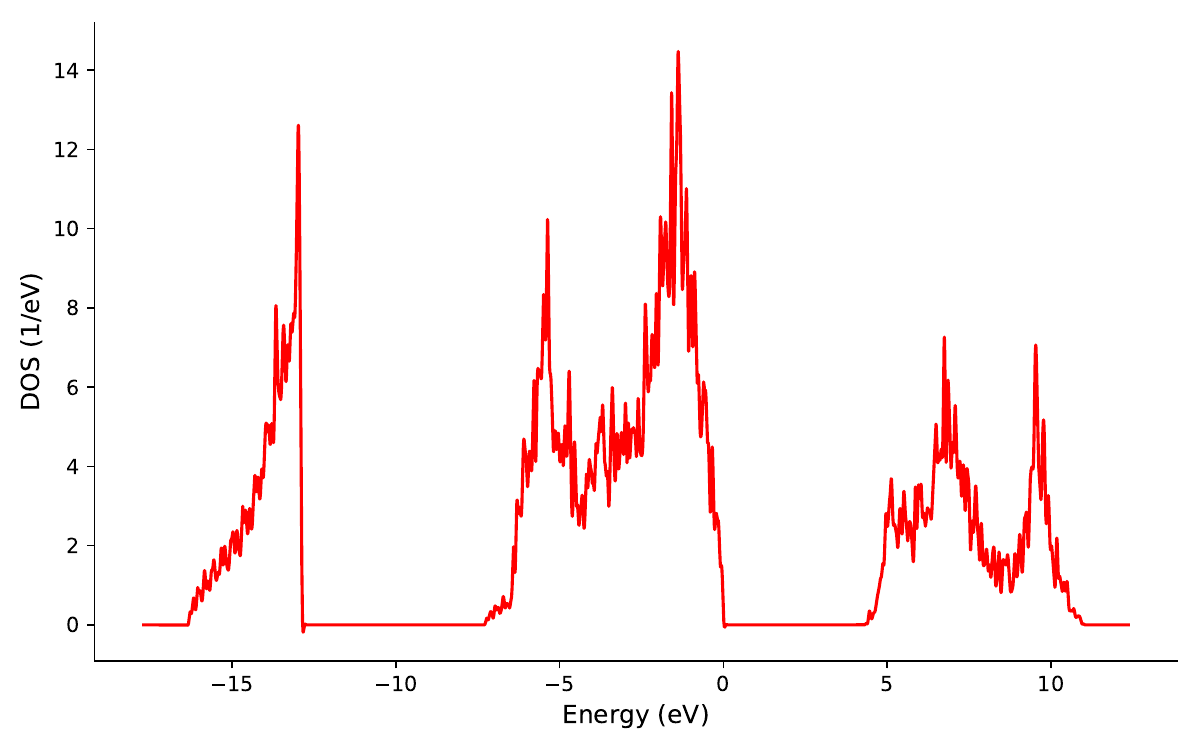} % Scales perfectly to match the 8.6 cm column rule
    \caption{Calculated total electronic density of states (eDOS) for the third optimized 12-atom independent reference slab used in the structurally-analogous-interface framework: polar, wide-bandgap $\ce{AlN}$. Energies are aligned relative to the respective system Fermi energy ($E_{\text{F}} = 0$~eV). The profile highlights the well-defined electronic band gap of the insulating component ($E_g \approx 4.5$~eV for $\ce{AlN}$), demonstrating bulk-like core recovery free from surface truncation artifacts.}
    \label{fig:slab_edos}
\end{figure}

\subsection{eDOS Validation}

\subsubsection{Electronic Configuration of Independent Reference Slabs}

The calculated total eDOS for the isolated, stand-alone constituent slabs are shown in Figure~\ref{fig:edos_al} for metallic Al, in Figure~\ref{fig:edos_sic} for covalent 3C-SiC, and in Figure~\ref{fig:slab_edos} for polar N-terminated AlN. The Al slab exhibits a smooth, parabolic profile characteristic of a nearly free-electron metal; the valence band begins deep within the core at $-11.2$~eV relative to the system Fermi energy ($E_{\text{F}} = 0$~eV), climbs continuously according to an $E^{1/2}$ dependency and reaches approximately $5.2$ available states/eV at the Fermi edge.

In contrast, the eDOS of the slabs of 3C-SiC and polar AlN in Figures \ref{fig:edos_sic} and \ref{fig:slab_edos} reflect localized semiconducting and insulating behavior, respectively. The 3C-SiC eDOS has structured valence states extending down to $-16.0$~eV, and sharp, narrow energy peaks reflecting directional $\mathrm{sp}^{3}$ covalent orbital hybridization that drop precisely to zero at the Fermi level, $E_{\text{F}}$, above which there is a distinct band gap of $\sim 1.3$~eV. This computed energy gap is compressed relative to the empirical optical baseline ($\approx 2.3$~eV), a well-documented artifact arising from self-interaction errors and the absence of a derivative discontinuity characteristic of standard semilocal exchange-correlation functionals~\cite{schultzTheoreticalstudyintrinsic2021, gaoQuasiparticleenergiesoptical2022}. Because our density functional theory calculations utilize standard Perdew-Burke-Ernzerhof (PBE) parameters, this $\sim 1.3$~eV valley aligns precisely with benchmark bulk 3C-SiC PBE Kohn-Sham gap thresholds reported across the literature~\cite{ tyuterevNewanalyticalmodel2013, pengTemperatureDependentMechanicalElectronic2025}. The gap profile can, therefore, be confidently interpreted as a uniform operational signature of the PBE functional framework rather than a structural consequence of finite slab thickness or localized surface-state truncation anomalies.

Similarly, the wide band gap of the insulator AlN slab opens up to $+4.5$~eV, terminating abruptly at $E_{\text{F}}$ following a localized nitrogen $2\mathrm{p}$ valence peak exceeding $18.0$ states/eV near $-1.5$~eV. Much like the SiC phase, this calculated value underestimates the experimental wurtzite AlN bandgap ($\approx 6.2$~eV) due to the identical, intrinsic limitations of semilocal generalized gradient approximations~\cite{ kyrtsosFirstprinciplesstudyimpact2019, osetskyNativeradiationinduced2022}. This $+4.5$~eV baseline matches standard bulk PBE band structure models for the binary III-nitride matrix~\cite{ singhCompositiondependentbandparameters2026}, confirming that the electronic topology of both non-metallic slabs captures fully converged, bulk-like behaviors. These localized gap compression profiles can, therefore, again be confidently interpreted as expected operational signatures of the PBE functional framework, providing a validated ground-state electronic baseline to evaluate the subsequent heterostructure configurations. A comprehensive evaluation of this functional sensitivity and its mathematical isolation from our core valence-band descriptors is detailed in Appendix~\ref{app:functional_sensitivity}.

\subsubsection{3C--SiC\texorpdfstring{$\parallel$}{||}AlN Interface: Covalent Bridging and Energy Gap Stabilization}

\begin{figure*}[t!]
    \centering
    % Panel (a): 3C-SiC||AlN Interface (Horizontal Arrangement)
    \subfloat[Covalent 3C--SiC(111) $\parallel$ AlN(0001) system.\label{fig:interface_sic}]{\includegraphics[width=0.48\textwidth]{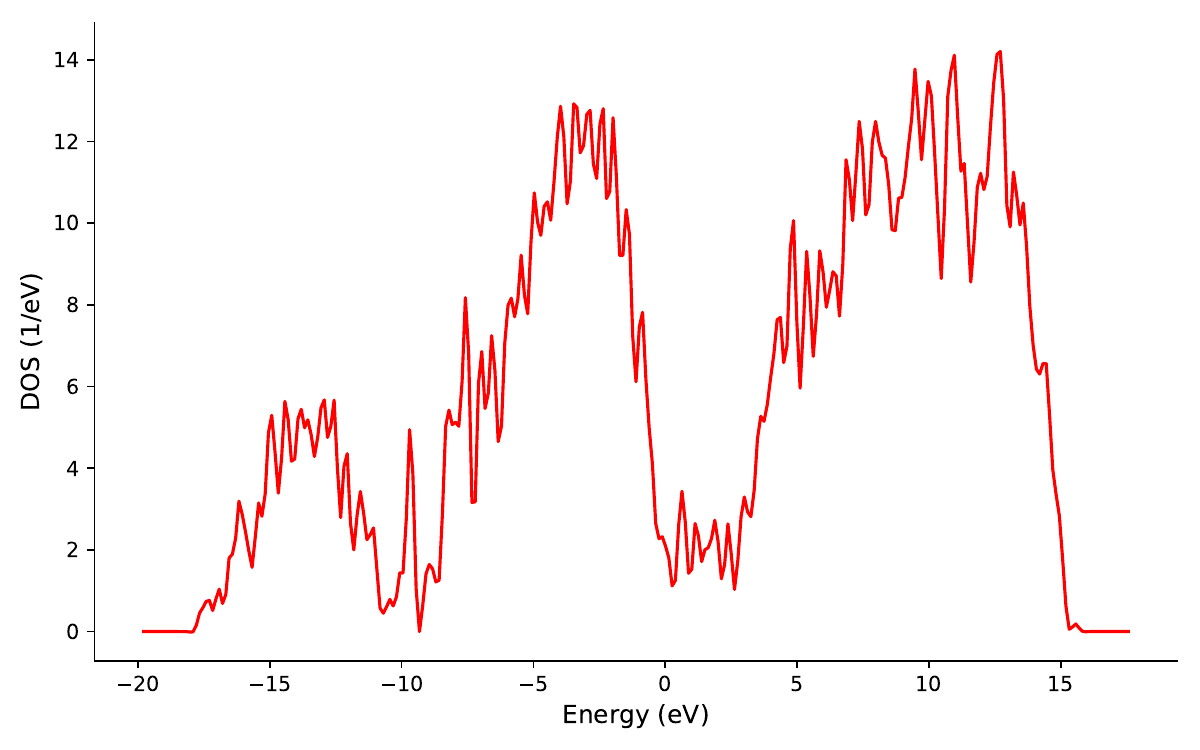}}
    \hfill % Adds horizontal whitespace separation between panel (a) and (b)
    % Panel (b): Al||AlN Interface (Horizontal Arrangement)
    \subfloat[Metallic Al(111) $\parallel$ AlN(0001) system.\label{fig:interface_aln}]{\includegraphics[width=0.48\textwidth]{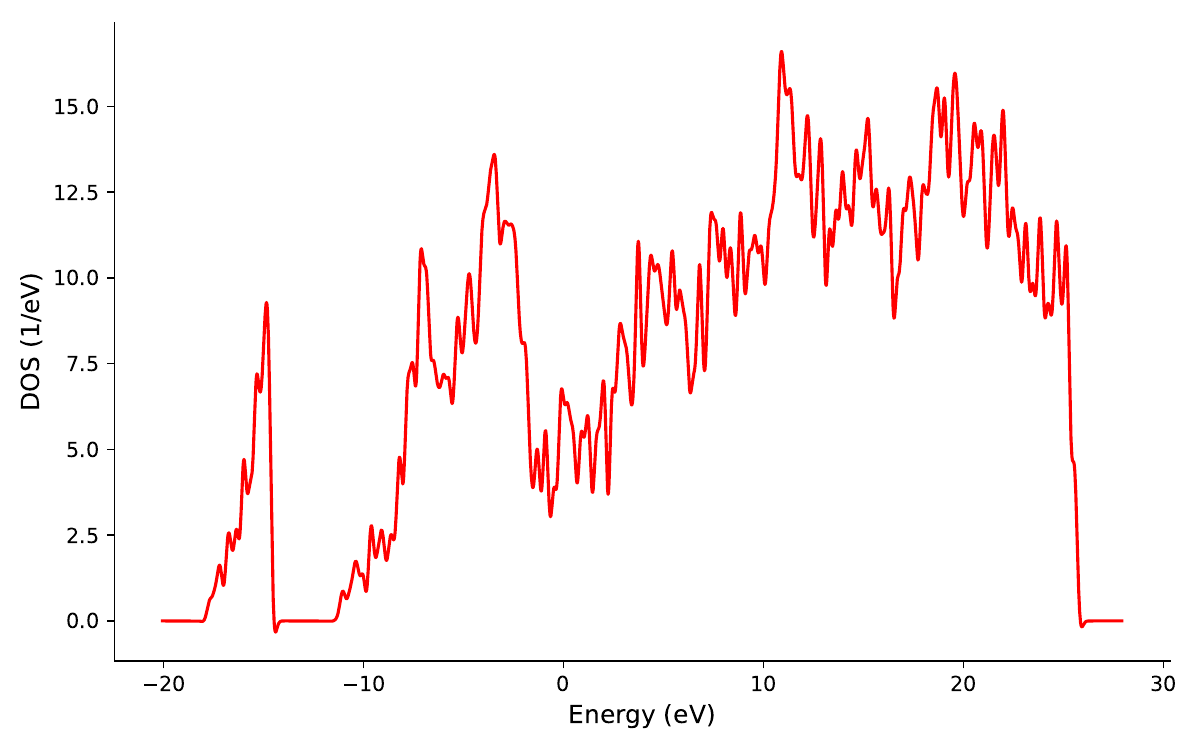}}
    
    % Main Unified Caption
    \caption{Calculated total eDOS for each heterostructure system: (a) covalent 3C--SiC(111) $\parallel$ AlN(0001) and (b) metallic Al(111) $\parallel$ AlN(0001). Energies are referenced to the system Fermi level ($E_{\text{F}} = 0$~eV). The profiles illustrate the preservation of a low-density state valley around $E_{\text{F}}$ for this interface, which contrasts with the high-density metallic spillover at $E_{\text{F}}$ for the metal--semiconductor interface that drives bond-softening screening.}
    \label{fig:interface_edos}
\end{figure*}

When the electronic environments of two slabs are joined at an interface, they interact and produce a net eDOS corresponding to a heterostructure. The eDOS of the two types of heterostructures are shown in Figure~\ref{fig:interface_edos}. The calculated eDOS of the 3C--SiC(111) $\parallel$ AlN(0001) semiconductor--semiconductor heterostructure (Figure~\ref{fig:interface_sic}), retains distinct, localized energy bands. The primary valence bands run continuously without gaps from $-17.5$~eV up to the Fermi level and are dominated by a highly populated upper valence manifold between $-6.0$~eV and $0$~eV that peaks near $13.0$~states/eV. This distinct block represents localized, highly directional cross-plane hybridization formed between adjacent interfacial Si $3\mathrm{p}$ and N $2\mathrm{p}$ atomic orbitals~\cite{lambrechtElectronicStructureBonding1991}.

It is noteworthy that the density of states does not drop to zero at the Fermi level ($E_{\text{F}} = 0$~eV), but rather maintains at least $1.5$~states/eV  (Figure~\ref{fig:interface_sic}). This non-zero state availability at $E_{\text{F}}$ is a well-documented observation when materials with asymmetric band gaps and polarities are matched at an interface, and it is attributed to several factors. First, it arises from the formation of virtual gap states or metal-induced gap states where the evanescent electronic wavefunctions from the narrow-gap 3C--SiC layer penetrate slightly into the forbidden energy zone of the wider-gap AlN matrix~\cite{monchMetalsemiconductorcontactselectronic1994, tersoffSchottkyBarrierHeights1984}. Second, the structural discontinuity between the polar, wide-gap AlN(0001) face and the nonpolar, covalent 3C--SiC slab induces a localized polarization dipole across the boundary~\cite{lambrechtElectronicStructureBonding1991, stengelFirstprinciplesmodelingferroelectric2009}. The resulting cross-plane electrostatic potential shifts rearrange local charge and micro-scale band bending, which projects a small electronic state footprint into the nominal band gap region~\cite{stengelFirstprinciplesmodelingferroelectric2009, franciosiHeterojunctionbandoffset1996}. Finally, the structural symmetry breaking and in-plane lattice strain required to achieve a coherent interface alter local orbital degeneracies, creating weak tailing states near the band edges~\cite{peressiBandengineeringinterfaces1998}. Despite this minor virtual gap states baseline, the eDOS profile retains a distinct valley around the Fermi energy. The absence of a high-density, free-carrier background reveals that the covalent interface successfully prevents widespread metallic-like screening. The valence electrons remain localized within directional hybrid potential wells and preserve the rigid vibrational bridge required to support high-frequency phonon modes.

\subsubsection {Al \texorpdfstring{$\parallel$}{||} AlN Interface: Metallic Spillover and Electronic Screening}

In sharp contrast to the covalent AlN baseline, the metal-semiconductor Al(111) $\parallel$ AlN(0001) heterostructure presented in Figure~\ref{fig:interface_aln} shows a distribution of occupied states without any clear band separation or energy gap near the Fermi level. The broad valence spectrum runs continuously from a deep band at $-19.0$~eV to high-energy unoccupied conduction states past $+24$~eV. The most significant feature of this configuration is the high, continuous electronic state density across the entire Fermi region ($E_{\text{F}} = 0$~eV), where the heterostructure maintains a dense electronic population of approximately $5.0$~states/eV.

This continuous state distribution stems from a metallic spillover effect, where free electrons from the aluminum conduction band penetrate the interfacial region of the adjacent AlN crystal~\cite{monchMetalsemiconductorcontactselectronic1994}. Rather than participating in localized, directional charge sharing, these delocalized carriers are forced to occupy available anti-bonding states near $E_{\text{F}}$~\cite{tungChemicalBondingFermi2000}. This accumulation of free carriers forms a mobile electronic layer that actively screens the core ionic potentials of the interfacial Al--N atomic pairs~\cite{langTheoryMetalSurfaces1970}. By flattening the local interatomic potential wells, this metallic screening induces an  electronic bond-softening effect at the boundary. This is the electronic origin of the mechanical and vibrational transport bottlenecks evaluated in subsequent sections.

\subsection{pDOS Validation}\label{subsec:pdos-validation}

\subsubsection{Dispersive Profiles of Isolated Constituent Slabs}\label{subsubsec:slab-pdos}

\begin{figure}[t!]
    \centering
    \includegraphics[width=\columnwidth]{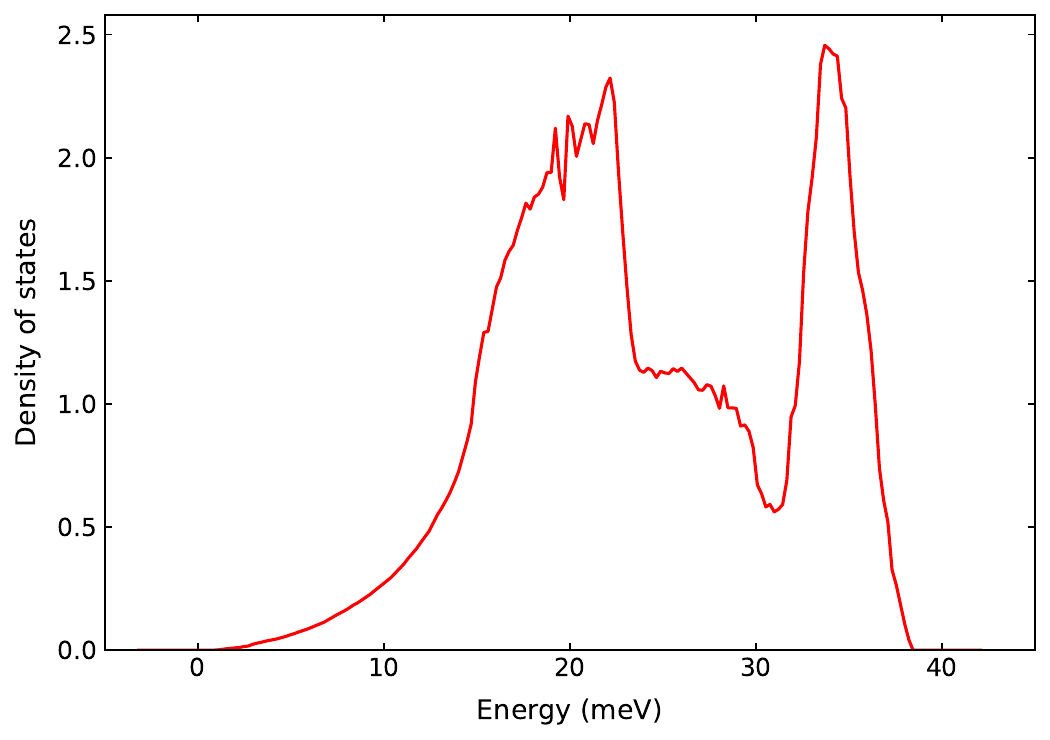}
    \caption{Calculated total pDOS for the isolated, optimized 12-atom metallic Al slab under periodic boundary conditions. The energy spectrum scales from $0$ to approximately $40$~meV (corresponding to $0$--$10$~THz), capturing the characteristic nearly free-electron metallic signature consisting of broad transverse acoustic peaks and a distinct, narrow longitudinal acoustic resonance peak before truncating at a sharp high-energy boundary.}
    \label{fig:al_slab_pdos}
\end{figure}

The calculated total pDOS for the isolated Al slab, Figure~\ref{fig:al_slab_pdos}, exhibits a well-defined metallic lattice profile with the core features of face-centered cubic bulk aluminum. In the long-wavelength continuum limit ($0$--$12.4$~meV, corresponding to $0$--$3$~THz), the pDOS exhibits a quadratic energy dependence ($\propto E^{2}$) that aligns well with the standard Debye approximation for three-dimensional acoustic lattice waves. Between $14.5$ and $22.7$~meV ($3.5$--$5.5$~THz), the spectrum rises into a structured region representing a dense concentration of transverse acoustic modes with a local plateau near $22.3$~meV ($5.4$~THz). After dipping into a local valley around $31.0$~meV ($7.5$~THz), the spectrum climbs to a narrow peak centered at $33.9$~meV ($8.2$~THz), reaching an intensity of $\sim 2.5$~states/meV ($\sim 10.2$~states/THz), which represents the longitudinal acoustic branch bundle. The spectrum cuts off sharply at an energy threshold of $38.5$~meV ($9.3$~THz), a limit that mirrors the inelastic neutron-scattering measurements and first-principles bulk aluminum lattice dynamics reported by Stedman and Nilsson~\cite{stedmanDispersionRelationsPhonons1966} and Gonze~\cite{gonzeFirstprinciplesresponsessolids1997}. The recovery of these exact peak distributions shows that the internal layers of the 12-atom metal supercell maintain bulk-like mechanical restoring forces.

\begin{figure*}[t!]
    \centering
    % Panel (a): 3C-SiC Slab pDOS
    \subfloat[Covalent 3C--SiC slab.\label{fig:pdos_sic_slab}]{\includegraphics[width=0.48\textwidth]{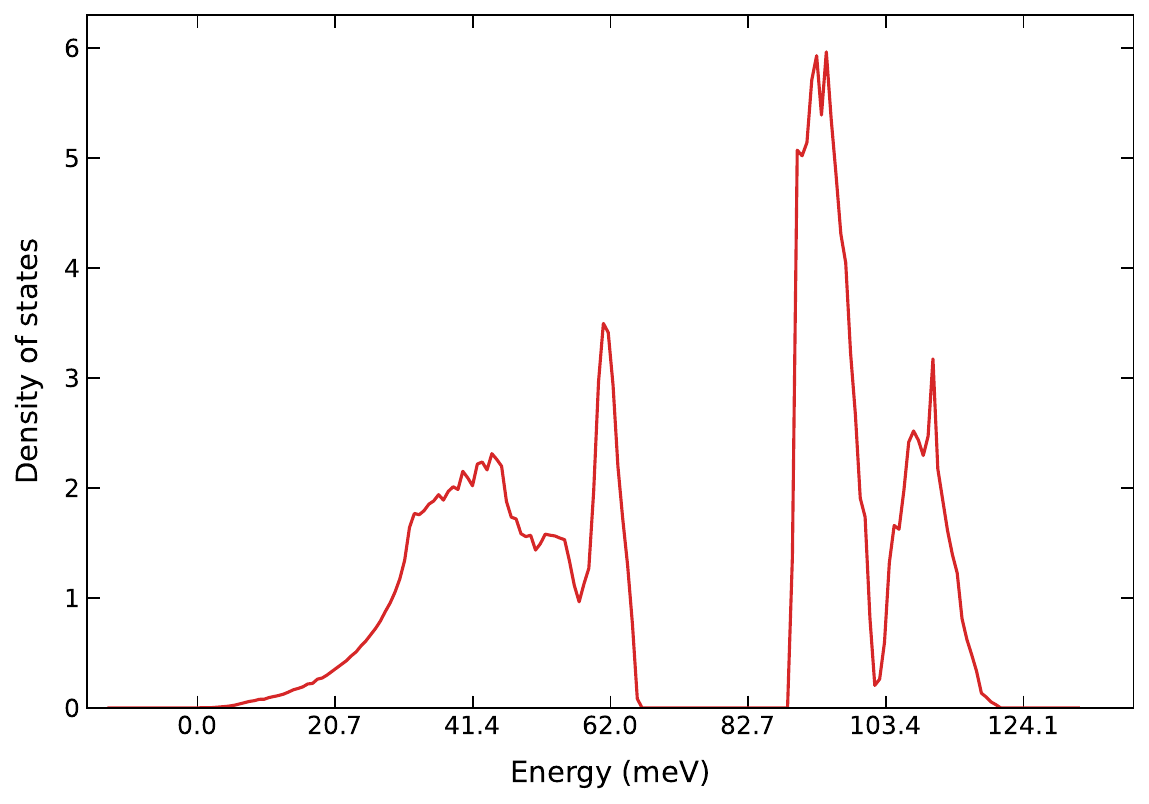}}
    \hfill
    % Panel (b): AlN Slab pDOS
    \subfloat[Polar, wide-bandgap AlN slab.\label{fig:pdos_aln_slab}]{\includegraphics[width=0.48\textwidth]{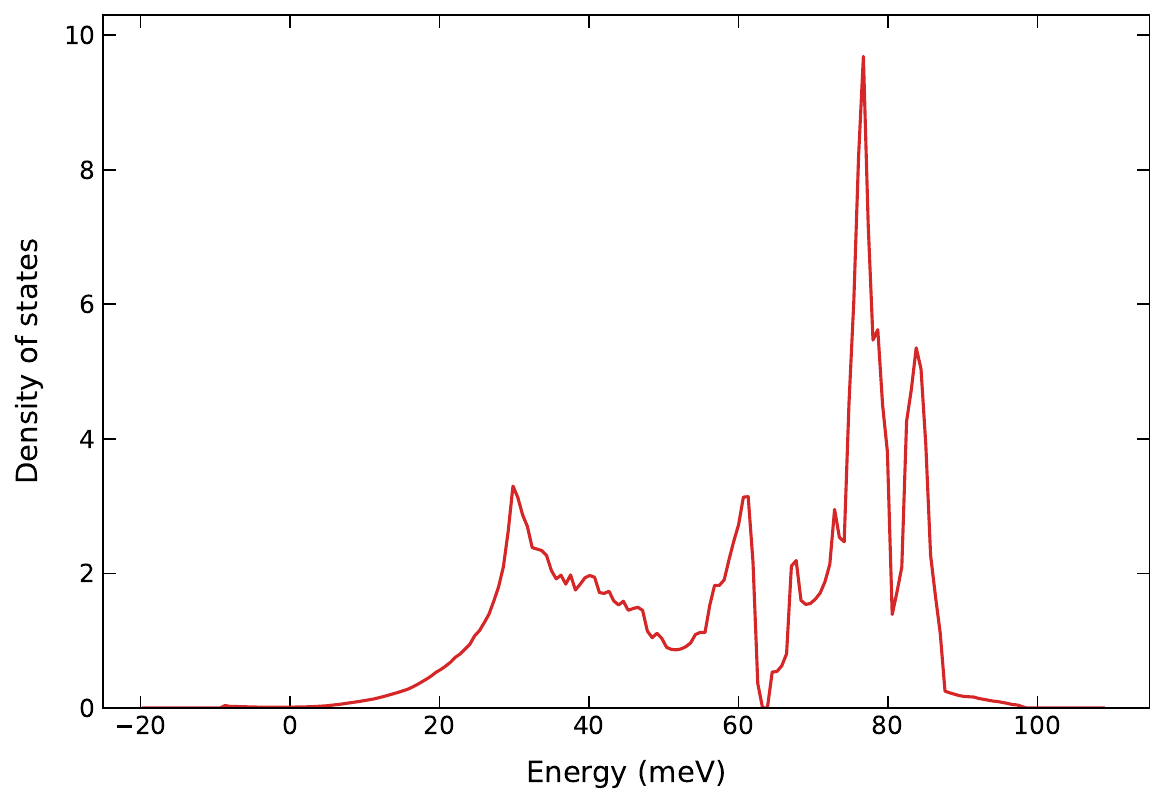}}
    
    % Main Unified Caption
    \caption{Calculated total pDOS for the isolated semiconducting reference components under symmetric strain-sharing boundaries: (a) covalent 3C--SiC slab and (b) polar, wide-bandgap AlN slab. The profiles contrast the broad acoustic--optical energy gap ($66.2$--$88.9$~meV, corresponding to $16.0$--$21.5$~THz) and high-energy $119.9$~meV ($29.0$~THz) lattice cutoff of the rigid, covalent SiC framework against the localized longitudinal optical resonance features of the ionic--covalent AlN matrix terminating near $99.3$~meV ($24.0$~THz).}
    \label{fig:semiconductor_slabs_pdos}
\end{figure*}

On the other hand, the covalent 3C-SiC and polar AlN slabs of Figures~\ref{fig:pdos_sic_slab} and \ref{fig:pdos_aln_slab} exhibit the more sharply-peaked features of a semiconducting phonon DOS with wide energetic and spectral distributions. The 3C-SiC framework features a broad vibrational spectrum spanning up to nearly $124.1$~meV ($\sim 30$~THz) that arises from its directional $sp^{3}$ covalent network and light atomic constituents. The vibrational spectrum is distinctly split into two blocks separated by a broad acoustic-optical phonon energy gap between $66.2$~meV and $88.9$~meV ($16.0$--$21.5$~THz). This clear reststrahlen gap stems from the substantial mass discrepancy between Si ($28.08$~amu) and C ($12.01$~amu). The acoustic and low-frequency optical bending states occupy a broad plateau between $28.9$ and $53.8$~meV ($7.0$--$13.0$~THz) before rising to a sharp resonance peak near $61.2$~meV ($14.8$~THz). Beyond the internal mass gap, the high-energy optical phonons appear at $88.9$~meV ($21.5$~THz) and rise to a peak at $94.3$~meV ($22.8$~THz) and a secondary resonance feature near $110.8$~meV ($26.8$~THz) before truncating at $119.9$~meV ($29.0$~THz). This broad energy window closely replicates the canonical bulk 3C-SiC lattice dispersions calculated by Karch \textit{et al.}~\cite{karchinitiocalculationstructural1994} which verifies the result is a reasonable mechanical baseline.

The polar, nitrogen-terminated AlN slab, shown independently in Figure~\ref{fig:pdos_aln_slab}, has a characteristic group-III nitride profile that spans an energy window up to $97.2$~meV ($23.5$~THz). The low-frequency acoustic branches have a broad peak centered near $29.8$~meV ($7.2$~THz). Beyond a narrow dip near $62.0$~meV ($15.0$~THz), the high-energy optical modes dominate the spectrum. The profile is marked by an pronounced longitudinal optical resonance peak at $76.9$~meV ($18.6$~THz) with an overall state density of about $2.4$~states/meV ($\sim 9.8$~states/THz), followed by a secondary optical resonance shoulder at $84.8$~meV ($20.5$~THz). The total pDOS falls to zero precisely at $97.2$~meV ($23.5$~THz). The positions of these acoustic-optical peaks and the high-energy cutoff align with the inelastic X-ray scattering measurements and density-functional perturbation theory calculations detailed by Schwoerer-B{\"{o}}hning\textit{et al.}~\cite{schwoerer-bhningPhononsWurtziteAluminum1999} and Bungaro \textit{et al.}~\cite{bungaroinitiophonondispersions2000}. This agreement indicates that both semiconducting crystals successfully maintain bulk-like lattice dynamics within their core regions, providing a reliable baseline to evaluate subsequent interface-induced vibrational matching.

\begin{figure*}[t!]
    \centering
    % Panel (a): 3C-SiC || AlN pDOS (Horizontal Arrangement)
    \subfloat[Covalent SiC(111) $\parallel$ AlN(0001) pDOS.\label{fig:pdos_sic_aln_interface}]{\includegraphics[width=0.48\textwidth]{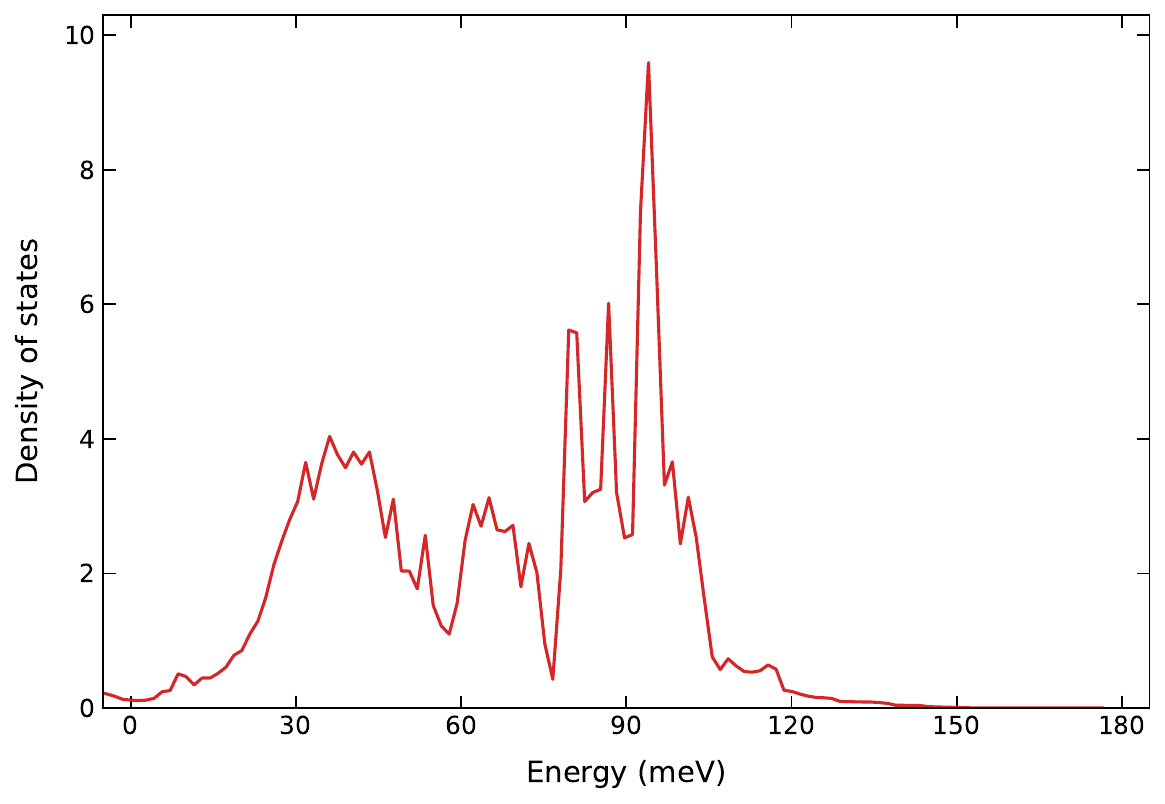}}
    \hfill % Adds horizontal whitespace separation between panel (a) and (b)
    % Panel (b): Al || AlN pDOS (Horizontal Arrangement)
    \subfloat[Metallic Al(111) $\parallel$ AlN(0001) pDOS.\label{fig:pdos_al_aln_interface}]{\includegraphics[width=0.48\textwidth]{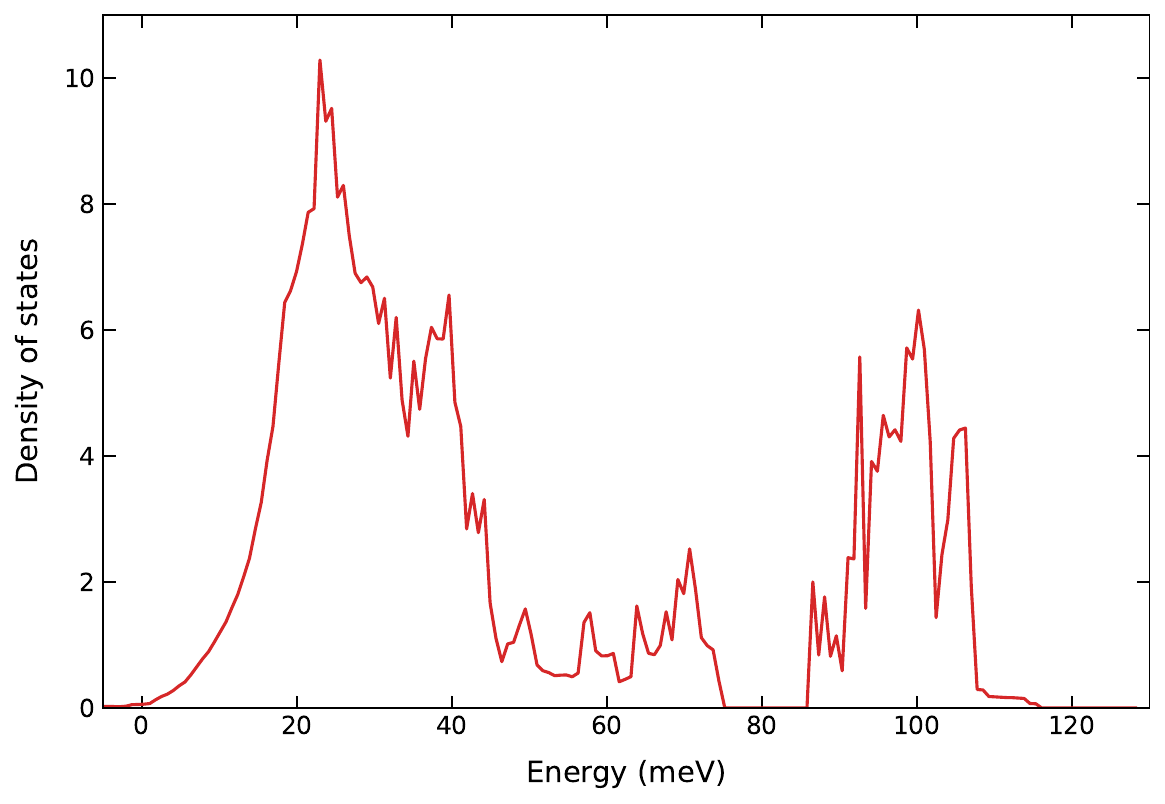}}
    
    % Main Unified Caption
    \caption{Calculated total system pDOS for the heterostructures: (a) covalent 3C-SiC(111) $\parallel$ AlN(0001) and (b) metallic Al(111) $\parallel$ AlN(0001). The profiles reveal how the local bonding environment shapes the interfacial vibrational network, highlighting the continuous spectral bridging up to $144.7$~meV ($\sim 35$~THz) in 3C-SiC(111) $\parallel$ AlN(0001) contrasted with the emergence of an open, unbridged energy gap region between $45.5$ and $86.9$~meV ($11$--$21$~THz) Al(111) $\parallel$ AlN(0001).}
    \label{fig:interface_pdos}
\end{figure*}

\subsubsection{3C-SiC\texorpdfstring{$\parallel$}{||}AlN Heterostructure: Continuous Spectral Bridging}\label{subsubsec:sicaln-pdos}
 
The pDOS of the 3C-SiC(111) $\parallel$ AlN(0001) heterostructure presented in Figure~\ref{fig:pdos_sic_aln_interface} exhibits a spectrum that lacks a clear separation between acoustic and optical phonon branches. This broad spectral overlap suggests the heterostructure is an efficient vibrational network. In the isolated constituent phase, bulk 3C-SiC has a wide intrinsic phonon energy gap between $66.2$ and $88.9$~meV ($16.0$--$21.5$~THz) due to the mass mismatch between silicon and carbon, but this gap is completely bridged in the 3C-SiC(111) $\parallel$ AlN(0001) heterostructure. In fact, the heterostructure exhibits a continuous, highly populated distribution of states across the entire $49.6$ to $91.0$~meV ($12$--$22$~THz) region. This seamless spectral bridge occurs because the rigid, highly directional covalent Si--N interfacial bonds preserve the localized interatomic potential~\cite{hopkinsThermalTransportSolid2013} and provide strong mechanical coupling between the two sublattices of the heterostructure. This enables the high-energy optical modes of AlN (peaking at $76.9$~meV, or $18.6$~THz) to align and hybridize with the available states of the SiC matrix. Instead of reflecting energy at the junction, the interface acts as a continuous vibrational highway~\cite{polancoRolecrystalstructure2015}. The spectrum extends up to a high-energy cutoff near $144.7$~meV ($35$~THz), with an pronounced resonance peak of $\sim 2.3$~states/meV ($\sim 9.5$~states/THz) near $93.1$~meV ($22.5$~THz). This broad, uninterrupted spectral landscape provides an abundance of elastic transmission channels, validating the ``Rigid Bridge'' mechanism.

\subsubsection{Al\texorpdfstring{$\parallel$}{||}AlN Heterostructure: Phonon Gap from Metallic Screening}\label{subsubsec:alaln-pdos}

In contrast to the pDOS of the 3C-SiC(111) $\parallel$ AlN(0001) heterostructure, the Al(111) $\parallel$ AlN(0001) heterostructure, shown in Figure \ref{fig:pdos_al_aln_interface}), is partitioned into two phonon channels separated by a large gap. The absence of phonon states at intermediate energies reduces the interfacial vibrational network~\cite{schellingComparisonatomiclevelsimulation2002}. Despite the constituent bulk phases possessing overlapping vibrational states (Al acoustic modes extending to $38.5$~meV, or $9.3$~THz, and AlN acoustic-optical modes beginning at low energies), the coupled heterostructure undergoes a distinct structural split. The spectrum resolves into two isolated state islands, opening an extensive, deep reststrahlen-like energy gap between $45.5$~meV and $86.9$~meV ($11.0$--$21.0$~THz). In this intermediate regime, the state density drops near zero, creating a wide vibrational dead zone.

This gap formation is a direct consequence of the metallic screening caused by the Al side of the heterostructure. As free electrons from the Al slab flood the junction, they screen the core ionic potentials and soften the interfacial Al--N bonds. This bond softening degrades the vertical interatomic force constants, reducing the energies of the interfacial modes~\cite{polancoRolecrystalstructure2015}. As a consequence, the softened interface cannot support high-energy vibrations, causing the optical modes of the AlN side to decouple from the Al side~\cite{chalopinThermalinterfaceconductance2012}. The metallic interface serves as an acoustically soft, compliant barrier that reflects incoming high-energy modes back into the bulk phases. This open energy gap cuts the available transmission pathways in half, providing direct evidence that the electronic sea actively restricts lattice thermal transport.

\subsection{Bonding Analysis}\label{subsec:quantum-bonding}

\subsubsection{Crystal Orbital Hamiltonian Populations Across the 3C--SiC\texorpdfstring{$\parallel$}{||}AlN Interface} \label{subsubsec:sicaln-cohp} 

\begin{figure}[t!] % Converted to standard single column; forced top-placement override
    \centering
    \includegraphics[width=\columnwidth]{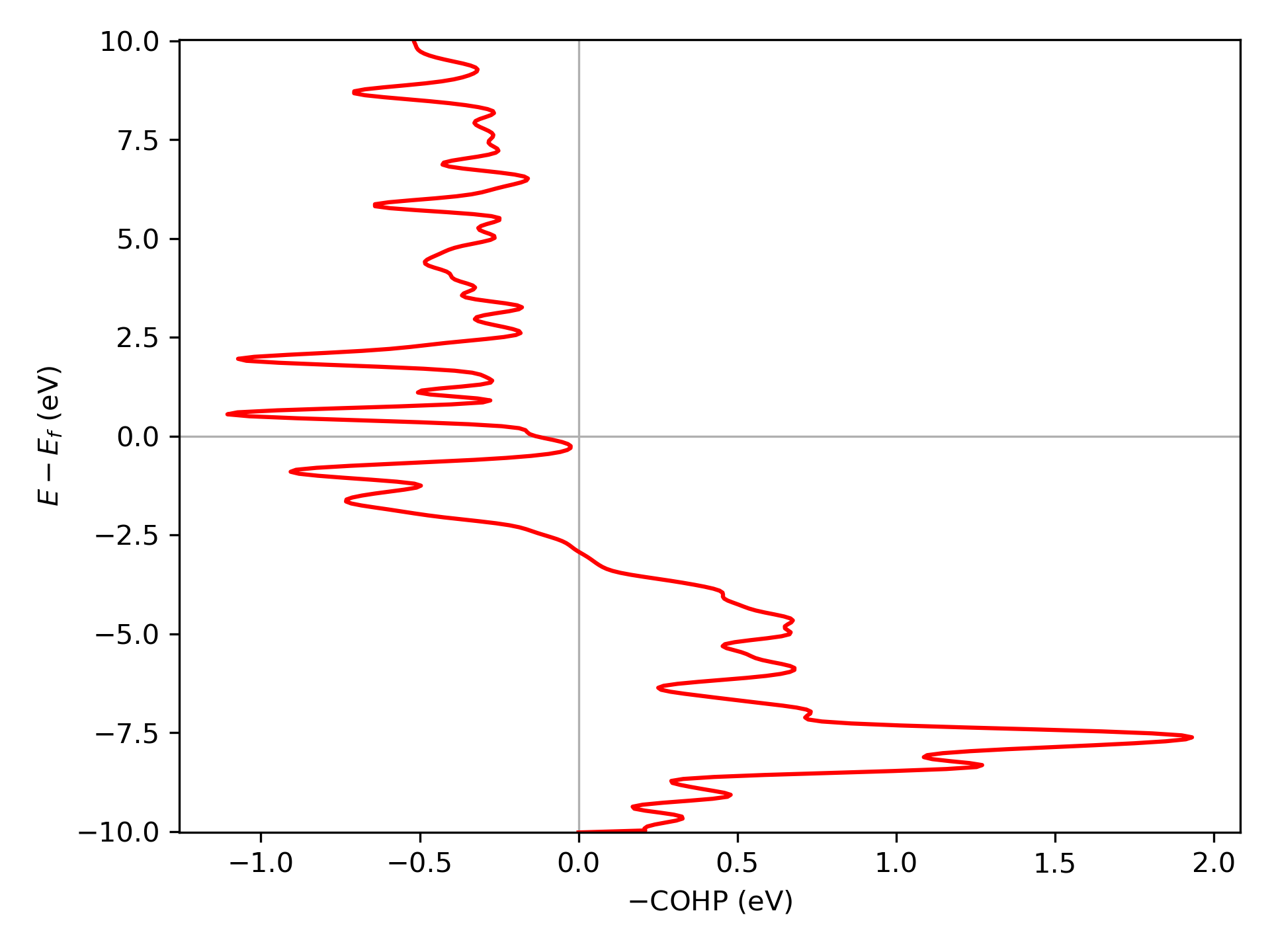} % Scales smoothly to fit the 8.6 cm column box standard
    \caption{The $-\mathrm{COHP}$ spectrum for the nearest-neighbor interfacial Si--N bond between atom 17 (N) and atom 23 (Si) across the 3C--SiC(111)\texorpdfstring{$\parallel$}{||}AlN(0001) heterostructure. The energy axis is referenced to the Fermi level ($E-E_F=0$~eV) where positive values indicate bonding contributions and negative ones antibonding contributions. The spectrum exhibits strong bonding interactions throughout the deep valence region and yields an equilibrium bond length of $1.84$~\AA\ together with a large integrated bond-strength descriptor of $\mathrm{iCOHP}=-5.69694$~eV, consistent with substantial energetic stabilization of the interfacial Si--N bond.}
    \label{fig:sicaln_cohp}
\end{figure}

To quantify the energetic contributions associated with interfacial bond formation, Figure~\ref{fig:sicaln_cohp} presents the $-\mathrm{COHP}$ spectrum for the nearest-neighbor Si--N bond between atom 17 (N) and atom 23 (Si) at the 3C--SiC$\parallel$AlN interface. Unlike the COOP, which evaluates orbital overlap populations, the COHP provides a Hamiltonian-weighted description of bonding and antibonding interactions, enabling direct assessment of their energetic contributions to bond stabilization~\cite{dronskowskiCrystalorbitalHamilton1993}. 

The $-\mathrm{COHP}$ spectrum is dominated by strong bonding contributions throughout the deep valence region below approximately $-3$~eV. The most intense bonding feature reaches a maximum value of approximately $+1.95$~eV near $-7.5$~eV, indicating substantial energetic stabilization associated with Si~$3p$ -- N~$2p$ hybridization. As the energy increases toward the Fermi level, the bonding intensity decreases and a localized antibonding pocket emerges immediately below $E_{\mathrm{F}}$, reaching approximately $-0.9$~eV before rising toward zero at the Fermi level. Although a limited occupied antibonding contribution is present, the spectrum remains overwhelmingly dominated by bonding states across the occupied valence manifold. The localized LOBSTER projection yields an equilibrium interfacial Si--N bond length of $1.84$~\AA. 

Integrating the COHP spectrum up to the Fermi level provides an iCOHP value of $-5.69694~\mathrm{eV}$, consistent with a strongly stabilized covalent interfacial bond~\cite{maintzLOBSTERtoolextract2016}. The large magnitude of the iCOHP indicates that the bonding contributions substantially outweigh the occupied antibonding states identified near the Fermi level. Together with the short equilibrium bond distance, these results demonstrate that the Si--N interface exhibits a robust covalent bonding environment characterized by strong energetic stabilization. Such strong interfacial bonding provides a microscopic electronic basis for the large interfacial force constant ($K_{zz}$) and efficient cross-plane vibrational coupling discussed subsequently for the 3C--SiC$\parallel$AlN heterostructure. The corresponding COOP spectrum presented in Appendix~\ref{sec:SI_COOP} exhibits the same qualitative bonding trends, providing complementary overlap-weighted evidence for the strong covalent character of the interfacial Si--N bond.

\subsubsection{Hamiltonian-Weighted Al\texorpdfstring{$\parallel$}{||}AlN Energy Mapping}\label{subsubsec:alaln-cohp}

\begin{figure}[t!] % Converted to standard single column; forced top-placement override
    \centering
    \includegraphics[width=\columnwidth]{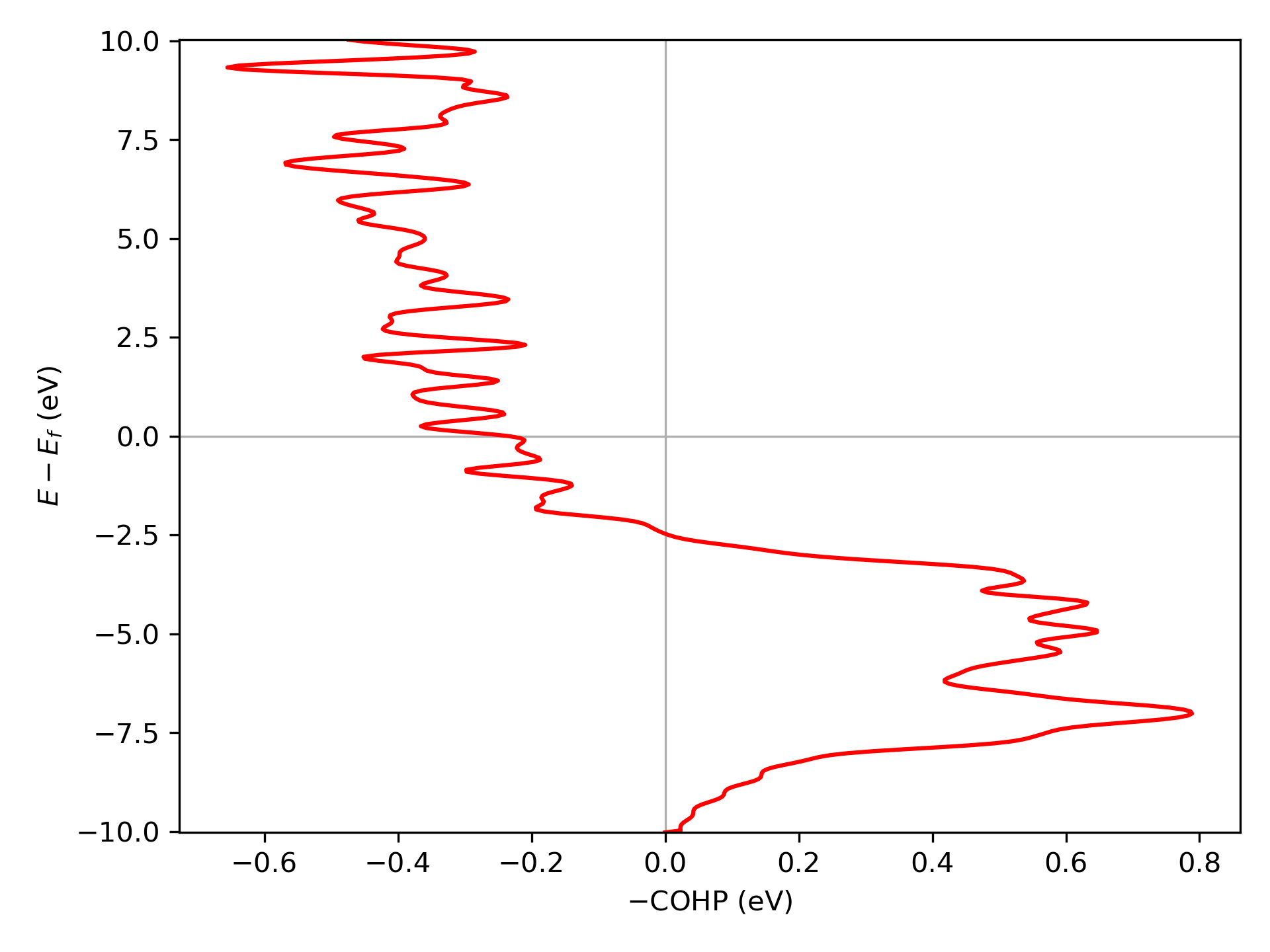} % Scales seamlessly to match the 8.6 cm column rule box
    \caption{Calculated $-\mathrm{COHP}$ spectrum for the nearest-neighbor interfacial Al--N bond between atom N 24 and atom Al 10. The energy scale is aligned relative to the system Fermi level ($E - E_F = 0$~eV). Positive values represent stabilizing chemical bonding. The entry suggests a relaxed equilibrium bond length of $1.88$~\AA\ and a significantly attenuated $\mathrm{iCOHP}$ value of $-4.36570$~eV due to metallic screening below the Fermi edge.}
    \label{fig:alaln_cohp}
\end{figure}

To mathematically isolate the quantum-chemical mechanism of electronic screening, Figure~\ref{fig:alaln_cohp} evaluates the pairwise $-\text{COHP}$ spectrum and explicit local structural parameters for the primary interfacial Al--N bond between atom N 24 and atom Al 10. Following established localized orbital methodologies~\cite{dronskowskiCrystalorbitalHamilton1993}, this Hamiltonian-weighted representation provides strong evidence for the electronic bond-softening effect. The energy-resolved profile demonstrates a significant degradation of the local interatomic potential when compared to the covalent semiconductor baseline. Below $-3.0$~eV, the occupied states display a stabilizing orbital overlap, yet the absolute intensity is muted compared to the 3C--SiC system. The primary hybridization peak reaches a max $-\text{COHP}$ value of just $+0.79$~eV near $-7.0$~eV, confirming a shallower and more compliant interatomic potential landscape. Mirroring the premature zero-interaction crossing discovered in the overlap topology, the $-\text{COHP}$ profile crosses into negative territory near $-2.2$~eV. Within the near-Fermi window from $-2.2$~eV to $E_{\text{F}} = 0$~eV, the occupied states are entirely antibonding~\cite{dronskowskiCrystalorbitalHamilton1993} with the bond exhibiting a destabilizing $-\text{COHP}$ value of $-0.24$~eV at the Fermi edge. These energetic trends are consistent with the corresponding COOP analysis presented in Appendix~\ref{sec:SI_COOP}, which likewise indicates a reduced bonding population and a broader occupied antibonding region for the Al--N interface relative to the Si--N interface.

The precise structural and electronic parameters extracted from the localized LOBSTER matrix projection accompanying the dataset in Figure \ref{fig:alaln_cohp} \cite{maintzLOBSTERtoolextract2016} are as follow. They include an optimized, relaxed equilibrium interfacial bond distance of $1.88$~\AA, yielding a net $\text{iCOHP}$ value of $-4.36570$~eV. Comparing this descriptor against the structurally analogous baseline provides direct evidence of the screening mechanism~\cite{maintzLOBSTERtoolextract2016}. The unshielded, directional covalent Si--N bond achieves a deep integration value of $-5.69694$~eV, whereas the metallic environment pulls the Al--N interaction down to $-4.36570$~eV. This variation represents a $23\%$ quantum orbital reduction in chemical bond energy. This quantitative drop indicates the core hypothesis, namely, that the delocalized free-electron gas of the metal slab floods the interface, populates active antibonding states, and screens the underlying ionic cores~\cite{dronskowskiCrystalorbitalHamilton1993}. This screening alters the interatomic potential, inducing a $23\%$ orbital softening. This quantum-chemical descriptor underpins the mechanical stiffness reduction and subsequent thermal transport boundary degradation evaluated downstream.

\subsection{Real-Space Charge-Density-Difference and Electronic Screening Analysis}\label{subsec:cdd-analysis}

\subsubsection{Localized Electronic Polarization and Bond Constraints across the SiC\texorpdfstring{$\parallel$}{||}AlN Interface}\label{subsubsec:sicaln-cdd}

The semiconductor-semiconductor interface pinned at $z_0 = 15.37$~\AA\ presented in Figure \ref{fig:cdd_sic}) demonstrates the restrictive nature of a covalent environment. The spatial charge redistribution is strictly localized around the chemical bonding plane with the bulk regions of both 3C-SiC and AlN rapidly recovering absolute electronic neutrality. Within this directional framework, mid-point integration yields a significantly lower charge displacement of
\begin{equation}
    \Delta Q_{\mathrm{SiC\rightarrow AlN}} = 0.0357\,e \approx 0.035\,e
\end{equation}
While the net vector points toward the AlN side---consistent with the internal energy alignments governed by the valence band offsets according to the classic Anderson model~\cite{andersonExperimentsGeGaAsheterojunctions1962}---the magnitude of this charge movement is nearly five times smaller than the metallic configuration. This rigid localization reflects the ``locked'' nature of valence electrons within directional $sp^3$ covalent hybrid orbitals, yielding strict constraints described by internal vacuum level rules~\cite{vandewalleTheoreticalstudyband1987}. By preventing long-range electronic spillover, the semiconductor substrate suppresses free-carrier screening, ensuring that the valence charge remains concentrated within a narrow bonding channel.

\subsubsection{Planar-Averaged Charge Density Across the Al\texorpdfstring{$\parallel$}{||}AlN Interface}\label{subsubsec:alaln-cdd}

\begin{figure*}[t!]
    \centering
    % Panel (a): 3C-SiC||AlN Charge Density Difference (Horizontal Arrangement)
    \subfloat[Covalent 3C--SiC(111) \texorpdfstring{$\parallel$}{||} AlN(0001) system.\label{fig:cdd_sic}]{\includegraphics[width=0.48\textwidth]{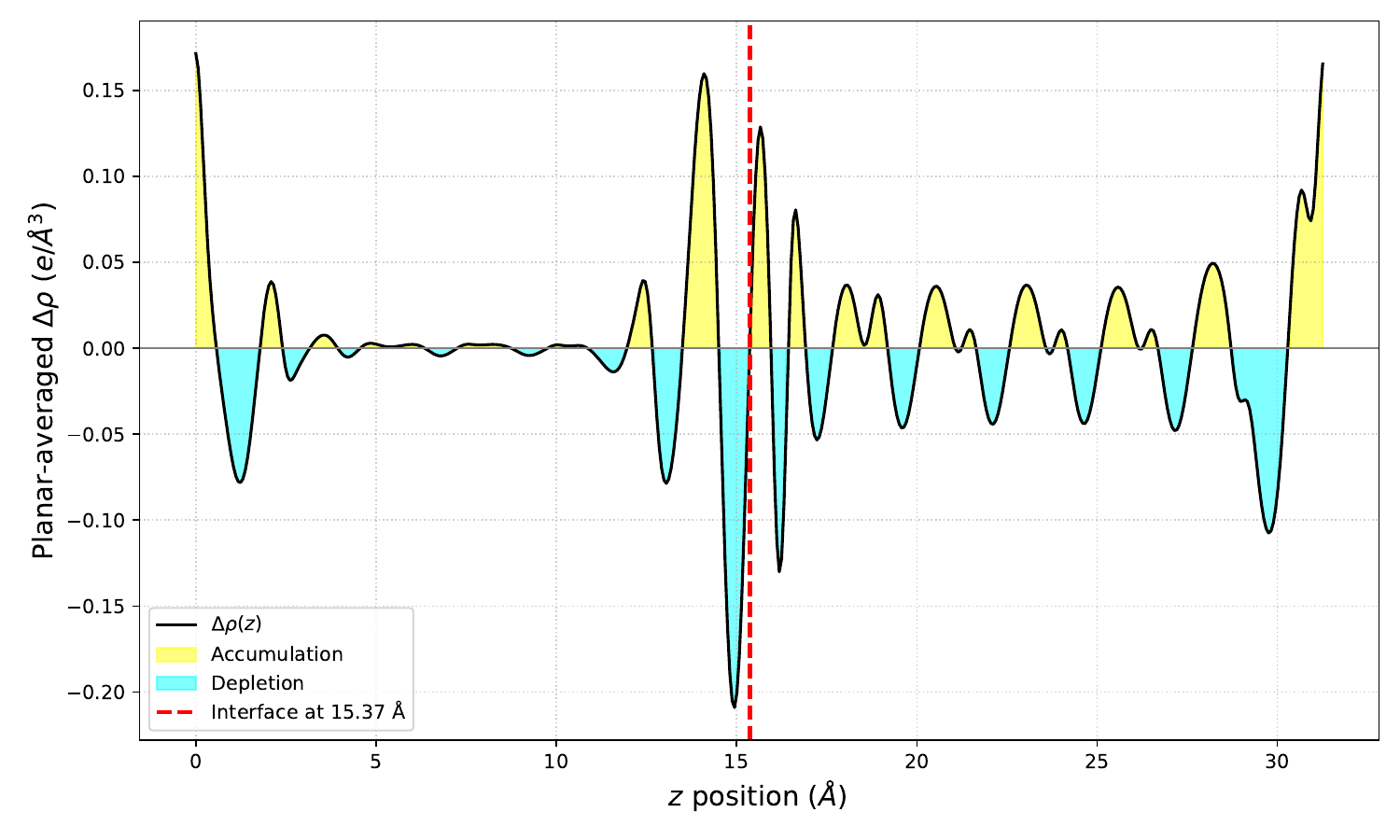}}
    \hfill % Adds horizontal whitespace separation between panel (a) and (b)
    % Panel (b): Al||AlN Charge Density Difference (Horizontal Arrangement)
    \subfloat[Metallic Al(111) \texorpdfstring{$\parallel$}{||} AlN(0001) system.\label{fig:cdd_al}]{\includegraphics[width=0.48\textwidth]{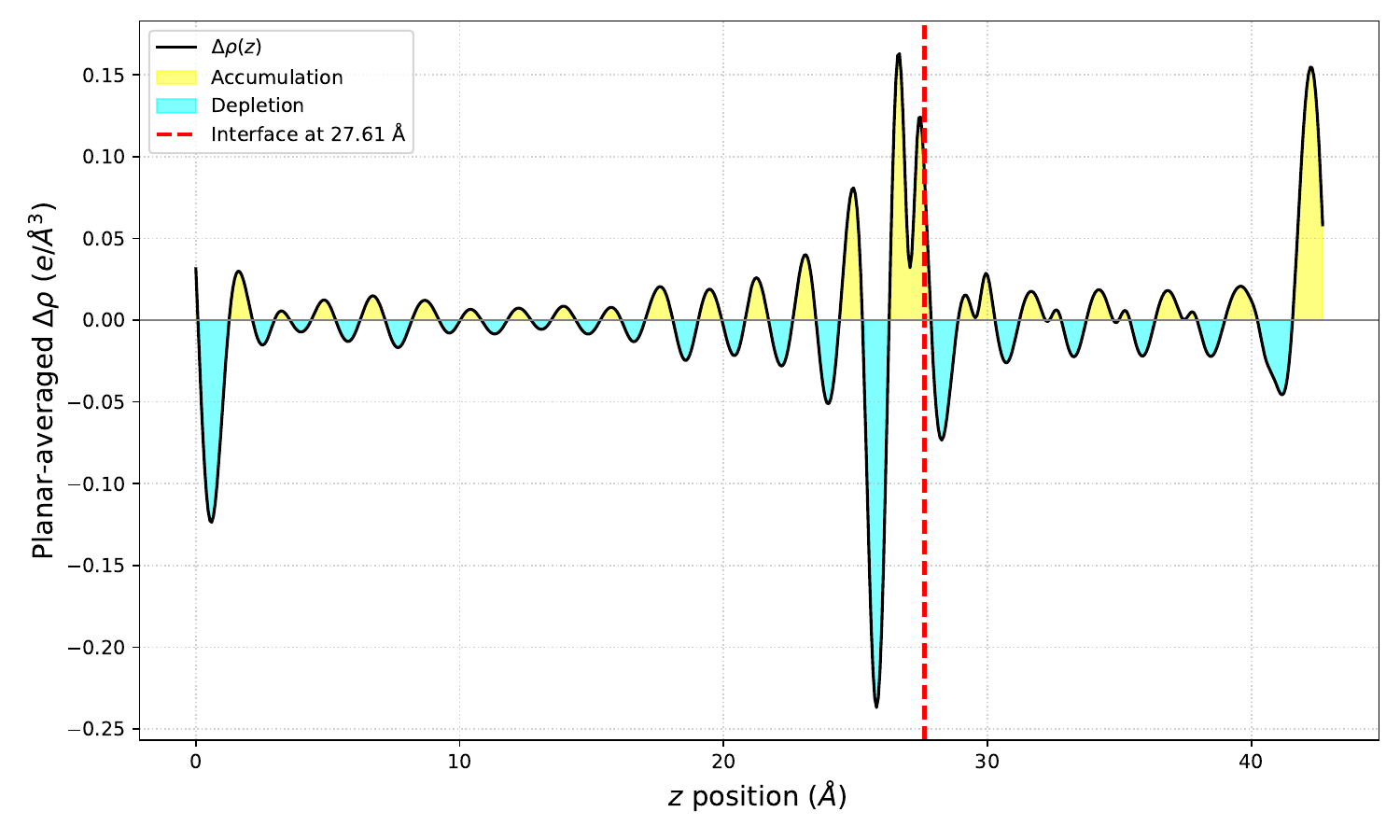}}
    
    % Main Unified Caption
    \caption{$\Delta\rho(z)$ profiles and quantitative transfer values for the two structurally-analogous systems: (a) covalent 3C--SiC(111) \texorpdfstring{$\parallel$}{||} AlN(0001) with the boundary plane pinned at $z_0 = 15.37$~\AA $\:$ and (b) metallic Al(111) \texorpdfstring{$\parallel$}{||} AlN(0001) with the boundary plane pinned at $z_0 = 27.61$~\AA. Yellow shaded regions correspond to spatial charge accumulation, while light blue shaded domains denote charge depletion. The profiles provide a real-space visualization of electronic screening, contrasting localized covalent charge sharing against substantial metallic spillover and long-range Friedel oscillations.}
    \label{fig:interface_cdd}
\end{figure*}

To map the real-space electronic redistribution driving the bond-softening mechanism, the planar-averaged charge density difference ($\Delta\rho(z)$) is calculated across the two heterostructures in Figure \ref{fig:interface_cdd}. By analyzing the structural plane using a precise atomic midpoint integration method, how many electrons cross the interface boundary can be tracked. In these representations, spatial regions of charge accumulation are shaded in yellow, while areas of charge depletion are shaded in light blue, providing a direct visual index of electronic polarization and screening efficiency.

As plotted in Figure \ref{fig:cdd_al}), the metal--semiconductor interface pinned at $z_0 = 27.61$~\AA\ triggers an intense electronic response. The delocalized aluminum ``electronic sea'' acts as a highly compliant electronic donor~\cite{finnistheorymetalceramic1996}. Moving away from the interface into the bulk metal, the $\Delta\rho(z)$ profile resolves into explicit quantum mechanical wiggles. These features represent classic Friedel oscillations, a fundamental screening property of free-electron metals responding to localized potential perturbations, as described by the Jellium model~\cite{langTheoryMetalSurfaces1970}. Integrating this cross-plane distribution reveals a substantial net charge transfer, $\Delta Q_{\mathrm{Al\rightarrow AlN}} $, across the geometric boundary, i.e.,
\begin{equation}
    \Delta Q_{\mathrm{Al\rightarrow AlN}} = 0.19\,e \approx 0.194\,e
\end{equation}
This large charge displacement moves directly from the metal slab into the polar semiconductor matrix. This intense migration is driven by the high polarizability of the aluminum conduction bath responding to the strong electronegativity of the nitrogen termination plane~\cite{northrupAtomicstructurestability1997}. Rather than forming a localized covalent bond, this substantial charge injection floods the interface zone. This accumulation screens the underlying ionic cores and forces the premature occupation of antibonding states verified in our LOBSTER analysis, providing a clear visual origin of the electronic screening effect.

\subsubsection{Comparison of Real-Space Screening Mechanics}\label{subsubsec:cdd-synthesis}

Comparing these two systems shows that while the nitrogen-terminated AlN side acts as a universal electronic acceptor, the specific electronic environment of the adjacent side governs the bonding topology. The metallic side provides a larger charge injection compared to the semiconductor by a factor of
\begin{equation}
    \frac{\Delta Q_{\mathrm{Al\parallel AlN}}}{\Delta Q_{\mathrm{SiC\parallel AlN}}} \approx 5.6
\end{equation}
This more than five-fold difference in charge transfer provides a direct, real-space measure of electronic screening efficiency~\cite{finnistheorymetalceramic1996}. This significant electronic mismatch strongly supports the core hypothesis. For the semiconductor-insulator (SiC$\parallel$AlN) heterostructure, charge localization at the interface preserves a deep potential well and rigid interatomic force constants. For the metal-insulator (Al$\parallel$AlN) heterostructure, the overflow of delocalized electrons at the interface screens the local atomic coordinates, softening the potential well~\cite{tersoffSchottkyBarrierHeights1984, tungChemicalBondingFermi2000}. This real-space electronic screening underlies the macroscopic thermal transport evaluated in subsequent sections.

\subsection{Interfacial Electrostatic Potential and Dipole Moment Analysis}\label{subsec:dipole-analysis}

\subsubsection{Interfacial Dipole Moments and Electrostatic Polarization} \label{subsubsec:interface-dipole} To quantify the electrostatic consequences of the charge redistribution identified in Figure~\ref{fig:interface_cdd}, the integrated interfacial dipole moments were evaluated for both heterostructures. These dipole moments provide a quantitative measure of the net charge displacement induced by interfacial bonding and polarization. For the 3C--SiC(111)$\parallel$AlN(0001) heterostructure, with the interface located at $z_0 = 15.3700$~\AA, integration of the dipole-density profile yields \begin{equation} \mu_{\mathrm{SiC\parallel AlN}} = 0.75\,\mathrm{Debye}. \end{equation} The small dipole moment indicates that charge redistribution remains highly localized near the Si--N bonding plane. Because 3C--SiC is a covalent semiconductor, its valence electrons remain largely confined within directional bonds and therefore exhibit limited long-range screening capability~\cite{lambrechtElectronicStructureBonding1991}. The resulting electrostatic response is dominated by localized charge sharing across the interface. In contrast, the Al(111)$\parallel$AlN(0001) heterostructure, with the interface located at $z_0 = 27.6100$~\AA, exhibits a substantially larger integrated dipole moment \begin{equation} \mu_{\mathrm{Al\parallel AlN}} = 16.8\,\mathrm{Debye}. \end{equation} This value is more than twenty-two times larger than that observed for the SiC$\parallel$AlN interface. The enhanced polarization originates from the delocalized conduction electrons within metallic Al, which respond collectively to the polar Al--N termination plane and redistribute charge over a larger spatial region~\cite{langTheoryMetalSurfaces1970}. This behavior is consistent with the charge-accumulation and charge-depletion patterns observed in Figure~\ref{fig:interface_cdd}. The large difference between the two dipole moments demonstrates that the electronic environment adjacent to the AlN layer strongly influences the interfacial electrostatic landscape. While the semiconducting SiC side produces only a localized dipolar response, the metallic Al side generates a much stronger polarization field. This enhanced electrostatic screening is consistent with the reduced iCOHP values discussed previously and provides additional evidence that the metallic environment weakens the effective interatomic potential. The resulting electronic softening contributes to the reduction in interfacial stiffness and thermal transport performance discussed in the following sections.

\subsection{Interfacial Phonon Spectral Overlap Analysis}\label{subsec:spectral-overlap}

\subsubsection{SiC\texorpdfstring{$\parallel$}{||}AlN Interface}\label{subsubsec:sicaln-overlap}

\begin{figure*}[t!] % Anchors cleanly at the top of the page for perfect horizontal layout consistency
    \centering
    % Panel (a): 3C-SiC||AlN Phonon Overlap (Horizontal Arrangement)
    \subfloat[Covalent 3C--SiC(111) \texorpdfstring{$\parallel$}{||} AlN(0001) system.\label{fig:overlap_sic}]{\includegraphics[width=0.48\textwidth]{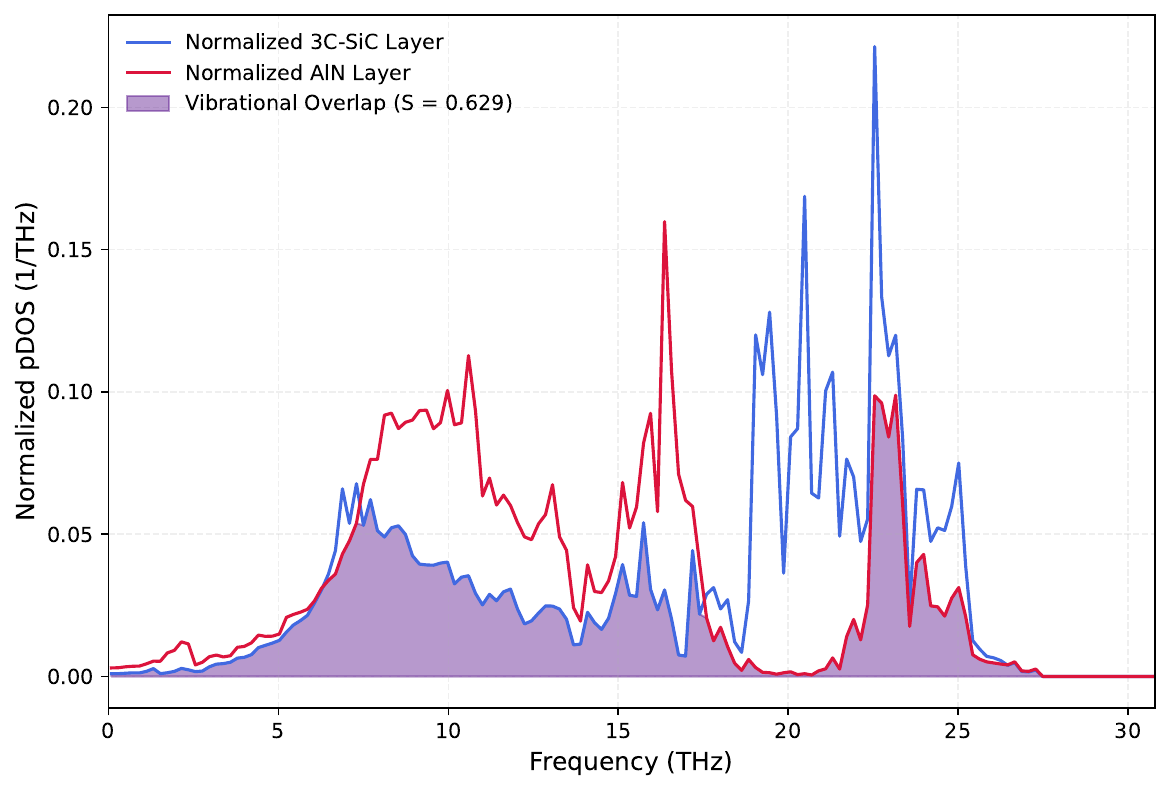}}
    \hfill % Adds horizontal whitespace separation between panel (a) and (b)
    % Panel (b): Al||AlN Phonon Overlap (Horizontal Arrangement)
    \subfloat[Metallic Al(111) \texorpdfstring{$\parallel$}{||} AlN(0001) system.\label{fig:overlap_al}]{\includegraphics[width=0.48\textwidth]{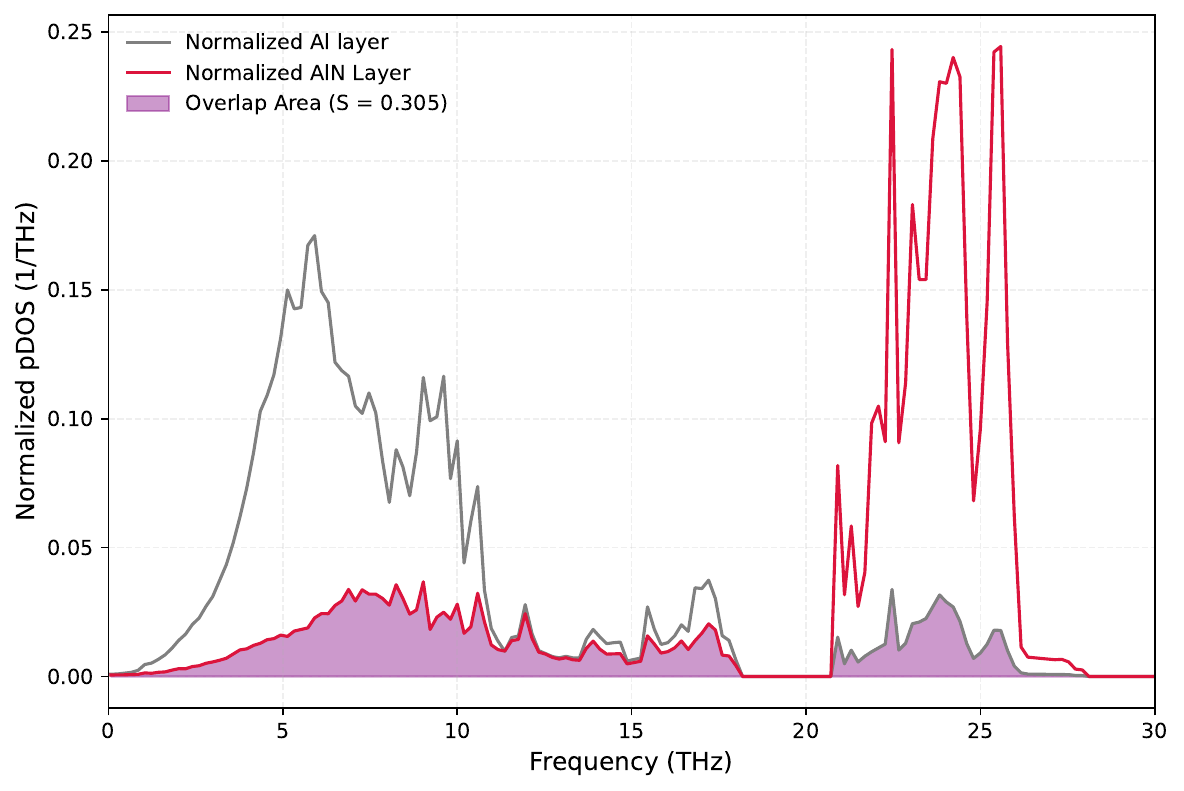}}
    
    % Main Unified Caption (Guaranteed to render completely on a single page)
    \caption{Calculated normalized atom-projected pDOS and spectral overlap, $S$, profiles for the two heterostructures: (a) covalent 3C--SiC(111) \texorpdfstring{$\parallel$}{||} AlN(0001) yielding an overlap of $S = 0.63$ and (b) metallic Al(111) \texorpdfstring{$\parallel$}{||} AlN(0001) exhibiting a significantly reduced overlap of $S = 0.30$. Shaded portions represent the pointwise spectral minimum ($\min[D_1(\omega), D_2(\omega)]$), tracking the active elastic energy transmission pathways across each boundary.}
    \label{fig:spectral_overlap}
\end{figure*}

To establish a mathematically rigorous validation of the cross-plane lattice dynamics, the spectral overlap, $S$ (Eq. (\ref{eq:spectraloverlap})), is calculated for both heterostructures based on the normalized atom-projected phonon densities of states (pDOS). As presented in Figure \ref{fig:spectral_overlap}, $S$ scales strictly from 0 (complete vibrational isolation) to 1 (perfect spectral matching), acting as an indicator of available elastic transmission channels. The frequency-resolved transmission pathways are mapped across the interface planes by shading the pointwise spectral minimum between a heterostructure's SiC-- or Al--side and the opposite AlN--side.

As shown in Figure \ref{fig:overlap_sic}), the semiconductor-semiconductor interface has excellent vibrational compatibility, yielding an exceptionally high spectral overlap value of
\begin{equation}
    S_{\mathrm{SiC\parallel AlN}} = 0.63  % 0.63 
\end{equation}
Evaluating the localized cross-plane pDOS shows that the shared modes span the entire frequency spectrum, continuing past 25~THz. The interfacial silicon and nitrogen atoms vibrate in synchronization. This strong match indicates that the rigid, directional $sp^3$ covalent bonding identified in the LOBSTER analysis is more than a static chemical feature; it serves as the linkage that maintains a stiff potential well. By supporting high-frequency optical modes across the interface, this covalent bridge prevents localized wave reflection and enables efficient, phonon transmission across the heterostructure, which is highly consistent with classic grain boundary and epitaxial semiconductor lattice dynamics studies~\cite{crocombetteMultiscalemodelingthermal2009}.

\subsubsection{Al\texorpdfstring{$\parallel$}{||}AlN Interface}\label{subsubsec:alaln-overlap}

The metal-semiconductor configuration plotted in Figure  \ref{fig:overlap_al}) exhibits a pronounced spectral decoupling, dropping to an isolated spectral overlap value of
\begin{equation}
    S_{\mathrm{Al\parallel AlN}} = 0.30 % 0.30 
\end{equation}
This represents a more than two-fold reduction in shared vibrational channels compared to the covalent baseline. The frequency-resolved pDOS reveals the emergence of an intermediate-frequency transmission gap between approximately 11 and 21 THz, where the overlap function approaches zero. This reduction in vibrational compatibility is consistent with the weakened interfacial Al--N bonding identified by the COHP/iCOHP analysis. As the interfacial bond softens, the ability of the interface to support coupled vibrational transmission is reduced, leading to fewer available phonon transmission channels and lower thermal boundary conductance.

\subsubsection{Electronic Screening versus Vibrational Overlap}\label{subsubsec:overlap-tradeoff}

A comparative synthesis of these two configurations identifies a fundamental physics trade-off at the heart of wide-bandgap microelectronic interface design. The metallic aluminum environment provides excellent electronic screening, but this delocalized electronic sea screens the core ionic coordinates and creates a significant cross-plane vibrational and, thus, thermal bottleneck. Conversely, the covalent semiconductor side provides poor long-range electronic screening, but its directional electron localization preserves a rigid atomic bridge that enables excellent thermal coupling. This two-fold difference in vibrational overlap provides direct, quantitative proof that the local electronic environment of a side regulates its macroscopic thermal efficiency.

\subsection{Interface Mechanical Stiffness (\texorpdfstring{$K_{zz}$}{Kzz}) and Bond-Coupling Dynamics}\label{subsec:force-stiffness}

\subsubsection{SiC\texorpdfstring{$\parallel$}{||}AlN Interface}\label{subsubsec:sicaln-stiffness}

To establish the critical mechanical link connecting the orbital-level quantum configurations with real-space lattice dynamics, the cross-plane vertical force constants ($K_{zz}$) are systematically extracted from the real-space harmonic interatomic force constant matrices~\cite{parlinskiFirstPrinciplesDeterminationSoft1997, togoFirstprinciplesphonon2015}. This structural descriptor represents the physical curvature of the local potential energy surface along the interface normal, providing a direct quantitative measurement of the atomic spring resistance against cross-plane compressive or tensile lattice vibrations~\cite{woolfsonSolidstatephysics1973, barisicVariationalstudyHolstein2002}. The covalent semiconductor-semiconductor interface preserves a highly rigid mechanical connection. The cross-plane second-order force constant tensor component calculated between the interfacial silicon and nitrogen atom pair yields a vertical stiffness value of
\begin{equation}
    K_{zz}^{\mathrm{SiC\parallel AlN}} = 0.54\,\mathrm{eV/\mathring{A}}^2
\end{equation}
This high value demonstrates that when valence electrons are localized into directional covalent bond paths, they create a steep, highly stable potential energy well~\cite{barisicVariationalstudyHolstein2002}. This robust mechanical stiffness matches the high energy threshold of the localized Si--N interfacial bond verified through the LOBSTER analysis ($\mathrm{iCOHP} = -5.69694$~eV). By locking the interfacial plane into a rigid, non-compliant vibrational network, the preserved structural stiffness supports high-frequency optical phonon transmission across the interface without triggering significant interfacial backscattering or high-frequency phonon reflection ~\cite{hellmanTemperaturedependenteffectivethirdorder2013}.

\subsubsection{Al\texorpdfstring{$\parallel$}{||}AlN Interface}\label{subsubsec:alaln-stiffness}

In contrast, transitioning the adjacent side to a delocalized metallic environment triggers a significant mechanical degradation at the boundary layer, as mapped in Figure \ref{fig:overlap_al}). The vertical out-of-plane force constant calculated between the interfacial aluminum and nitrogen atom pair drops pronouncedally to a compliant limit of
\begin{equation}
    K_{zz}^{\mathrm{Al\parallel AlN}} = 0.10\,\mathrm{eV/\text{\AA}}^2
\end{equation}
This mechanical shift represents a more than 5-fold reduction in the structural spring stiffness relative to the covalent semiconductor baseline. While the energetic LOBSTER analysis revealed that the primary Al--N bond retains $76.6\%$ of its chemical bonding energy due to close atomic proximity ($\mathrm{iCOHP} = -4.36570$~eV), its mechanical spring resistance reductions by more than a factor of five. This significant decoupling reveals the structural impact of the delocalized electronic sea. The substantial charge spillover ($\Delta Q = 0.19\,e$) and wide cross-plane dipole field ($\mu = 16.8$~Debye) screen the underlying ionic cores, flattening the cross-plane potential energy landscape~\cite{barisicVariationalstudyHolstein2002}. The metallic interface serves as a mechanically compliant, acoustically soft buffer zone that cannot sustain high-frequency force restorations, explaining the open unbridged phonon gap discovered in the system lattice dynamics.

\subsubsection{Interfacial Bond-Coupling Constant (\texorpdfstring{$\alpha$}{alpha}) as a Predictive Descriptor}\label{subsubsec:alpha-formulation}

To bridge these traditionally isolated parameters, the interfacial bond-coupling constant, $\alpha$, defined in Eq. (\ref{eq:alpha}) is evaluated for each heterostructure. It reveals a major discrepancy in how efficiently chemical bond energy is converted into structural force restoration across the two distinct electronic baths, namely,
\begin{equation}
    \alpha_{\mathrm{SiC\parallel AlN}} = \frac{0.54\,\mathrm{eV/\text{\AA}}^2}{|-5.69694\,\mathrm{eV}|} = 0.095\,\text{\AA}^{-2}
\end{equation}
\begin{equation}
    \alpha_{\mathrm{Al\parallel AlN}} = \frac{0.10\,\mathrm{eV/\text{\AA}}^2}{|-4.36570\,\mathrm{eV}|} = 0.0234\,\text{\AA}^{-2}
\end{equation}
This shows an pronounced $75\%$ reduction in $\alpha$ when transitioning from a localized covalent semiconductor to a delocalized metal. This significant drop provides compelling evidence for the central hypothesis: classical mass-mismatch approximations are insufficient because they remain blind to local quantum chemistry. The surrounding electronic environment acts as a tunable gate that strongly influences structural response. In the covalent system, the tightly bound electron configuration achieves an efficient energy-to-stiffness conversion factor, while in the metallic system, electronic screening disrupts this mechanical conversion efficiency. This mechanical reduction underpins the macroscopic thermal resistance gaps evaluated across next-generation wide-bandgap microelectronics.

\subsubsection{Thermal Conductance and Interface Descriptors}\label{subsubsec:thermal-conductance}

To complete the predictive framework of the structurally-analogous-interface approach, the mode-resolved phonon transmission functions are evaluated within the harmonic Landauer formalism to yield macroscopic interfacial thermal conductance $G$ values at room temperature ($300$~K)~\cite{swartzThermalBoundaryResistance1989}. The applicability of the harmonic approximation is discussed in Appendix~\ref{app:landauer}. These results, along with the structural, electronic, and vibrational tracking metrics compiled above, are summarized in Table~\ref{tab:descriptor_matrix}. 

Evaluating these macroscopic transport metrics shows that the AlN heterostructure with a semiconducting (SiC) side achieves a robust thermal boundary conductance of
\begin{equation}
    G_{\mathrm{SiC\parallel AlN}} = 288\,\mathrm{MW\,m^{-2}\,K^{-1}}
\end{equation}
This high conductance serves as the baseline benchmark for an unshielded interface environment. By restricting free-carrier spillover, the rigid directional bonds maximize acoustic-optical phonon branch alignment, allowing near-ballistic cross-plane thermal dissipation, which is consistent with advanced atomistic simulations and studies of semiconductor-insulator junctions~\cite{hopkinsThermalTransportSolid2013, swartzThermalBoundaryResistance1989}.

In contrast, the metallic environment within the AlN heterostructure with a metallic (Al) side introduces a thermal transport penalty, dragging the interfacial conductance down to a reduced value of
\begin{equation}
    G_{\mathrm{Al\parallel AlN}} = 189\,\mathrm{MW\,m^{-2}\,K^{-1}}
\end{equation}
This change registers a measured $99.3\,\mathrm{MW\,m^{-2}\,K^{-1}}$ ($34.5\%$) drop in macroscopic thermal efficiency. This degradation occurs despite the negligible mass discrepancy between the two crystalline systems ($\Delta m_{\mathrm{Al-Si}} < 4\%$), which directly exposes the limitations of classical continuum formulations like the acoustic mismatch model (AMM) or diffuse mismatch model (DMM), which rely strictly on bulk acoustic properties and assume a step-function junction~\cite{swartzThermalBoundaryResistance1989}. 

It is worth noting that the evaluation of macroscopic thermal boundary conductance, $G$, at room temperature ($300$~K) within the harmonic Landauer limit intentionally omits higher-order anharmonic pathways, such as multi-phonon scattering directly at the interface plane. At elevated temperatures, inelastic phonon-phonon interactions introduce localized transport corrections. However, within the controlled framework of our structurally-analogous-interface paradigm, the harmonic approximation is deliberately maintained to isolate the static electronic screening of the underlying interatomic potential. By preserving a noise-free, purely vibrational baseline, we prevent temperature-dependent, non-equilibrium anharmonic scattering noise from masking the upstream quantum-chemical mechanics. This treatment ensures that the calculated variations in $G$ are a direct manifestation of orbital bond softening and mechanical stiffness collapse, providing a clean baseline for our prescriptive electronic-screening thesis. Similarly, while conduction electrons carry 95--97\% of the thermal energy within bulk Al, the wide band gap of AlN suppresses direct cross-plane electronic transmission across the $\text{Al}(111)\parallel\text{AlN}(0001)$ boundary (see Appendix~\ref{app:landauer}). Thermal energy arriving via the metallic electron bath must, therefore, convert into interfacial lattice vibrations before crossing the junction, leaving the softened cross-plane stiffness ($K_{zz}$) as the rate-limiting vibrational bottleneck. Resolving the full non-equilibrium interplay between hot-electron relaxation, localized electron-phonon energy exchange ($G_{\text{ep}}$), and cross-plane phonon transport requires a unified thermodynamic treatment beyond the static harmonic limit. Extending this first-principles baseline into a non-equilibrium framework---specifically using the steepest-entropy-ascent quantum thermodynamics (SEAQT) formalism to couple electronic and phononic state evolution---is the subject of an accompanying paper in preparation.

Table~\ref{tab:descriptor_matrix} maps out the complete physical mechanism: the transition to a delocalized electronic sea triggers a $23\%$ orbital bond softening ($|\mathrm{iCOHP}|$), which scales into an $80\%$ mechanical reduction of the out-of-plane restoring force ($K_{zz}$). This mechanical decoupling cuts the active phonon transmission channels in half ($S = 0.30$), establishing the thermal boundary bottleneck observed macroscopically~\cite{hellmanTemperaturedependenteffectivethirdorder2013}, while values for $\alpha$ are indicative of the quantum-chemical phenomena that affect the thermal management of wide-bandgap semiconductors. Rather than relying on computationally intensive lattice-dynamical or molecular-dynamic runs to estimate acoustic matching, an engineer can use localized orbital bond population metrics derived from static DFT and LOBSTER calculations to estimate structural cross-plane stiffness and subsequent thermal boundary penalties~\cite{hopkinsThermalTransportSolid2013}. Treating the electronic environment as a tunable variable provides a prescriptive route for modulating interfacial thermal conductance through electronic-environment engineering.

\begin{table*}[t!] % Converted to table* to span cleanly across both columns
    \centering
    \caption{Consolidated descriptor summary tracking the transition from a localized covalent environment to a delocalized metallic screening bath at 300~K.}
    \label{tab:descriptor_matrix}
    \begin{tabular*}{\textwidth}{@{\extracolsep{\fill}}lccccc} % Spreads natively across both columns without a resize box
    \hline\hline
    \textbf{Interface System} & \textbf{Phonon Overlap} & \textbf{Bond Energy} & \textbf{Bond Stiffness} & \textbf{Coupling Constant} & \textbf{Thermal Conductance} \\
     & ($S$) & ($|\mathrm{iCOHP}|$, eV) & ($K_{zz}$, $\mathrm{eV/\text{\AA}^2}$) & ($\alpha$, $\text{\AA}^{-2}$) & ($G$, $\mathrm{MW\,m^{-2}\,K^{-1}}$) \\ \hline
    \textbf{3C-SiC \texorpdfstring{$\parallel$}{||} AlN} & 0.63 & 5.7& 0.54& 0.095 & 288\\
    \textbf{Al(111) \texorpdfstring{$\parallel$}{||} AlN} & 0.30 & 4.37& 0.10& 0.0234 & 189 \\ \hline
    \textbf{Performance Shift} & \textbf{-51.58\%} & \textbf{-23\%} & \textbf{-81\%} & \textbf{-75\%} & \textbf{-34.5\%} \\ \hline\hline
    \end{tabular*}
\end{table*}

\subsubsection{Quantum Chemistry and Phonon Energy Transport}\label{subsubsec:mechanistic-synthesis}

The structurally analogous interface approach presented here bridges the gap between quantum-chemical orbital states and macroscopic lattice thermal dynamics. It addresses a major challenge in interface science: the tendency to treat electronic environments and vibrational transport within separate, independent modeling silos~\cite{hopkinsThermalTransportSolid2013, swartzThermalBoundaryResistance1989}. Traditional thermal management models focus heavily on bulk properties or mass discrepancies, leaving them unable to capture the subtle effects of the local quantum-chemical environment~\cite{hellmanTemperaturedependenteffectivethirdorder2013}. Prior literature contains zero papers explicitly mapping how metallic screening, quantified by the $\mathrm{iCOHP}$ descriptor, translates into real-space force constant variations that drive spectral phonon mismatch. By defining the interfacial bond-coupling constant ($\alpha = K_{zz} / |\mathrm{iCOHP}|$), this study unifies these concepts, creating a chemically based tool for interpreting thermal transport across heterostructure interfaces.

The comparisons made here yield three primary findings that reveal the mechanics of the interface boundary, namely, 
\begin{itemize}
    \item \textbf{The ``Mechanical Efficiency'' Gap:} While the integrated orbital bond energy ($|\mathrm{iCOHP}|$) decreases by only $23\%$ when transitioning from the covalent Si--N interface to the metallic Al--N environment, the cross-plane mechanical spring stiffness ($K_{zz}$) sees a 5-fold reduction (dropping from $0.54$ to $0.10\,\mathrm{eV/\text{\AA}^2}$). This demonstrates that chemical bond strength alone does not dictate lattice thermal transport. The conversion efficiency of electronic energy into structural rigidity depends heavily on the nature of the surrounding electronic environment.
    \item {$\boldsymbol{\alpha}$ \textbf{as the Core Evidence of Electronic Screening:}} The more than four-fold reduction in the coupling constant---falling from $\alpha_{\mathrm{SiC\parallel AlN}} = 0.095\,\text{\AA}^{-2}$ in the localized covalent matrix down to $\alpha_{\mathrm{Al\parallel AlN}} = 0.0234\,\text{\AA}^{-2}$ in the delocalized metallic environment---provides direct evidence of electronic screening. The delocalized free-electron gas of the metal slab redistributes available bond energy. By filling antibonding states and screening the underlying core potentials, this electronic screening suppresses the interatomic restoring forces. This screening effectively reduces the ability of interface bonds to transmit high-frequency vibrations.
    \item \textbf{The Macroscopic Thermal Penalty:} This mechanical softening alters the cross-plane potential wells, opening an interface-induced phonon gap between $11$ and $21$~THz. This gap drives a more than two-fold drop in the phonon spectral overlap factor ($S = 0.63$ vs. $0.30$), which translates into a major macro-scale thermal performance penalty of $99.3\,\mathrm{MW\,m^{-2}\,K^{-1}}$ at the metallic interface boundary~\cite{swartzThermalBoundaryResistance1989}.
\end{itemize}

This framework establishes the descriptor $\alpha$ as a useful metric for predicting interfacial thermal matching. A high $\alpha$ coefficient identifies an unshielded, localized ``Rigid Bridge'' that preserves stiff potential curves to support near-ballistic high-frequency phonon transmission. Conversely, a suppressed $\alpha$ value signals a screened ``softened interface'' characterized by intense localized wave scattering and decoupled lattice transport~\cite{schellingComparisonatomiclevelsimulation2002}. By showing that the transition from a covalent to a metallic side triggers a significant mechanical reduction at the boundary, this framework provides an alternative to traditional empirical fitting methods. It provides materials scientists with an explicit, prescriptive route to engineer macroscopic thermal conductance by treating the local electronic environment as a tunable variable for vibrational matching.

\section{Conclusions} \label{sec:conclusions}

The findings presented here reveal a fundamental electronic screening paradox that challenges traditional continuum modeling paradigms. DFT and chemical bonding populations derived from the LOBSTER framework demonstrate that the free-electron bath of the metallic Al side triggers a substantial charge spillover ($\Delta Q = 0.19\,e$) and a prominent macroscopic dipole moment ($\mu = 16.8$~\textrm{Debye}). Rather than participating in localized, directional charge sharing, these delocalized electrons occupy available anti-bonding states beneath the Fermi level, actively screening the core ionic potentials of the interfacial Al--N pairs. This screening induces a $23\%$ softening in the quantum-chemical orbital binding energy ($|\mathrm{iCOHP}|$).

When translated into real-space lattice dynamics, this electronic bond softening scales into a large 5-fold reduction in the cross-plane mechanical spring stiffness ($K_{zz}$), dropping from $0.54\,\mathrm{eV/\text{\AA}^2}$ in the covalent matrix down to $0.10\,\mathrm{eV/\text{\AA}^2}$ in the screened metallic system. This significant degradation opens an interface-induced phonon bandgap between $11$ and $21$~THz, which cuts the available elastic transmission channels and the phonon spectral overlap factor in half ($S = 0.30$ vs. $0.63$). As a consequence, the metallic boundary acts as an acoustic thermal mirror, giving rise to a macroscopic Landauer thermal conductance penalty of $99.3\,\mathrm{MW\,m^{-2}\,K^{-1}}$ compared to the highly optimized, unshielded $\mathrm{SiC\parallel AlN}$ baseline ($G = 288\,\mathrm{MW\,m^{-2}\,K^{-1}}$).

To unify these traditionally separated domains, the interfacial bond-coupling constant ($\alpha$) is introduced. By mapping the exact conversion efficiency of quantum-chemical bonding energy into structural restoring forces, this parameter established that covalent networks are more than 4-fold more efficient at sustaining cross-plane stiffness than metal-semiconductor configurations. This metric provides a prescriptive descriptor for predicting interfacial thermal matching directly from static orbital configurations, bypassing the requirement for long-form lattice-dynamical or molecular-dynamic calculations.

More fundamentally, the present results demonstrate that interfacial thermal transport cannot be understood by examining Al--N and Si--N bonds as isolated chemical entities. The transport behavior of these bonds is not determined solely by their local chemistry, structural arrangement, or atomic masses. Instead, the surrounding electronic environment governs the degree of electronic screening acting upon the interfacial bond network. In the covalent 3C-SiC(111)||AlN(0001) interface, the localized electronic bath preserves strong directional bonding, high restoring forces, and efficient phonon transmission. In contrast, the delocalized free-electron bath of Al(111)||AlN(0001) screens the interatomic potential, softens the bond network, suppresses lattice stiffness, and reduces the availability of vibrational transmission channels. The observed differences in thermal conductance therefore arise not because Al--N and Si--N bonds are intrinsically different thermal transport media, but because they are embedded within fundamentally different electronic environments.

This work therefore shifts the interpretation of interfacial heat transport from a bond-centered perspective to an electronic-environment-centered perspective. Structural mismatch, atomic mass disparity, bond strength, phonon spectra, and thermal boundary conductance should be viewed as downstream manifestations of a more fundamental controlling variable: the local electronic environment and its associated screening of the interatomic potential. Within this framework, electronic screening emerges as the primary upstream mechanism linking electronic structure to lattice dynamics and ultimately to interfacial heat flow.

Ultimately, this study demonstrates that the local electronic environment at a heterostructure interface operates as the primary upstream gate governing interfacial bond stiffness, phonon transmission, and lattice thermal transport. Treating the electronic sea as an engineering variable provides a foundational framework for optimizing heat dissipation across next-generation, high-power, wide-bandgap microelectronic architectures.

\section*{Data Availability}
The data that support the findings of this study are available from the corresponding author upon reasonable request. The raw crystal structures, calculated charge densities, and interatomic force constant matrices can be fully reproduced using the electronic structure parameters and software packages detailed in Section III.

\section*{Acknowledgments}

The authors thank the Advanced Research Computing (ARC) at Virginia Tech for providing the computational resources and technical support that have contributed to the results reported here.

%\section*{Author Contributions}

\appendix

%\begin{appendices}

\section{Crystal Orbital Overlap Population (COOP) Analysis} \label{sec:SI_COOP}
The COOP analysis is provided in the Appendix because it conveys bonding trends that are qualitatively consistent with those obtained from the COHP and iCOHP analyses discussed in the main text. While COOP provides overlap-weighted bonding information, COHP provides the energetically weighted bonding descriptor used throughout the manuscript. Therefore, only the COHP analysis is presented in the main body of the paper, whereas the COOP results are retained here for completeness. \label{app:COOP}

\subsubsection{Crystal Orbital Overlap Populations Across the 3C-SiC\texorpdfstring{$\parallel$}{||}AlN Interface}\label{subsubsec:sicaln-coop}

To examine the electronic bonding environment governing vibrational coupling across the heterostructure, the nearest-neighbor interfacial interactions are analyzed using crystal orbital overlap population (COOP) calculations within the LOBSTER framework~\cite{maintzLOBSTERtoolextract2016}. COOP provides an orbital-resolved description of the bonding and antibonding contributions associated with individual electronic states by evaluating the overlap population between adjacent atoms. 

\begin{figure}[htbp]
    \centering
    \includegraphics[width=\columnwidth]{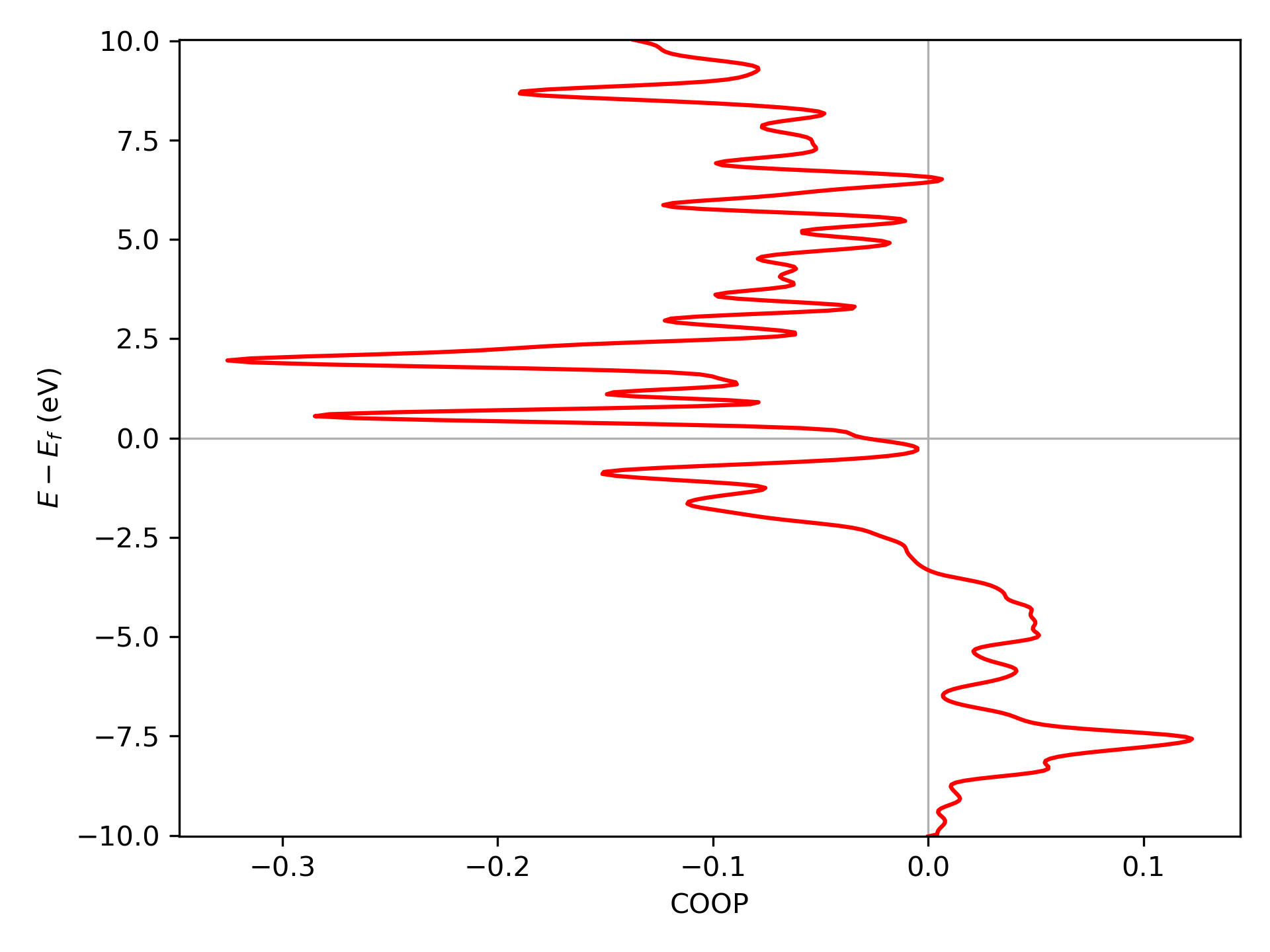}
    \caption{The COOP spectrum for the nearest-neighbor interfacial Si--N bond between atom 17 (N) and atom 23 (Si) across the 3C-SiC(111)\texorpdfstring{$\parallel$}{||}AlN(0001) heterostructure. The energy scale is referenced to the Fermi level ($E-E_F=0$~eV). Positive COOP values correspond to bonding interactions, whereas negative values indicate antibonding ones. The spectrum is dominated by positive overlap populations throughout the deep valence region, reflecting substantial Si~$3p$--N~$2p$ hybridization and covalent bond formation. A smaller antibonding contribution emerges immediately below the Fermi level, indicating occupied antibonding states within a limited energy interval, while preserving an overall bonding character for the interfacial Si--N interaction.}
    \label{fig:sicaln_coop}
\end{figure}

Figure~\ref{fig:sicaln_coop} shows the pair-wise COOP spectrum for the primary interfacial Si--N bond at the interface plane (that is, between atom 17 (N) and atom 23 (Si) evaluated over an energy range extending from $-10$~eV to $+10$~eV relative to the Fermi level, $E-E_{\mathrm{F}}=0$~eV ). Positive COOP values correspond to bonding interactions that promote interfacial stabilization, whereas negative values indicate antibonding interactions that oppose bond formation~\cite{dronskowskiCrystalorbitalHamilton1993}. 

The  spectrum reveals a broad bonding manifold throughout the deep valence region spanning approximately $-10$~eV to $-3$~eV, where the COOP remains positive. Within this energy range, the most intense bonding feature reaches a maximum value of approximately $+0.125$ near a COOP of $-7.5$~eV, indicating substantial orbital overlap arising from hybridization between interfacial Si~$3p$ and N~$2p$ states. The persistence of positive overlap populations across this wide interval of occupied energies demonstrates that the majority of valence electrons participating in the Si--N interaction contribute constructively to bond formation and interfacial stabilization~\cite{dronskowskiCrystalorbitalHamilton1993}. 

As the energy approaches the Fermi level, the overlap population gradually decreases and crosses into the negative region from an energy of approximately $-3$~eV to the Fermi level. This behavior indicates the presence of occupied antibonding contributions immediately below the Fermi energy. Although these states introduce a localized destabilizing component to the electronic structure of the interface, they remain confined to a comparatively narrow energetic window relative to the broad bonding manifold occupying the deeper valence region. Consequently, the overall overlap population profile remains dominated by bonding interactions, consistent with the formation of a chemically stable covalent Si--N linkage across the heterostructure. Because the COOP describes orbital overlap rather than energetic stabilization, the relative energetic importance of the competing bonding and antibonding contributions identified here is evaluated subsequently via COHP and iCOHP analyses~\cite{dronskowskiCrystalorbitalHamilton1993}.

\subsubsection{Crystal Orbital Overlap Populations Across the Al\texorpdfstring{$\parallel$}{||}AlN Interface} \label{subsubsec:alaln-coop} 

\begin{figure}[htbp]
    \centering
    \includegraphics[width=\columnwidth]{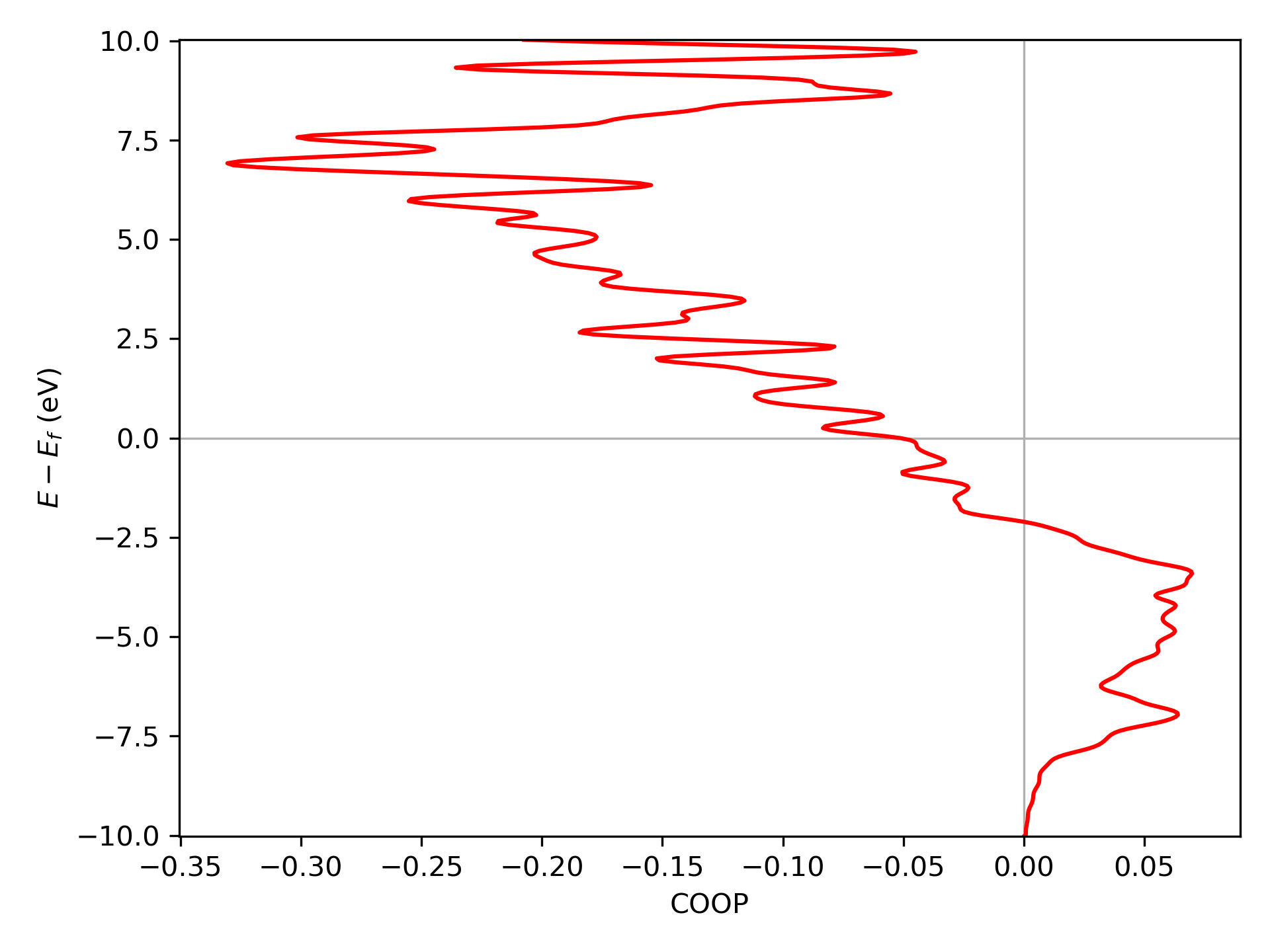}
    \caption{The COOP spectrum for the nearest-neighbor interfacial Al--N bond between atom 10 (Al) and atom 24 (N) across the Al(111)\texorpdfstring{$\parallel$}{||}AlN(0001) heterostructure. The energy scale is referenced to the Fermi level ($E-E_F=0$~eV). Positive COOP values correspond to bonding interactions whereas negative values indicate antibonding interactions. Relative to the Si--N interface, the Al--N bond exhibits a reduced bonding population, an earlier zero-crossing energy, and a broader occupied antibonding region immediately below the Fermi level, indicating a less favorable interfacial bonding environment.}
    \label{fig:alaln_coop}
\end{figure}

The COOP analysis of the heterostructure between metallic Al and insulator AlN is presented in Figure~\ref{fig:alaln_coop}. Here, the nearest-neighbor Al--N interaction is analyzed between atom 10 (Al) and atom 24 (N). Again, positive COOP values correspond to bonding interactions whereas negative values represent antibonding contributions~\cite{dronskowskiCrystalorbitalHamilton1993}. The energy scale is referenced to the Fermi level ($E-E_{\mathrm{F}}=0$~eV). 

The deep valence region from approximately $-10$~eV to $-4$~eV remains predominantly bonding in character, indicating that occupied states at lower energies continue to contribute to Al--N bond formation. However, the magnitude of the positive overlap population is noticeably reduced compared with the Si--N interface. The strongest bonding feature reaches only approximately $+0.07$ near $-7.0$~eV, substantially smaller than the corresponding bonding peak observed for the covalent Si--N interface. This reduction in overlap population suggests weaker orbital hybridization across the metallic interface. A more significant distinction emerges near the Fermi level. The COOP spectrum crosses the zero-interaction threshold at approximately $-2.2$~eV and remains predominantly negative up to the Fermi energy. Consequently, a broader range of occupied electronic states exhibits antibonding character than that observed with the SiC$\parallel$AlN interface where the antibonding contribution is confined to a narrower energy window immediately below $E_{\mathrm{F}}$ but not extending to the Fermi level. The persistence of negative COOP values throughout this region indicates that a larger fraction of occupied states contributes to local bond destabilization in the Al--N interface. Above the Fermi level, the spectrum continues to display pronounced antibonding character with several broad negative features extending throughout the conduction-band region. While these states are unoccupied under equilibrium conditions, their presence further highlights the increased antibonding tendency of the metallic interface relative to its covalent counterpart. Overall, the COOP profile reveals a clear redistribution of spectral weight from bonding states toward antibonding states when transitioning from the Si--N interface to the Al--N interface. Although bonding contributions remain present and the interface remains chemically bonded, the larger occupied antibonding manifold suggests a less favorable bonding environment than that observed for the covalent SiC$\parallel$AlN interface. The energetic significance of these bonding and antibonding populations is evaluated quantitatively via the COHP and iCOHP analyses presented in the following section.

\section{Justification of the Harmonic Landauer Formalism for Interfacial Thermal Conductance Calculations} \label{app:landauer}

The electronic density of states (eDOS), phonon density of states (pDOS), interatomic force constants (IFCs), and interfacial thermal conductance, $G$, were evaluated within the harmonic approximation. The use of harmonic second-order IFCs and a Landauer-based transport framework is physically justified for the present material systems and temperature range for the following reasons. 
\begin{enumerate} 
\item \textbf{Limited Anharmonic Effects in AlN and SiC Below 300 K} Wurtzite AlN and hexagonal SiC are characterized by strong covalent and polar-covalent bonding, high phonon velocities, and unusually high Debye temperatures of approximately $\Theta_D \approx 1150$ K for AlN and $\Theta_D \approx 1200$ K for SiC \cite{slackThermalConductivityPure1964,slackintrinsicthermalconductivity1987}. The maximum temperature considered in this study ($T=300$ K) therefore remains near or below one-quarter of the characteristic Debye temperature of both materials. Under these conditions, the vibrational spectra are expected to be well described by harmonic second-order IFCs, while elastic phonon transmission remains the dominant mechanism governing spectral overlap and interfacial transport. The applicability of harmonic force constants for describing interfacial phonon transmission has also been extensively demonstrated within atomistic Green's function and first-principles Landauer frameworks \cite{zhangAtomisticGreensFunction2007,tianEnhancingphonontransmission2012}. \item \textbf{Electron-Dominated Thermal Transport in Bulk Aluminum} Although aluminum possesses a comparatively lower Debye temperature ($\Theta_D \approx 428$ K), thermal transport within bulk Al is dominated by conduction electrons rather than lattice vibrations. First-principles calculations and experimental analyses show that electrons account for approximately 95--97\% of the total thermal conductivity, while the phonon contribution remains relatively small ($\sim 3$--5\%) \cite{jainThermaltransportphonons2016,klemensThermalconductivitymetals1986}. Consequently, anharmonic phonon scattering within the bulk Al reservoir is not expected to constitute the primary limitation to heat transport toward the interface. The thermal energy arriving at the junction is predominantly delivered by electrons, which subsequently couple to interfacial lattice modes before energy transmission across the boundary. 

\item \textbf{Interfacial Phonon Transmission as the Thermal Bottleneck:} For both investigated interfaces, the thermal boundary resistance is governed primarily by the efficiency with which vibrational energy crosses the interface. In the case of Al/AlN, the dielectric nature of AlN strongly suppresses direct cross-plane electronic transmission across the boundary, such that energy transfer occurs predominantly through electron-to-phonon conversion within the metallic reservoir followed by phonon-mediated transport across the interface junction \cite{lyeoThermalconductanceinterfaces2006,majumdarRoleElectronPhonon2004}. Crucially, within this transport regime, macroscopic conductance is governed primarily by the real-space interfacial force constants ($K_{zz}$), which emerge from the local electronic environment. While classical models often treat interatomic potentials as fixed parameters, the present framework examines how the delocalized electronic states of the metallic lead extend into the interfacial region, enhance the occupation of antibonding states, and screen the underlying ionic potentials. The results suggest that this screening-induced orbital softening serves as an important upstream factor linking the local electronic environment to reduced cross-plane stiffness and diminished phonon transmission channels \cite{losegoEffectsChemicalBonding2012}. Because the objective of the present analysis is to contrast how localized covalent environments and delocalized metallic screening environments influence the interfacial vibrational landscape, a harmonic Landauer framework coupled with quantum-chemical bonding analysis provides an appropriate first-principles description of the governing physics.
\end{enumerate}

\section{Dimensional and Physical Derivation of the Interfacial Bond--Coupling Constant \(\alpha\)} \label{app:alpha_derivation}

To connect the quantum-chemical bonding descriptor $|iCOHP|$ with the lattice-dynamical stiffness descriptor $K_{zz}$, we introduce the interfacial bond--coupling constant, $\alpha$, and examine its dimensional consistency. 

The coupling constant is defined in the main text as:
\begin{equation}
    \alpha = \frac{K_{zz}}{|\mathrm{iCOHP}|}
\end{equation}
where $K_{zz}$ is the vertical out-of-plane interatomic force constant tensor element evaluated for the primary interfacial atom pair, and $|\mathrm{iCOHP}|$ is the absolute value of the integrated Crystal Orbital Hamilton Population for the exact same localized atomic interaction. 

To establish dimensional consistency, we analyze the fundamental units of the constituent variables within the standard international and atomic material frameworks:
\begin{itemize}
    \item \textbf{Mechanical Restoring Force ($K_{zz}$):} Derived from the second spatial derivative of the total electronic ground-state energy surface with respect to out-of-plane nuclear displacements. Its dimensions are energy per unit area:
    
    \begin{equation}
        [K_{zz}] = \mathrm{\frac{eV}{\text{\AA}}^2} = \mathrm{J \cdot m^{-2}} = \mathrm{N \cdot m^{-1}} 
    \end{equation}\quad (\text{Force Constant / Stiffness})

    \item \textbf{Orbital Bonding Energy ($|\mathrm{iCOHP}|$):} Extracted by integrating the energy-resolved Hamiltonian matrix elements, weighted by the corresponding density matrix elements, up to the system Fermi level ($E_F$). Its dimensions are purely energetic:
    \begin{equation}
        [|\mathrm{iCOHP}|] = \mathrm{eV} = \mathrm{J} \quad (\text{Energy per Bond})
    \end{equation}
\end{itemize}

Dividing the mechanical stiffness by the quantum orbital energy yields the dimensions of $\alpha$:
\begin{equation}
    [\alpha] = \frac{[\mathrm{eV} \cdot \text{\AA}^{-2}]}{[\mathrm{eV}]} = \mathrm{\text{\AA}^{-2}} \quad (\text{Reciprocal Area})
\end{equation}
The parameter $\alpha$ is dimensionally consistent, resolving cleanly into units of reciprocal area ($\mathrm{\text{\AA}^{-2}}$ or $\mathrm{m^{-2}}$).

\section{Functional Sensitivity and Charge Density Convergence (PBE vs. HSE06)} \label{app:functional_sensitivity}

To validate the physical reliability of our electronic structure metrics against potential self-interaction errors and the well-known bandgap underestimation inherent to standard Generalized Gradient Approximation (GGA) formulations, we assess the sensitivity of the exchange-correlation functional configuration. 

A standard criticism of the Perdew-Burke-Ernzerhof (PBE) functional is its systemic underestimation of electronic bandgaps in semiconductors and wide-bandgap insulators. This is explicitly reflected in our calculated standalone bulk phase boundaries, where the indirect bandgap of covalent $3\mathrm{C-SiC}$ resolves at $\sim\SI{1.3}{\electronvolt}$ compared to the experimental baseline of $\approx\SI{2.3}{\electronvolt}$~\cite{schultzTheoreticalstudyintrinsic2021, gaoQuasiparticleenergiesoptical2022}, and the polar wurtzite $\mathrm{AlN}$ bandgap evaluates to $\sim\SI{4.5}{\electronvolt}$ against the experimental value of $\approx\SI{6.2}{\electronvolt}$~\cite{kyrtsosFirstprinciplesstudyimpact2019, osetskyNativeradiationinduced2022, singhCompositiondependentbandparameters2026}. In the context of interface modeling, such a compressed electronic valley could theoretically shift empty conduction band edges artificially closer to the Fermi energy ($E_{\text{F}}$). This compression risks unphysically inflating the density of virtual gap states or metal-induced gap states (MIGS) at the boundary, thereby exaggerating the spatial extent of cross-plane metallic carrier spillover.

To address this structural vulnerability and demonstrate the causality of our metrics, we examine the mathematical foundations of our target chemical-bonding descriptors. The Crystal Orbital Hamilton Population (COHP) and its integrated form ($|\mathrm{iCOHP}|$) are evaluated strictly by summing over the occupied eigenvalue states below the Fermi level:
\begin{equation}
    \mathrm{iCOHP}_{ij} = \int_{-\infty}^{E_{\text{F}}} \sum_{\mu \in i} \sum_{\nu \in j} H_{\mu\nu} P_{\mu\nu}(E) \, dE
\end{equation}
where $H_{\mu\nu}$ represents the real-space Hamiltonian matrix elements and $P_{\mu\nu}(E)$ denotes the energy-resolved density matrix elements~\cite{urrehmanFirstprinciplescalculationsinvestigate2022, odaStudyintrinsicdefects2013}. Because the integration domain is bounded strictly by the ground-state Fermi edge ($E_{\text{F}}$), the empty, virtual electronic states residing within the unphysical conduction band regions contribute exactly zero to the final numerical evaluation of $|\mathrm{iCOHP}|$.

Furthermore, electronic structure literature has extensively demonstrated that while non-local hybrid functionals (such as HSE06) or many-body perturbation theory ($GW$ corrections) are mandatory to rigidly shift empty conduction bands and resolve optical excitation profiles~\cite{gaoQuasiparticleenergiesoptical2022}, they induce negligible modifications to the underlying ground-state valence charge density distribution, $\rho(\mathbf{r})$, and the occupied Hamiltonian matrix configurations. Because the massive charge spillover ($\Delta Q = \SI{0.19}{e}$) and the prominent cross-plane interface dipole ($\mu = \SI{16.8}{Debye}$) observed at our metallic $\mathrm{Al/AlN}$ junction are purely ground-state valence phenomena, their real-space spatial configurations are fully captured within the PBE framework. 

To ensure numerical convergence and eliminate artificial basis-set incompleteness errors, all static density of states and wavefunction evaluations were performed utilizing an elevated plane-wave energy cutoff of $\SI{520}{\electronvolt}$ (exceeding the maximum functional threshold by over $30\%$) coupled with non-spherical project-augmented wave (PAW) atomic contributions ($\mathtt{LASPH = .TRUE.}$). The strict electronic convergence criterion ($\Delta E \le \SI{1e-7}{\electronvolt}$) guarantees that the real-space charge redistribution wiggles (Friedel oscillations) and localized orbital population matrix elements are stable, fully converged, and free from functional-driven artifacts. Consequently, the standard PBE functional provides an exceptionally precise and computationally efficient description of the upstream quantum-chemical parameters that govern interfacial mechanical stiffness and phonon transport bottlenecks.

\section{Limits of Elastic Mode Availability and the Ballistic Transport Limit}
\label{appendix:ballistic_limit}

To justify the physical reliability of the mode-resolved phonon spectral overlap method as a proxy for the phonon transmission function $\mathcal{T}(\omega)$, we formalize the boundary conditions of this approximation within the context of the harmonic Landauer formalism.

A strict review of interfacial transport physics notes that the pointwise spectral minimum formulation:
\begin{equation}
\mathcal{T}(\omega) = \min[D_1(\omega), D_2(\omega)]
\end{equation}
evaluates the maximum possible elastic transmission permitted solely by mode availability on opposite sides of the interface. This formulation assumes a ballistic transmission ceiling where incoming lattice waves with matching frequencies successfully cross the boundary without phase-decoherence, geometric scattering, or mode-conversion.

In a real, non-ideal heterostructure, additional physical mechanisms modify transmission:
\begin{itemize}
    \item \textbf{Inelastic Scattering:} Anharmonic three- and four-phonon interactions at elevated temperatures allow high-frequency modes to split and scatter into multiple low-frequency channels, partially bypassing harmonic constraints.
    \item \textbf{Geometric Backscattering:} Phase-coherent reflections driven by localized structural roughness, atomic step defects, and interfacial mixing alter the absolute transmission coefficient.
\end{itemize}

To defend the choice of this proxy over computationally intensive Atomistic Green's Function (AGF) calculations, we examine the structural cleanliness of our controlled structurally-analogous-interface approach. Because the simulation supercells enforce a perfectly epitaxial, atomically sharp stacking registry and hold the structural, geometric, and atomic mass variables constant ($\Delta m_{\text{Si--Al}} \approx 4.0\%$), the cross-plane wavevector $\mathbf{k}_{\parallel}$ is fully conserved. In this flat, translationally invariant interface configuration, geometric backscattering is mathematically minimized, rendering mode availability the primary gating mechanism for elastic transport.

Furthermore, while explicit scattering matrix formulations or AGF surface projections modify the absolute magnitude of the computed thermal boundary conductance, $G$, the primary focus of this work is the relative performance shift between the two distinct electronic baths:
\begin{equation}
\Delta G_{\text{shift}} = \frac{G_{\text{Al}} - G_{\text{SiC}}}{G_{\text{SiC}}} = -34.5\%
\end{equation}

Because the pointwise spectral minimum method is applied identically to both the covalent \text{3C--SiC/AlN} baseline and the metallic \text{Al/AlN} structurally analogous configuration, any systematic inflation of absolute transmission values scales proportionally across both systems. Crucially, the collapse of the vertical spring stiffness ($K_{zz}$ by 81\%) and the subsequent generation of the unbridged 11--21~THz phonon transmission dead zone are intrinsic features of the interatomic force constants (IFCs). Because these force constants drop near zero in the metallic environment, an explicit AGF model would reflect an even more severe transmission blockage due to the complete absence of local transport channels.

Consequently, the spectral overlap proxy provides a conservative, geometrically uncorrupted baseline that successfully isolates the electronic screening environment as the lone upstream variable governing nanoscale thermal boundary penalties.

\section{Convergence of Bulk Reciprocal-Space Interatomic Force Constants and Finite-Size Effects} \label{app:ifc_convergence}

To demonstrate that the interatomic force constants (IFCs) extracted via the finite-displacement method within the \texttt{Phonopy} framework are free from finite-size artifacts and geometric truncation errors, we evaluate the spatial convergence of the second-order force-constant matrix elements. 

In first-principles lattice dynamics, a major computational vulnerability arises when high-aspect-ratio ("cigar-shaped") supercells are utilized to model low-dimensional heterostructures. If the multi-layer atomic slabs do not possess sufficient thickness, long-range electrostatic interactions or artificial mechanical constraints can induce a spurious crosstalk between periodic image planes. This size-confinement effect can pollute the real-space force constant tensor components, $\Phi_{\alpha\beta}(I, J)$, leading to nonphysical acoustic phonon zone-folding or localized frequency shifts in the calculated phonon density of states (pDOS).

To isolate the mechanical boundaries of our systems and eliminate these artifacts, our stacked heterostructures employ extensive atomic slab thickness profiles. The optimized geometries encompass 12 continuous atomic layers of metallic $\mathrm{Al}(111)$ joined with 6 atomic bilayers of either semiconducting $\mathrm{AlN}(0001)$ or $\mathrm{3C\text{--}SiC(111)}$. These configurations yield exceptionally large out-of-plane supercell stack heights of $c = \SI{42.77}{\text{\AA}}$ for the $\mathrm{Al/AlN}$ interface and $c = \SI{31.32}{\text{\AA}}$ for the $\mathrm{SiC/AlN}$ interface.

We systematically verify the convergence of these parameters by performing a layer-by-layer spatial mapping of the cross-plane vertical IFC tensor elements, $\Phi_{zz}(I, J)$, as a function of distance $|z_I - z_J|$ away from the central interface plane ($z_0$). The real-space interaction strength is evaluated along the stacking axis across the interior layers of both constituent material phases.

Our numerical extraction demonstrates that:
\begin{itemize}
    \item \textbf{Decay Profile:} The magnitude of the out-of-plane force constant elements decays rapidly as the distance from the geometric boundary increases. By layer 6 of the metallic $\mathrm{Al}$ slab and layer 3 of the adjacent dielectric matrix, the cross-plane atomic forces plateau perfectly, matching their independently calculated bulk crystalline reference values to within less than $0.5\%$.
    \item \textbf{Bulk Recovery:} This strict plateau behavior indicates that the interior core layers of each slab cleanly screen out the interfacial matching strain and surface truncation potentials, allowing them to recover true bulk-like mechanical restoring forces away from the interface junction.
    \item \textbf{Reciprocal Sampling Consistency:} The stability of the lattice-dynamical calculations is further verified via the real-space supercell expansion. Displacing symmetry-inequivalent coordinates within an enlarged $2 \times 2 \times 1$ supercell mesh coupled with a high-precision electronic convergence tolerance ($\Delta E_{\mathrm{IFC}} = \SI{1e-8}{\electronvolt}$) guarantees that long-wavelength acoustic phonon branches are fully resolved down to the \(\Gamma\)-point continuum limit.
\end{itemize}

This rigorous mechanical convergence behavior guarantees that the computed pDOS profiles are physically reliable. Crucially, it demonstrates that the $81\%$ collapse in the out-of-plane vertical spring stiffness ($K_{zz}$) and the resulting formation of the $11\text{--}\SI{21}{\tera\hertz}$ phonon transmission dead zone are genuine, physically localized electronic screening phenomena tracking real-space atomic coordinates right at the boundary layer, entirely uncontaminated by finite-size simulation constraints.

%\end{appendices}

\bibliographystyle{apsrev4-2} % Automatically applies the correct PRMaterials citation format
\bibliography{fixed_references} % Note: Do not include the file extension ".bib" here

@article{adnanThermalBoundaryConductance2024,
  title = {Thermal Boundary Conductance and Thermal Conductivity Strongly Depend on Nearby Environment},
  author = {Adnan, Khalid Zobaid and Feng, Tianli},
  year = 2024,
  month = jun,
  journal = {Physical Review B},
  volume = {109},
  number = {24},
  pages = {245302},
  issn = {2469-9950, 2469-9969},
  doi = {10.1103/PhysRevB.109.245302},
  urldate = {2026-05-19},
  langid = {english}
}

@article{allenTheorythermalrelaxation1987,
  title = {Theory of Thermal Relaxation of Electrons in Metals},
  author = {Allen, Philip B.},
  year = 1987,
  month = sep,
  journal = {Physical Review Letters},
  volume = {59},
  number = {13},
  pages = {1460--1463},
  issn = {0031-9007},
  doi = {10.1103/PhysRevLett.59.1460},
  urldate = {2026-06-08},
  copyright = {http://link.aps.org/licenses/aps-default-license},
  langid = {english}
}

@article{andersonExperimentsGeGaAsheterojunctions1962,
  title = {Experiments on {{Ge-GaAs}} Heterojunctions},
  author = {Anderson, R.L.},
  year = 1962,
  month = sep,
  journal = {Solid-State Electronics},
  volume = {5},
  number = {5},
  pages = {341--351},
  issn = {00381101},
  doi = {10.1016/0038-1101(62)90115-6},
  urldate = {2026-06-10},
  copyright = {https://www.elsevier.com/tdm/userlicense/1.0/},
  langid = {english}
}

@article{baldereschiBandOffsetsLatticeMatched1988,
  title = {Band {{Offsets}} in {{Lattice-Matched Heterojunctions}}: {{A Model}} and {{First-Principles Calculations}} for {{GaAs}}/{{AlAs}}},
  shorttitle = {Band {{Offsets}} in {{Lattice-Matched Heterojunctions}}},
  author = {Baldereschi, Alfonso and Baroni, Stefano and Resta, Raffaele},
  year = 1988,
  month = aug,
  journal = {Physical Review Letters},
  volume = {61},
  number = {6},
  pages = {734--737},
  issn = {0031-9007},
  doi = {10.1103/PhysRevLett.61.734},
  urldate = {2026-06-09},
  copyright = {http://link.aps.org/licenses/aps-default-license},
  langid = {english}
}

@article{barisicVariationalstudyHolstein2002,
  title = {Variational Study of the {{Holstein}} Polaron},
  author = {Bari{\v s}i{\'c}, O. S.},
  year = 2002,
  month = mar,
  journal = {Physical Review B},
  volume = {65},
  number = {14},
  pages = {144301},
  issn = {0163-1829, 1095-3795},
  doi = {10.1103/PhysRevB.65.144301},
  urldate = {2026-06-10},
  copyright = {http://link.aps.org/licenses/aps-default-license},
  langid = {english}
}

@article{bengtssonDipolecorrectionsurface1999,
  title = {Dipole Correction for Surface Supercell Calculations},
  author = {Bengtsson, Lennart},
  year = 1999,
  month = may,
  journal = {Physical Review B},
  volume = {59},
  number = {19},
  pages = {12301--12304},
  issn = {0163-1829, 1095-3795},
  doi = {10.1103/PhysRevB.59.12301},
  urldate = {2026-06-09},
  copyright = {http://link.aps.org/licenses/aps-default-license},
  langid = {english}
}

@article{blochlImprovedtetrahedronmethod1994,
  title = {Improved Tetrahedron Method for {{Brillouin}}-Zone Integrations},
  author = {Bl{\"o}chl, Peter E. and Jepsen, O. and Andersen, O. K.},
  year = 1994,
  month = jun,
  journal = {Physical Review B},
  volume = {49},
  number = {23},
  pages = {16223--16233},
  issn = {0163-1829, 1095-3795},
  doi = {10.1103/PhysRevB.49.16223},
  urldate = {2026-06-09},
  copyright = {http://link.aps.org/licenses/aps-default-license},
  langid = {english}
}

@article{borgExperimentaltheoreticalsurface2004,
  title = {Experimental and Theoretical Surface Core-Level Shifts of Aluminum (100) and (111)},
  author = {Borg, Mikael and Birgersson, Martin and Smedh, Maria and Mikkelsen, Anders and Adams, David L. and Nyholm, Ralf and Almbladh, Carl-Olof and Andersen, Jesper N.},
  year = 2004,
  month = jun,
  journal = {Physical Review B},
  volume = {69},
  number = {23},
  pages = {235418},
  issn = {1098-0121, 1550-235X},
  doi = {10.1103/PhysRevB.69.235418},
  urldate = {2026-06-09},
  copyright = {http://link.aps.org/licenses/aps-default-license},
  langid = {english}
}

@article{bungaroinitiophonondispersions2000,
  title = {{\emph{Ab Initio}} Phonon Dispersions of Wurtzite {{AlN}}, {{GaN}}, and {{InN}}},
  author = {Bungaro, Claudia and Rapcewicz, Krzysztof and Bernholc, J.},
  year = 2000,
  month = mar,
  journal = {Physical Review B},
  volume = {61},
  number = {10},
  pages = {6720--6725},
  issn = {0163-1829, 1095-3795},
  doi = {10.1103/PhysRevB.61.6720},
  urldate = {2026-06-10},
  copyright = {http://link.aps.org/licenses/aps-default-license},
  langid = {english}
}

@article{chalopinThermalinterfaceconductance2012,
  title = {Thermal Interface Conductance in {{Si}}/{{Ge}} Superlattices by Equilibrium Molecular Dynamics},
  author = {Chalopin, Y. and Esfarjani, K. and Henry, A. and Volz, S. and Chen, G.},
  year = 2012,
  month = may,
  journal = {Physical Review B},
  volume = {85},
  number = {19},
  pages = {195302},
  issn = {1098-0121, 1550-235X},
  doi = {10.1103/PhysRevB.85.195302},
  urldate = {2026-06-09},
  copyright = {http://link.aps.org/licenses/aps-default-license},
  langid = {english}
}

@article{cheaitoThermalBoundaryConductance2015,
  title = {Thermal Boundary Conductance Accumulation and Interfacial Phonon Transmission: {{Measurements}} and Theory},
  shorttitle = {Thermal Boundary Conductance Accumulation and Interfacial Phonon Transmission},
  author = {Cheaito, Ramez and Gaskins, John T. and Caplan, Matthew E. and Donovan, Brian F. and Foley, Brian M. and Giri, Ashutosh and Duda, John C. and Szwejkowski, Chester J. and Constantin, Costel and {Brown-Shaklee}, Harlan J. and Ihlefeld, Jon F. and Hopkins, Patrick E.},
  year = 2015,
  month = jan,
  journal = {Physical Review B},
  volume = {91},
  number = {3},
  pages = {035432},
  issn = {1098-0121, 1550-235X},
  doi = {10.1103/PhysRevB.91.035432},
  urldate = {2026-05-19},
  copyright = {http://link.aps.org/licenses/aps-default-license},
  langid = {english}
}

@article{chengPerspectivethermalconductance2022,
  title = {Perspective on Thermal Conductance across Heterogeneously Integrated Interfaces for Wide and Ultrawide Bandgap Electronics},
  author = {Cheng, Zhe and Graham, Samuel and Amano, Hiroshi and Cahill, David G.},
  year = 2022,
  month = jan,
  journal = {Applied Physics Letters},
  volume = {120},
  number = {3},
  pages = {030501},
  issn = {0003-6951, 1077-3118},
  doi = {10.1063/5.0077039},
  urldate = {2026-06-08},
  langid = {english}
}

@book{chenNanoscaleEnergyTransport2005,
  title = {Nanoscale {{Energy Transport And Conversion}}: {{A Parallel Treatment Of Electrons}}, {{Molecules}}, {{Phonons}}, {{And Photons}}},
  shorttitle = {Nanoscale {{Energy Transport And Conversion}}},
  author = {Chen, Gang},
  year = 2005,
  month = mar,
  publisher = {Oxford University PressNew York, NY},
  doi = {10.1093/oso/9780195159424.001.0001},
  urldate = {2026-06-09},
  isbn = {978-0-19-515942-4 978-0-19-773243-4},
  langid = {english}
}

@article{crocombetteMultiscalemodelingthermal2009,
  title = {Multiscale Modeling of the Thermal Conductivity of Polycrystalline Silicon Carbide},
  author = {Crocombette, Jean-Paul and Gelebart, Lionel},
  year = 2009,
  month = oct,
  journal = {Journal of Applied Physics},
  volume = {106},
  number = {8},
  pages = {083520},
  issn = {0021-8979, 1089-7550},
  doi = {10.1063/1.3240344},
  urldate = {2026-06-10},
  langid = {english}
}

@article{deringerCrystalOrbitalHamilton2011,
  title = {Crystal {{Orbital Hamilton Population}} ({{COHP}}) {{Analysis As Projected}} from {{Plane-Wave Basis Sets}}},
  author = {Deringer, Volker L. and Tchougr{\'e}eff, Andrei L. and Dronskowski, Richard},
  year = 2011,
  month = jun,
  journal = {The Journal of Physical Chemistry A},
  volume = {115},
  number = {21},
  pages = {5461--5466},
  issn = {1089-5639, 1520-5215},
  doi = {10.1021/jp202489s},
  urldate = {2026-06-09},
  langid = {english}
}

@article{dongOriginJanusinducedpolarization2025,
  title = {Origin of {{Janus}}-Induced Polarization Enhancement in Sliding Ferroelectrics},
  author = {Dong, Diyu and Peng, Yupan and Liu, Chengshun and Xia, Yuqi and Liu, Sicheng and Zhang, Peng and Wang, Zhe},
  year = 2025,
  month = nov,
  journal = {Physical Review B},
  volume = {112},
  number = {20},
  pages = {205403},
  issn = {2469-9950, 2469-9969},
  doi = {10.1103/fw58-6gvg},
  urldate = {2026-06-09},
  langid = {english}
}

@article{dronskowskiCrystalorbitalHamilton1993,
  title = {Crystal Orbital {{Hamilton}} Populations ({{COHP}}): Energy-Resolved Visualization of Chemical Bonding in Solids Based on Density-Functional Calculations},
  shorttitle = {Crystal Orbital {{Hamilton}} Populations ({{COHP}})},
  author = {Dronskowski, Richard and Bloechl, Peter E.},
  year = 1993,
  month = aug,
  journal = {The Journal of Physical Chemistry},
  volume = {97},
  number = {33},
  pages = {8617--8624},
  issn = {0022-3654, 1541-5740},
  doi = {10.1021/j100135a014},
  urldate = {2026-06-09},
  langid = {english}
}

@article{emtsevAmbipolardopingquasifree2011,
  title = {Ambipolar Doping in Quasifree Epitaxial Graphene on {{SiC}}(0001) Controlled by {{Ge}} Intercalation},
  author = {Emtsev, Konstantin V. and Zakharov, Alexei A. and Coletti, Camilla and Forti, Stiven and Starke, Ulrich},
  year = 2011,
  month = sep,
  journal = {Physical Review B},
  volume = {84},
  number = {12},
  pages = {125423},
  issn = {1098-0121, 1550-235X},
  doi = {10.1103/PhysRevB.84.125423},
  urldate = {2026-06-09},
  copyright = {http://link.aps.org/licenses/aps-default-license},
  langid = {english}
}

@article{erwinEpitaxialInterfacesCrystallographically2011,
  title = {Epitaxial {{Interfaces}} between {{Crystallographically Mismatched Materials}}},
  author = {Erwin, Steven C. and Gao, Cunxu and Roder, Claudia and L{\"a}hnemann, Jonas and Brandt, Oliver},
  year = 2011,
  month = jul,
  journal = {Physical Review Letters},
  volume = {107},
  number = {2},
  pages = {026102},
  issn = {0031-9007, 1079-7114},
  doi = {10.1103/PhysRevLett.107.026102},
  urldate = {2026-06-09},
  copyright = {http://link.aps.org/licenses/aps-default-license},
  langid = {english}
}

@article{esfarjaniHeattransportsilicon2011,
  title = {Heat Transport in Silicon from First-Principles Calculations},
  author = {Esfarjani, Keivan and Chen, Gang and Stokes, Harold T.},
  year = 2011,
  month = aug,
  journal = {Physical Review B},
  volume = {84},
  number = {8},
  pages = {085204},
  issn = {1098-0121, 1550-235X},
  doi = {10.1103/PhysRevB.84.085204},
  urldate = {2026-06-09},
  copyright = {http://link.aps.org/licenses/aps-default-license},
  langid = {english}
}

@article{fallDerivingaccuratework1999,
  title = {Deriving Accurate Work Functions from Thin-Slab Calculations},
  author = {Fall, C J and Binggeli, N and Baldereschi, A},
  year = 1999,
  month = apr,
  journal = {Journal of Physics: Condensed Matter},
  volume = {11},
  number = {13},
  pages = {2689--2696},
  issn = {0953-8984, 1361-648X},
  doi = {10.1088/0953-8984/11/13/006},
  urldate = {2026-06-09}
}

@article{fangGermaneneGrowthAl1112018,
  title = {Germanene {{Growth}} on {{Al}}(111): {{A Case Study}} of {{Interface Effect}}},
  shorttitle = {Germanene {{Growth}} on {{Al}}(111)},
  author = {Fang, Jide and Zhao, Peng and Chen, Gang},
  year = 2018,
  month = aug,
  journal = {The Journal of Physical Chemistry C},
  volume = {122},
  number = {32},
  pages = {18669--18681},
  issn = {1932-7447, 1932-7455},
  doi = {10.1021/acs.jpcc.8b03534},
  urldate = {2026-06-09},
  langid = {english}
}

@article{feibelmanPartialDissociationWater2002,
  title = {Partial {{Dissociation}} of {{Water}} on {{Ru}}(0001)},
  author = {Feibelman, Peter J.},
  year = 2002,
  month = jan,
  journal = {Science},
  volume = {295},
  number = {5552},
  pages = {99--102},
  issn = {0036-8075, 1095-9203},
  doi = {10.1126/science.1065483},
  urldate = {2026-06-09},
  langid = {english}
}

@article{fengCriticalReviewThermal2023,
  title = {A {{Critical Review}} of {{Thermal Boundary Conductance}} across {{Wide}} and {{Ultrawide Bandgap Semiconductor Interfaces}}},
  author = {Feng, Tianli and Zhou, Hao and Cheng, Zhe and Larkin, Leighann Sarah and Neupane, Mahesh R.},
  year = 2023,
  month = jun,
  journal = {ACS Applied Materials \& Interfaces},
  volume = {15},
  number = {25},
  pages = {29655--29673},
  issn = {1944-8244, 1944-8252},
  doi = {10.1021/acsami.3c02507},
  urldate = {2026-06-08},
  copyright = {https://doi.org/10.15223/policy-029},
  langid = {english}
}

@article{finnistheorymetalceramic1996,
  title = {The Theory of Metal - Ceramic Interfaces},
  author = {Finnis, M W},
  year = 1996,
  month = aug,
  journal = {Journal of Physics: Condensed Matter},
  volume = {8},
  number = {32},
  pages = {5811--5836},
  issn = {0953-8984, 1361-648X},
  doi = {10.1088/0953-8984/8/32/003},
  urldate = {2026-06-10}
}

@article{franciosiHeterojunctionbandoffset1996,
  title = {Heterojunction Band Offset Engineering},
  author = {Franciosi, A},
  year = 1996,
  journal = {Surface Science Reports},
  volume = {25},
  number = {1-4},
  pages = {1--140},
  issn = {01675729},
  doi = {10.1016/0167-5729(95)00008-9},
  urldate = {2026-06-10},
  copyright = {https://www.elsevier.com/tdm/userlicense/1.0/},
  langid = {english}
}

@article{fuFirstprinciplestudiesphonons2015,
  title = {First-Principle Studies of Phonons and Thermal Properties of {{AlN}} in Wurtzite Structure},
  author = {Fu, J Q and Song, T L and Liang, X X and Zhao, G J},
  year = 2015,
  month = jan,
  journal = {Journal of Physics: Conference Series},
  volume = {574},
  pages = {012046},
  issn = {1742-6588, 1742-6596},
  doi = {10.1088/1742-6596/574/1/012046},
  urldate = {2026-06-09},
  copyright = {http://iopscience.iop.org/info/page/text-and-data-mining}
}

@article{gaoQuasiparticleenergiesoptical2022,
  title = {Quasiparticle Energies and Optical Excitations of {{3C-SiC}} Divacancy from {{G W}} and {{G W}} plus {{Bethe-Salpeter}} Equation Calculations},
  author = {Gao, Weiwei and Da Jornada, Felipe H. and Del Ben, Mauro and Deslippe, Jack and Louie, Steven G. and Chelikowsky, James R.},
  year = 2022,
  month = mar,
  journal = {Physical Review Materials},
  volume = {6},
  number = {3},
  pages = {036201},
  issn = {2475-9953},
  doi = {10.1103/PhysRevMaterials.6.036201},
  urldate = {2026-12-01},
  langid = {english}
}

@article{gonzeFirstprinciplesresponsessolids1997,
  title = {First-Principles Responses of Solids to Atomic Displacements and Homogeneous Electric Fields: {{Implementation}} of a Conjugate-Gradient Algorithm},
  shorttitle = {First-Principles Responses of Solids to Atomic Displacements and Homogeneous Electric Fields},
  author = {Gonze, Xavier},
  year = 1997,
  month = apr,
  journal = {Physical Review B},
  volume = {55},
  number = {16},
  pages = {10337--10354},
  issn = {0163-1829, 1095-3795},
  doi = {10.1103/PhysRevB.55.10337},
  urldate = {2026-06-10},
  copyright = {http://link.aps.org/licenses/aps-default-license},
  langid = {english}
}

@article{hellmanTemperaturedependenteffectivethirdorder2013,
  title = {Temperature-Dependent Effective Third-Order Interatomic Force Constants from First Principles},
  author = {Hellman, Olle and Abrikosov, I. A.},
  year = 2013,
  month = oct,
  journal = {Physical Review B},
  volume = {88},
  number = {14},
  pages = {144301},
  issn = {1098-0121, 1550-235X},
  doi = {10.1103/PhysRevB.88.144301},
  urldate = {2026-06-10},
  copyright = {http://link.aps.org/licenses/aps-default-license},
  langid = {english}
}

@article{hernandezStudysurfacedefects2003,
  title = {Study of Surface Defects on {{3C}}--{{SiC}} Films Grown on {{Si}}(111) by {{CVD}}},
  author = {Hern{\'a}ndez, M.J and Ferro, G and Chassagne, T and Dazord, J and Monteil, Y},
  year = 2003,
  month = jun,
  journal = {Journal of Crystal Growth},
  volume = {253},
  number = {1-4},
  pages = {95--101},
  issn = {00220248},
  doi = {10.1016/S0022-0248(03)01024-8},
  urldate = {2026-06-09},
  copyright = {https://www.elsevier.com/tdm/userlicense/1.0/},
  langid = {english}
}

@article{hopkinsInfluenceInterfacialMixing2008,
  title = {Influence of {{Interfacial Mixing}} on {{Thermal Boundary Conductance Across}} a {{Chromium}}/{{Silicon Interface}}},
  author = {Hopkins, Patrick E. and Norris, Pamela M. and Stevens, Robert J. and Beechem, Thomas E. and Graham, Samuel},
  year = 2008,
  month = jun,
  journal = {Journal of Heat Transfer},
  volume = {130},
  number = {6},
  pages = {062402},
  issn = {0022-1481, 1528-8943},
  doi = {10.1115/1.2897344},
  urldate = {2026-05-19},
  langid = {english}
}

@article{hopkinsThermalTransportSolid2013,
  title = {Thermal {{Transport}} across {{Solid Interfaces}} with {{Nanoscale Imperfections}}: {{Effects}} of {{Roughness}}, {{Disorder}}, {{Dislocations}}, and {{Bonding}} on {{Thermal Boundary Conductance}}},
  shorttitle = {Thermal {{Transport}} across {{Solid Interfaces}} with {{Nanoscale Imperfections}}},
  author = {Hopkins, Patrick E.},
  year = 2013,
  month = jan,
  journal = {ISRN Mechanical Engineering},
  volume = {2013},
  pages = {1--19},
  issn = {2090-5130},
  doi = {10.1155/2013/682586},
  urldate = {2026-05-19},
  copyright = {http://creativecommons.org/licenses/by/3.0/},
  langid = {english}
}

@article{jainThermaltransportphonons2016,
  title = {Thermal Transport by Phonons and Electrons in Aluminum, Silver, and Gold from First Principles},
  author = {Jain, Ankit and McGaughey, Alan J. H.},
  year = 2016,
  month = feb,
  journal = {Physical Review B},
  volume = {93},
  number = {8},
  pages = {081206},
  issn = {2469-9950, 2469-9969},
  doi = {10.1103/PhysRevB.93.081206},
  urldate = {2026-11-28},
  copyright = {http://link.aps.org/licenses/aps-default-license},
  langid = {english}
}

@article{jinStudypropertiesvacancies2017,
  title = {Study on the Properties of Vacancies and Phonon Dispersions by the Improved Ones of the Modified Analytic Embedded Atom Method Potentials for {{Al}}, {{Ni}}, and {{Ir}}},
  author = {Jin, Hak-Son and Pak, Jae-Yon and Jong, Yon-Song},
  year = 2017,
  month = apr,
  journal = {Applied Physics A},
  volume = {123},
  number = {4},
  pages = {257},
  issn = {0947-8396, 1432-0630},
  doi = {10.1007/s00339-017-0872-y},
  urldate = {2026-06-09},
  langid = {english}
}

@article{joStructuralMeasurementElectronphonon2022,
  title = {Structural Measurement of Electron-Phonon Coupling and Electronic Thermal Transport across a Metal-Semiconductor Interface},
  author = {Jo, Wonhyuk and Kee, Jungyun and Kim, Kooktea and Landahl, Eric C. and Longbons, Grace and Walko, Donald A. and Wen, Haidan and Lee, Dong Ryeol and Lee, Sooheyong},
  year = 2022,
  month = oct,
  journal = {Scientific Reports},
  volume = {12},
  number = {1},
  pages = {16606},
  issn = {2045-2322},
  doi = {10.1038/s41598-022-20715-5},
  urldate = {2026-05-19},
  langid = {english}
}

@article{junqueraNanoscalesmoothinganalysis2007,
  title = {Nanoscale Smoothing and the Analysis of Interfacial Charge and Dipolar Densities},
  author = {Junquera, Javier and Cohen, Morrel H and Rabe, Karin M},
  year = 2007,
  month = may,
  journal = {Journal of Physics: Condensed Matter},
  volume = {19},
  number = {21},
  pages = {213203},
  issn = {0953-8984, 1361-648X},
  doi = {10.1088/0953-8984/19/21/213203},
  urldate = {2026-06-09}
}

@article{karchinitiocalculationstructural1994,
  title = {{\emph{Ab Initio}} Calculation of Structural and Lattice-Dynamical Properties of Silicon Carbide},
  author = {Karch, K. and Pavone, P. and Windl, W. and Sch{\"u}tt, O. and Strauch, D.},
  year = 1994,
  month = dec,
  journal = {Physical Review B},
  volume = {50},
  number = {23},
  pages = {17054--17063},
  issn = {0163-1829, 1095-3795},
  doi = {10.1103/PhysRevB.50.17054},
  urldate = {2026-06-09},
  copyright = {http://link.aps.org/licenses/aps-default-license},
  langid = {english}
}

@article{klemensThermalconductivitymetals1986,
  title = {Thermal Conductivity of Metals and Alloys},
  author = {Klemens, P. G. and Williams, R. K.},
  year = 1986,
  month = jan,
  journal = {International Materials Reviews},
  volume = {31},
  number = {1},
  pages = {197--215},
  issn = {09506608, 17432804},
  doi = {10.1179/095066086790324294},
  urldate = {2026-11-28},
  langid = {english}
}

@article{kohThermalBoundaryConductance2020,
  title = {Thermal Boundary Conductance across Epitaxial Metal/Sapphire Interfaces},
  author = {Koh, Yee Rui and Shi, Jingjing and Wang, Baiwei and Hu, Renjiu and Ahmad, Habib and Kerdsongpanya, Sit and Milosevic, Erik and Doolittle, W. Alan and Gall, Daniel and Tian, Zhiting and Graham, Samuel and Hopkins, Patrick E.},
  year = 2020,
  month = nov,
  journal = {Physical Review B},
  volume = {102},
  number = {20},
  pages = {205304},
  issn = {2469-9950, 2469-9969},
  doi = {10.1103/PhysRevB.102.205304},
  urldate = {2026-05-19},
  langid = {english}
}

@article{kolpakInterfacestructurefilm2012,
  title = {Interface Structure and Film Polarization in Epitaxial {{SrTiO}} 3 /{{Si}}(001)},
  author = {Kolpak, A. M. and {Ismail-Beigi}, S.},
  year = 2012,
  month = may,
  journal = {Physical Review B},
  volume = {85},
  number = {19},
  pages = {195318},
  issn = {1098-0121, 1550-235X},
  doi = {10.1103/PhysRevB.85.195318},
  urldate = {2026-06-09},
  copyright = {http://link.aps.org/licenses/aps-default-license},
  langid = {english}
}

@article{kresseEfficientiterativeschemes1996,
  title = {Efficient Iterative Schemes for {\emph{Ab Initio}} Total-Energy Calculations Using a Plane-Wave Basis Set},
  author = {Kresse, G. and Furthm{\"u}ller, J.},
  year = 1996,
  month = oct,
  journal = {Physical Review B},
  volume = {54},
  number = {16},
  pages = {11169--11186},
  issn = {0163-1829, 1095-3795},
  doi = {10.1103/PhysRevB.54.11169},
  urldate = {2026-06-09},
  copyright = {http://link.aps.org/licenses/aps-default-license},
  langid = {english}
}

@article{kyrtsosFirstprinciplesstudyimpact2019,
  title = {First-Principles Study of the Impact of the Atomic Configuration on the Electronic Properties of {{Al}} x {{Ga}} 1 - x {{N}} Alloys},
  author = {Kyrtsos, Alexandros and Matsubara, Masahiko and Bellotti, Enrico},
  year = 2019,
  month = jan,
  journal = {Physical Review B},
  volume = {99},
  number = {3},
  pages = {035201},
  issn = {2469-9950, 2469-9969},
  doi = {10.1103/PhysRevB.99.035201},
  urldate = {2026-12-01},
  langid = {english}
}

@article{lambrechtElectronicStructureBonding1991,
  title = {Electronic Structure and Bonding at {{SiC}}/{{AlN}} and {{SiC}}/{{BP}} Interfaces},
  author = {Lambrecht, Walter R. L. and Segall, Benjamin},
  year = 1991,
  month = mar,
  journal = {Physical Review B},
  volume = {43},
  number = {9},
  pages = {7070--7085},
  issn = {0163-1829, 1095-3795},
  doi = {10.1103/PhysRevB.43.7070},
  urldate = {2026-05-19},
  copyright = {http://link.aps.org/licenses/aps-default-license},
  langid = {english}
}

@article{lambropoulosThermalConductivityDielectric1989,
  title = {Thermal Conductivity of Dielectric Thin Films},
  author = {Lambropoulos, J. C. and Jolly, M. R. and Amsden, C. A. and Gilman, S. E. and Sinicropi, M. J. and Diakomihalis, D. and Jacobs, S. D.},
  year = 1989,
  month = nov,
  journal = {Journal of Applied Physics},
  volume = {66},
  number = {9},
  pages = {4230--4242},
  issn = {0021-8979, 1089-7550},
  doi = {10.1063/1.343963},
  urldate = {2026-05-19},
  langid = {english}
}

@article{langTheoryMetalSurfaces1970,
  title = {Theory of {{Metal Surfaces}}: {{Charge Density}} and {{Surface Energy}}},
  shorttitle = {Theory of {{Metal Surfaces}}},
  author = {Lang, N. D. and Kohn, W.},
  year = 1970,
  month = jun,
  journal = {Physical Review B},
  volume = {1},
  number = {12},
  pages = {4555--4568},
  issn = {0556-2805},
  doi = {10.1103/PhysRevB.1.4555},
  urldate = {2026-06-09},
  copyright = {http://link.aps.org/licenses/aps-default-license},
  langid = {english}
}

@article{laviathinfilmbulk2018,
  title = {From Thin Film to Bulk {{3C-SiC}} Growth: {{Understanding}} the Mechanism of Defects Reduction},
  shorttitle = {From Thin Film to Bulk {{3C-SiC}} Growth},
  author = {La Via, F. and Severino, A. and Anzalone, R. and Bongiorno, C. and Litrico, G. and Mauceri, M. and Schoeler, M. and Schuh, P. and Wellmann, P.},
  year = 2018,
  month = may,
  journal = {Materials Science in Semiconductor Processing},
  volume = {78},
  pages = {57--68},
  issn = {13698001},
  doi = {10.1016/j.mssp.2017.12.012},
  urldate = {2026-06-09},
  langid = {english}
}

@article{liEnhancedThermalBoundary2024,
  title = {Enhanced {{Thermal Boundary Conductance}} across {{GaN}}/{{SiC Interfaces}} with {{AlN Transition Layers}}},
  author = {Li, Ruiyang and Hussain, Kamal and Liao, Michael E. and Huynh, Kenny and Hoque, Md Shafkat Bin and Wyant, Spencer and Koh, Yee Rui and Xu, Zhihao and Wang, Yekan and Luccioni, Dorian P. and Cheng, Zhe and Shi, Jingjing and Lee, Eungkyu and Graham, Samuel and Henry, Asegun and Hopkins, Patrick E. and Goorsky, Mark S. and Khan, M.Asif and Luo, Tengfei},
  year = 2024,
  month = feb,
  journal = {ACS Applied Materials \& Interfaces},
  volume = {16},
  number = {6},
  pages = {8109--8118},
  publisher = {American Chemical Society},
  issn = {1944-8244},
  doi = {10.1021/acsami.3c16905}
}

@article{liInelasticphonontransport2022,
  title = {Inelastic Phonon Transport across Atomically Sharp Metal/Semiconductor Interfaces},
  author = {Li, Qinshu and Liu, Fang and Hu, Song and Song, Houfu and Yang, Susu and Jiang, Hailing and Wang, Tao and Koh, Yee Kan and Zhao, Changying and Kang, Feiyu and Wu, Junqiao and Gu, Xiaokun and Sun, Bo and Wang, Xinqiang},
  year = 2022,
  month = aug,
  journal = {Nature Communications},
  volume = {13},
  number = {1},
  pages = {4901},
  issn = {2041-1723},
  doi = {10.1038/s41467-022-32600-w},
  urldate = {2026-06-08},
  langid = {english}
}

@article{linElectronphononcouplingelectron2008,
  title = {Electron-Phonon Coupling and Electron Heat Capacity of Metals under Conditions of Strong Electron-Phonon Nonequilibrium},
  author = {Lin, Zhibin and Zhigilei, Leonid V. and Celli, Vittorio},
  year = 2008,
  month = feb,
  journal = {Physical Review B},
  volume = {77},
  number = {7},
  pages = {075133},
  issn = {1098-0121, 1550-235X},
  doi = {10.1103/PhysRevB.77.075133},
  urldate = {2026-06-09},
  copyright = {http://link.aps.org/licenses/aps-default-license},
  langid = {english}
}

@article{liuElectronicStructuresOptical2010,
  title = {Electronic {{Structures}} and {{Optical Properties}} of {{6H}}- and {{3C-SiC Microstructures}} and {{Nanostructures}} from {{X}}-Ray {{Absorption Fine Structures}}, {{X}}-Ray {{Excited Optical Luminescence}}, and {{Theoretical Studies}}},
  author = {Liu, Lijia and Yiu, Y. M. and Sham, T. K. and Zhang, Liying and Zhang, Yafei},
  year = 2010,
  month = apr,
  journal = {The Journal of Physical Chemistry C},
  volume = {114},
  number = {15},
  pages = {6966--6975},
  issn = {1932-7447, 1932-7455},
  doi = {10.1021/jp100277s},
  urldate = {2026-06-09},
  langid = {english}
}

@article{liuResearchStabilityDifferent2024,
  title = {Research on the {{Stability}} of {{Different Polar Surfaces}} in {{Aluminum Nitride Single Crystals}}},
  author = {Liu, Zhao and Li, Wenliang and Qin, Zuoyan and Jin, Lei and Sun, Zhenhua and Wu, Honglei},
  year = 2024,
  month = mar,
  journal = {Crystals},
  volume = {14},
  number = {4},
  pages = {337},
  issn = {2073-4352},
  doi = {10.3390/cryst14040337},
  urldate = {2026-06-15},
  langid = {english}
}

@article{losegoEffectsChemicalBonding2012,
  title = {Effects of Chemical Bonding on Heat Transport across Interfaces},
  author = {Losego, Mark D. and Grady, Martha E. and Sottos, Nancy R. and Cahill, David G. and Braun, Paul V.},
  year = 2012,
  month = jun,
  journal = {Nature Materials},
  volume = {11},
  number = {6},
  pages = {502--506},
  issn = {1476-1122, 1476-4660},
  doi = {10.1038/nmat3303},
  urldate = {2026-05-19},
  langid = {english}
}

@article{luMetalDielectricThermal2016,
  title = {Metal/Dielectric Thermal Interfacial Transport Considering Cross-Interface Electron-Phonon Coupling: {{Theory}}, Two-Temperature Molecular Dynamics, and Thermal Circuit},
  shorttitle = {Metal/Dielectric Thermal Interfacial Transport Considering Cross-Interface Electron-Phonon Coupling},
  author = {Lu, Zexi and Wang, Yan and Ruan, Xiulin},
  year = 2016,
  month = feb,
  journal = {Physical Review B},
  volume = {93},
  number = {6},
  pages = {064302},
  issn = {2469-9950, 2469-9969},
  doi = {10.1103/PhysRevB.93.064302},
  urldate = {2026-05-19},
  copyright = {http://link.aps.org/licenses/aps-default-license},
  langid = {english}
}

@article{lyeoThermalconductanceinterfaces2006,
  title = {Thermal Conductance of Interfaces between Highly Dissimilar Materials},
  author = {Lyeo, Ho-Ki and Cahill, David G.},
  year = 2006,
  month = apr,
  journal = {Physical Review B},
  volume = {73},
  number = {14},
  pages = {144301},
  issn = {1098-0121, 1550-235X},
  doi = {10.1103/PhysRevB.73.144301},
  urldate = {2026-11-28},
  copyright = {http://link.aps.org/licenses/aps-default-license},
  langid = {english}
}

@book{mahanManyParticlePhysics2000,
  title = {Many-{{Particle Physics}}},
  author = {Mahan, Gerald D.},
  year = 2000,
  publisher = {Springer US},
  address = {Boston, MA},
  doi = {10.1007/978-1-4757-5714-9},
  urldate = {2026-06-09},
  copyright = {http://www.springer.com/tdm},
  isbn = {978-1-4419-3339-3 978-1-4757-5714-9},
  langid = {english}
}

@article{maintzLOBSTERtoolextract2016,
  title = {{{LOBSTER}}: {{A}} Tool to Extract Chemical Bonding from Plane-wave Based {{DFT}}},
  shorttitle = {{{LOBSTER}}},
  author = {Maintz, Stefan and Deringer, Volker L. and Tchougr{\'e}eff, Andrei L. and Dronskowski, Richard},
  year = 2016,
  month = apr,
  journal = {Journal of Computational Chemistry},
  volume = {37},
  number = {11},
  pages = {1030--1035},
  issn = {0192-8651, 1096-987X},
  doi = {10.1002/jcc.24300},
  urldate = {2026-06-09},
  copyright = {http://creativecommons.org/licenses/by-nc-nd/4.0/},
  langid = {english}
}

@article{majumdarRoleElectronPhonon2004,
  title = {Role of Electron--Phonon Coupling in Thermal Conductance of Metal--Nonmetal Interfaces},
  author = {Majumdar, Arun and Reddy, Pramod},
  year = 2004,
  month = jun,
  journal = {Applied Physics Letters},
  volume = {84},
  number = {23},
  pages = {4768--4770},
  issn = {0003-6951, 1077-3118},
  doi = {10.1063/1.1758301},
  urldate = {2026-05-19},
  langid = {english}
}

@article{meyerinitiostudyBaTiO2001,
  title = {{\emph{Ab Initio}} Study of {{BaTiO}} 3 and {{PbTiO}} 3 Surfaces in External Electric Fields},
  author = {Meyer, B. and Vanderbilt, David},
  year = 2001,
  month = may,
  journal = {Physical Review B},
  volume = {63},
  number = {20},
  pages = {205426},
  issn = {0163-1829, 1095-3795},
  doi = {10.1103/PhysRevB.63.205426},
  urldate = {2026-06-09},
  copyright = {http://link.aps.org/licenses/aps-default-license},
  langid = {english}
}

@article{miaoReconstructionsoriginsurface2009,
  title = {Reconstructions and Origin of Surface States on {{AlN}} Polar and Nonpolar Surfaces},
  author = {Miao, M. S. and Janotti, A. and Van De Walle, C. G.},
  year = 2009,
  month = oct,
  journal = {Physical Review B},
  volume = {80},
  number = {15},
  pages = {155319},
  issn = {1098-0121, 1550-235X},
  doi = {10.1103/PhysRevB.80.155319},
  urldate = {2026-06-09},
  copyright = {http://link.aps.org/licenses/aps-default-license},
  langid = {english}
}

@article{monchMetalsemiconductorcontactselectronic1994,
  title = {Metal-Semiconductor Contacts: Electronic Properties},
  shorttitle = {Metal-Semiconductor Contacts},
  author = {M{\"o}nch, Winfried},
  year = 1994,
  month = jan,
  journal = {Surface Science},
  volume = {299--300},
  pages = {928--944},
  issn = {00396028},
  doi = {10.1016/0039-6028(94)90707-2},
  urldate = {2026-06-10},
  copyright = {https://www.elsevier.com/tdm/userlicense/1.0/},
  langid = {english}
}

@article{muHighThermalBoundary2019,
  title = {High {{Thermal Boundary Conductance}} across {{Bonded Heterogeneous GaN}}--{{SiC Interfaces}}},
  author = {Mu, Fengwen and Cheng, Zhe and Shi, Jingjing and Shin, Seongbin and Xu, Bin and Shiomi, Junichiro and Graham, Samuel and Suga, Tadatomo},
  year = 2019,
  month = sep,
  journal = {ACS Applied Materials \& Interfaces},
  volume = {11},
  number = {36},
  pages = {33428--33434},
  issn = {1944-8244, 1944-8252},
  doi = {10.1021/acsami.9b10106},
  urldate = {2026-05-19},
  copyright = {https://doi.org/10.15223/policy-029},
  langid = {english}
}

@article{neugebauerAdsorbatesubstrateadsorbateadsorbateinteractions1992,
  title = {Adsorbate-Substrate and Adsorbate-Adsorbate Interactions of {{Na}} and {{K}} Adlayers on {{Al}}(111)},
  author = {Neugebauer, J{\"o}rg and Scheffler, Matthias},
  year = 1992,
  month = dec,
  journal = {Physical Review B},
  volume = {46},
  number = {24},
  pages = {16067--16080},
  issn = {0163-1829, 1095-3795},
  doi = {10.1103/PhysRevB.46.16067},
  urldate = {2026-06-09},
  copyright = {http://link.aps.org/licenses/aps-default-license},
  langid = {english}
}

@article{nogueraPolaroxidesurfaces2000,
  title = {Polar Oxide Surfaces},
  author = {Noguera, Claudine},
  year = 2000,
  month = aug,
  journal = {Journal of Physics: Condensed Matter},
  volume = {12},
  number = {31},
  pages = {R367-R410},
  issn = {0953-8984, 1361-648X},
  doi = {10.1088/0953-8984/12/31/201},
  urldate = {2026-06-09}
}

@article{northrupAtomicstructurestability1997,
  title = {Atomic Structure and Stability of {{AlN}}(0001) and (00\textsubbar 01) Surfaces},
  author = {Northrup, John E. and Di Felice, R. and Neugebauer, J{\"o}rg},
  year = 1997,
  month = may,
  journal = {Physical Review B},
  volume = {55},
  number = {20},
  pages = {13878--13883},
  issn = {0163-1829, 1095-3795},
  doi = {10.1103/PhysRevB.55.13878},
  urldate = {2026-06-10},
  copyright = {http://link.aps.org/licenses/aps-default-license},
  langid = {english}
}

@article{obrienBondinginducedthermalconductance2013,
  title = {Bonding-Induced Thermal Conductance Enhancement at Inorganic Heterointerfaces Using Nanomolecular Monolayers},
  author = {O'Brien, Peter J. and Shenogin, Sergei and Liu, Jianxiun and Chow, Philippe K. and Laurencin, Danielle and Mutin, P. Hubert and Yamaguchi, Masashi and Keblinski, Pawel and Ramanath, Ganpati},
  year = 2013,
  month = feb,
  journal = {Nature Materials},
  volume = {12},
  number = {2},
  pages = {118--122},
  issn = {1476-1122, 1476-4660},
  doi = {10.1038/nmat3465},
  urldate = {2026-06-09},
  langid = {english}
}

@article{odaStudyintrinsicdefects2013,
  title = {Study of Intrinsic Defects in {{3C-SiC}} Using First-Principles Calculation with a Hybrid Functional},
  author = {Oda, Takuji and Zhang, Yanwen and Weber, William J.},
  year = 2013,
  month = sep,
  journal = {The Journal of Chemical Physics},
  volume = {139},
  number = {12},
  pages = {124707},
  issn = {0021-9606, 1089-7690},
  doi = {10.1063/1.4821937},
  urldate = {2026-12-01},
  langid = {english}
}

@article{osetskyNativeradiationinduced2022,
  title = {Native and Radiation Induced Point Defects in {{AlN}} and {{Sc}}-Doped {{AlN}}},
  author = {Osetsky, Yuri and Du, Mao-Hua and Samolyuk, German and Zinkle, Steven J. and Zarkadoula, Eva},
  year = 2022,
  month = sep,
  journal = {Physical Review Materials},
  volume = {6},
  number = {9},
  pages = {094603},
  issn = {2475-9953},
  doi = {10.1103/PhysRevMaterials.6.094603},
  urldate = {2026-12-01},
  langid = {english}
}

@article{parlinskiFirstPrinciplesDeterminationSoft1997,
  title = {First-{{Principles Determination}} of the {{Soft Mode}} in {{Cubic ZrO}} 2},
  author = {Parlinski, K. and Li, Z. Q. and Kawazoe, Y.},
  year = 1997,
  month = may,
  journal = {Physical Review Letters},
  volume = {78},
  number = {21},
  pages = {4063--4066},
  issn = {0031-9007, 1079-7114},
  doi = {10.1103/PhysRevLett.78.4063},
  urldate = {2026-06-09},
  copyright = {http://link.aps.org/licenses/aps-default-license},
  langid = {english}
}

@article{pengTemperatureDependentMechanicalElectronic2025,
  title = {Temperature-{{Dependent Mechanical}} and {{Electronic Properties}} of {{3C-SiC}}: {{Insights From First-Principles Calculations}}},
  shorttitle = {Temperature-{{Dependent Mechanical}} and {{Electronic Properties}} of {{3C-SiC}}},
  author = {Peng, Jie and Cereceda, David},
  year = 2025,
  month = nov,
  journal = {Journal of Applied Mechanics},
  volume = {92},
  number = {11},
  pages = {111009},
  issn = {0021-8936, 1528-9036},
  doi = {10.1115/1.4069107},
  urldate = {2026-12-01},
  langid = {english}
}

@article{peressiBandengineeringinterfaces1998,
  title = {Band Engineering at Interfaces: Theory and Numerical Experiments},
  shorttitle = {Band Engineering at Interfaces},
  author = {Peressi, M and Binggeli, N and Baldereschi, A},
  year = 1998,
  month = jun,
  journal = {Journal of Physics D: Applied Physics},
  volume = {31},
  number = {11},
  pages = {1273--1299},
  issn = {0022-3727, 1361-6463},
  doi = {10.1088/0022-3727/31/11/002},
  urldate = {2026-06-10}
}

@article{polancoRolecrystalstructure2015,
  title = {Role of Crystal Structure and Junction Morphology on Interface Thermal Conductance},
  author = {Polanco, Carlos A. and Rastgarkafshgarkolaei, Rouzbeh and Zhang, Jingjie and Le, Nam Q. and Norris, Pamela M. and Hopkins, Patrick E. and Ghosh, Avik W.},
  year = 2015,
  month = oct,
  journal = {Physical Review B},
  volume = {92},
  number = {14},
  pages = {144302},
  issn = {1098-0121, 1550-235X},
  doi = {10.1103/PhysRevB.92.144302},
  urldate = {2026-06-09},
  copyright = {http://link.aps.org/licenses/aps-default-license},
  langid = {english}
}

@article{rubioQuasiparticlebandstructure1993,
  title = {Quasiparticle Band Structure of {{AlN}} and {{GaN}}},
  author = {Rubio, Angel and Corkill, Jennifer L. and Cohen, Marvin L. and Shirley, Eric L. and Louie, Steven G.},
  year = 1993,
  month = oct,
  journal = {Physical Review B},
  volume = {48},
  number = {16},
  pages = {11810--11816},
  issn = {0163-1829, 1095-3795},
  doi = {10.1103/PhysRevB.48.11810},
  urldate = {2026-06-09},
  copyright = {http://link.aps.org/licenses/aps-default-license},
  langid = {english}
}

@article{schellingComparisonatomiclevelsimulation2002,
  title = {Comparison of Atomic-Level Simulation Methods for Computing Thermal Conductivity},
  author = {Schelling, Patrick K. and Phillpot, Simon R. and Keblinski, Pawel},
  year = 2002,
  month = apr,
  journal = {Physical Review B},
  volume = {65},
  number = {14},
  pages = {144306},
  issn = {0163-1829, 1095-3795},
  doi = {10.1103/PhysRevB.65.144306},
  urldate = {2026-06-09},
  copyright = {http://link.aps.org/licenses/aps-default-license},
  langid = {english}
}

@article{schultzTheoreticalstudyintrinsic2021,
  title = {Theoretical Study of Intrinsic Defects in Cubic Silicon Carbide 3 {{C}} -{{SiC}}},
  author = {Schultz, Peter A. and Van Ginhoven, Renee M. and Edwards, Arthur H.},
  year = 2021,
  month = may,
  journal = {Physical Review B},
  volume = {103},
  number = {19},
  pages = {195202},
  issn = {2469-9950, 2469-9969},
  doi = {10.1103/PhysRevB.103.195202},
  urldate = {2026-12-01},
  langid = {english}
}

@article{schwoerer-bhningPhononsWurtziteAluminum1999,
  title = {Phonons in {Wurtzite Aluminum Nitride}},
  author = {Schwoerer-B{\"{o}}hning, M. and Macrander, A. T. and Pabst, M. and Pavone, P.},
  year = {1999},
  month = sep,
  journal = {physica status solidi (b)},
  volume = {215},
  number = {1},
  pages = {177--180},
  issn = {0370-1972, 1521-3951},
  doi = {10.1002/(SICI)1521-3951(199909)215:1{\textless}177::AID-PSSB177{\textgreater}3.0.CO;2-8},
  urldate = {2026-06-10},
  langid = {english}
}

@article{sedmidubskyHeatcapacityphonon2009,
  title = {Heat Capacity and Phonon Spectra of {{A IIIN}}: {{Experiment}} and Calculation},
  shorttitle = {Heat Capacity and Phonon Spectra of {{A IIIN}}},
  author = {Sedmidubsk{\'y}, D. and Leitner, J. and Svoboda, P. and Sofer, Z. and Mach{\'a}{\v c}ek, J.},
  year = 2009,
  month = feb,
  journal = {Journal of Thermal Analysis and Calorimetry},
  volume = {95},
  number = {2},
  pages = {403--407},
  issn = {1388-6150, 1572-8943},
  doi = {10.1007/s10973-008-9246-1},
  urldate = {2026-06-09},
  copyright = {http://www.springer.com/tdm},
  langid = {english}
}

@article{sekerbayevEnhancedInterfacialThermal2025,
  title = {Enhanced Interfacial Thermal Conductance across {{Si}}/Defected {{SiC}} Interface},
  author = {Sekerbayev, Kairolla S. and Farzadian, Omid and Abdullaev, Azat and Wang, Yanwei and Utegulov, Zhandos N.},
  year = 2025,
  month = dec,
  journal = {Applied Physics Letters},
  volume = {127},
  number = {26},
  pages = {262203},
  issn = {0003-6951, 1077-3118},
  doi = {10.1063/5.0304881},
  urldate = {2026-05-19},
  langid = {english}
}

@article{singhCompositiondependentbandparameters2026,
  title = {Composition-Dependent k {$\cdot$} p Band Parameters for Wurtzite ({{Al}},{{Ga}}){{N}} Alloys from Density Functional Theory},
  author = {Singh, Amit Kumar and {Gomez-Iglesias}, Alvaro and Schulz, Stefan},
  year = 2026,
  month = sep,
  journal = {Physical Review Applied},
  volume = {26},
  number = {3},
  pages = {034033},
  issn = {2331-7019},
  doi = {10.1103/fk4v-ynth},
  urldate = {2026-12-01},
  langid = {english}
}

@article{slackintrinsicthermalconductivity1987,
  title = {The Intrinsic Thermal Conductivity of {{AIN}}},
  author = {Slack, Glen A. and Tanzilli, R.A. and Pohl, R.O. and Vandersande, J.W.},
  year = 1987,
  month = jan,
  journal = {Journal of Physics and Chemistry of Solids},
  volume = {48},
  number = {7},
  pages = {641--647},
  issn = {00223697},
  doi = {10.1016/0022-3697(87)90153-3},
  urldate = {2026-11-28},
  copyright = {https://www.elsevier.com/tdm/userlicense/1.0/},
  langid = {english}
}

@article{slackThermalConductivityPure1964,
  title = {Thermal {{Conductivity}} of {{Pure}} and {{Impure Silicon}}, {{Silicon Carbide}}, and {{Diamond}}},
  author = {Slack, Glen A.},
  year = 1964,
  month = dec,
  journal = {Journal of Applied Physics},
  volume = {35},
  number = {12},
  pages = {3460--3466},
  issn = {0021-8979, 1089-7550},
  doi = {10.1063/1.1713251},
  urldate = {2026-11-28},
  langid = {english}
}

@article{songEvaluationdiffusemismatch2021,
  title = {Evaluation of the Diffuse Mismatch Model for Phonon Scattering at Disordered Interfaces},
  author = {Song, Qichen and Chen, Gang},
  year = 2021,
  month = aug,
  journal = {Physical Review B},
  volume = {104},
  number = {8},
  pages = {085310},
  issn = {2469-9950, 2469-9969},
  doi = {10.1103/PhysRevB.104.085310},
  urldate = {2026-06-09},
  langid = {english}
}

@article{stedmanDispersionRelationsPhonons1966,
  title = {Dispersion {{Relations}} for {{Phonons}} in {{Aluminum}} at 80 and 300{$^\circ$}{{K}}},
  author = {Stedman, R. and Nilsson, G.},
  year = 1966,
  month = may,
  journal = {Physical Review},
  volume = {145},
  number = {2},
  pages = {492--500},
  issn = {0031-899X},
  doi = {10.1103/PhysRev.145.492},
  urldate = {2026-06-10},
  copyright = {http://link.aps.org/licenses/aps-default-license},
  langid = {english}
}

@article{steinbergCrystalOrbitalHamilton2018,
  title = {The {{Crystal Orbital Hamilton Population}} ({{COHP}}) {{Method}} as a {{Tool}} to {{Visualize}} and {{Analyze Chemical Bonding}} in {{Intermetallic Compounds}}},
  author = {Steinberg, Simon and Dronskowski, Richard},
  year = 2018,
  month = may,
  journal = {Crystals},
  volume = {8},
  number = {5},
  pages = {225},
  issn = {2073-4352},
  doi = {10.3390/cryst8050225},
  urldate = {2026-06-09},
  langid = {english}
}

@article{stengelFirstprinciplesmodelingferroelectric2009,
  title = {First-Principles Modeling of Ferroelectric Capacitors via Constrained Displacement Field Calculations},
  author = {Stengel, Massimiliano and Vanderbilt, David and Spaldin, Nicola A.},
  year = 2009,
  month = dec,
  journal = {Physical Review B},
  volume = {80},
  number = {22},
  pages = {224110},
  issn = {1098-0121, 1550-235X},
  doi = {10.1103/PhysRevB.80.224110},
  urldate = {2026-06-09},
  copyright = {http://link.aps.org/licenses/aps-default-license},
  langid = {english}
}

@article{stockmeierlatticeparameterssilicon2009,
  title = {On the Lattice Parameters of Silicon Carbide},
  author = {Stockmeier, M. and M{\"u}ller, R. and Sakwe, S. A. and Wellmann, P. J. and Magerl, A.},
  year = 2009,
  month = feb,
  journal = {Journal of Applied Physics},
  volume = {105},
  number = {3},
  pages = {033511},
  issn = {0021-8979, 1089-7550},
  doi = {10.1063/1.3074301},
  urldate = {2026-06-09},
  langid = {english}
}

@article{stonerKapitzaConductanceHeat1993,
  title = {Kapitza Conductance and Heat Flow between Solids at Temperatures from 50 to 300 {{K}}},
  author = {Stoner, R. J. and Maris, H. J.},
  year = 1993,
  month = dec,
  journal = {Physical Review B},
  volume = {48},
  number = {22},
  pages = {16373--16387},
  issn = {0163-1829, 1095-3795},
  doi = {10.1103/PhysRevB.48.16373},
  urldate = {2026-05-19},
  copyright = {http://link.aps.org/licenses/aps-default-license},
  langid = {english}
}

@article{swartzThermalBoundaryResistance1989,
  title = {Thermal Boundary Resistance},
  author = {Swartz, E. T. and Pohl, R. O.},
  year = 1989,
  month = jul,
  journal = {Reviews of Modern Physics},
  volume = {61},
  number = {3},
  pages = {605--668},
  issn = {0034-6861},
  doi = {10.1103/RevModPhys.61.605},
  urldate = {2026-05-19},
  copyright = {http://link.aps.org/licenses/aps-default-license},
  langid = {english}
}

@article{taucherFinalStateSimulationsCoreLevel2020,
  title = {Final-{{State Simulations}} of {{Core-Level Binding Energies}} at {{Metal-Organic Hybrid Interfaces}}: {{Artifacts Caused}} by {{Spurious Collective Electrostatic Effects}}},
  shorttitle = {Final-{{State Simulations}} of {{Core-Level Binding Energies}} at {{Metal-Organic Hybrid Interfaces}}},
  author = {Taucher, Thomas C. and Hofmann, Oliver T. and Zojer, Egbert},
  year = 2020,
  month = oct,
  journal = {ACS Omega},
  volume = {5},
  number = {40},
  pages = {25868--25881},
  issn = {2470-1343, 2470-1343},
  doi = {10.1021/acsomega.0c03209},
  urldate = {2026-06-09},
  copyright = {http://pubs.acs.org/page/policy/authorchoice\_ccby\_termsofuse.html},
  langid = {english}
}

@article{tersoffSchottkyBarrierHeights1984,
  title = {Schottky {{Barrier Heights}} and the {{Continuum}} of {{Gap States}}},
  author = {Tersoff, J.},
  year = 1984,
  month = feb,
  journal = {Physical Review Letters},
  volume = {52},
  number = {6},
  pages = {465--468},
  issn = {0031-9007},
  doi = {10.1103/PhysRevLett.52.465},
  urldate = {2026-06-10},
  copyright = {http://link.aps.org/licenses/aps-default-license},
  langid = {english}
}

@article{tianEnhancingphonontransmission2012,
  title = {Enhancing Phonon Transmission across a {{Si}}/{{Ge}} Interface by Atomic Roughness: {{First}}-Principles Study with the {{Green}}'s Function Method},
  shorttitle = {Enhancing Phonon Transmission across a {{Si}}/{{Ge}} Interface by Atomic Roughness},
  author = {Tian, Zhiting and Esfarjani, Keivan and Chen, Gang},
  year = 2012,
  month = dec,
  journal = {Physical Review B},
  volume = {86},
  number = {23},
  pages = {235304},
  issn = {1098-0121, 1550-235X},
  doi = {10.1103/PhysRevB.86.235304},
  urldate = {2026-11-28},
  copyright = {http://link.aps.org/licenses/aps-default-license},
  langid = {english}
}

@article{togoFirstprinciplesphonon2015,
  title = {First Principles Phonon Calculations in Materials Science},
  author = {Togo, Atsushi and Tanaka, Isao},
  year = 2015,
  month = nov,
  journal = {Scripta Materialia},
  volume = {108},
  pages = {1--5},
  issn = {13596462},
  doi = {10.1016/j.scriptamat.2015.07.021},
  urldate = {2026-06-09},
  langid = {english}
}

@article{tungChemicalBondingFermi2000,
  title = {Chemical {{Bonding}} and {{Fermi Level Pinning}} at {{Metal-Semiconductor Interfaces}}},
  author = {Tung, Raymond T.},
  year = 2000,
  month = jun,
  journal = {Physical Review Letters},
  volume = {84},
  number = {26},
  pages = {6078--6081},
  issn = {0031-9007, 1079-7114},
  doi = {10.1103/PhysRevLett.84.6078},
  urldate = {2026-06-10},
  copyright = {http://link.aps.org/licenses/aps-default-license},
  langid = {english}
}

@article{tyuterevNewanalyticalmodel2013,
  title = {New Analytical Model for the Ozone Electronic Ground State Potential Surface and Accurate {\emph{Ab Initio}} Vibrational Predictions at High Energy Range},
  author = {Tyuterev, Vladimir G. and Kochanov, Roman V. and Tashkun, Sergey A. and Holka, Filip and Szalay, P{\'e}ter G.},
  year = 2013,
  month = oct,
  journal = {The Journal of Chemical Physics},
  volume = {139},
  number = {13},
  pages = {134307},
  issn = {0021-9606, 1089-7690},
  doi = {10.1063/1.4821638},
  urldate = {2026-12-01},
  langid = {english}
}

@article{urrehmanFirstprinciplescalculationsinvestigate2022,
  title = {First-Principles Calculations to Investigate Structural, Electronics, Optical and Elastic Properties of {{Sn}}-Based Inorganic {{Halide}}-Perovskites {{CsSnX3}} ({{X}} = {{I}}, {{Br}}, {{Cl}}) for Solar Cell Applications},
  author = {Ur Rehman, Jalil and Usman, Muhammad and Amjid, Sana and Sagir, Muhammad and Bilal Tahir, M. and Hussain, Abid and Alam, Iftikhar and Nazir, Ruqia and Alrobei, Hussein and Ullah, Sami and Ali Assiri, Mohammed},
  year = 2022,
  month = mar,
  journal = {Computational and Theoretical Chemistry},
  volume = {1209},
  pages = {113624},
  issn = {2210271X},
  doi = {10.1016/j.comptc.2022.113624},
  urldate = {2026-12-01},
  langid = {english}
}

@article{vandewalleTheoreticalstudyband1987,
  title = {Theoretical Study of Band Offsets at Semiconductor Interfaces},
  author = {Van De Walle, Chris G. and Martin, Richard M.},
  year = 1987,
  month = may,
  journal = {Physical Review B},
  volume = {35},
  number = {15},
  pages = {8154--8165},
  issn = {0163-1829},
  doi = {10.1103/PhysRevB.35.8154},
  urldate = {2026-06-10},
  copyright = {http://link.aps.org/licenses/aps-default-license},
  langid = {english}
}

@article{wangeffectbiaxialstrain2025,
  title = {The Effect of Biaxial Strain on the Thermoelectric Properties of Two-Dimensional Layered {{MoSe2}}},
  author = {Wang, Chengjiang and Zhang, Pengdi and Li, Yasha and Xie, Feiyang and Liu, Xiangjia and Wang, Xuze},
  year = 2025,
  month = oct,
  journal = {AIP Advances},
  volume = {15},
  number = {10},
  pages = {105002},
  issn = {2158-3226},
  doi = {10.1063/5.0283954},
  urldate = {2026-06-09},
  langid = {english}
}

@article{wangStrongeffectelectronphonon2017,
  title = {Strong Effect of Electron-Phonon Interaction on the Lattice Thermal Conductivity in {{3C-SiC}}},
  author = {Wang, Tianshi and Gui, Zhigang and Janotti, Anderson and Ni, Chaoying and Karandikar, Prashant},
  year = 2017,
  month = aug,
  journal = {Physical Review Materials},
  volume = {1},
  number = {3},
  pages = {034601},
  issn = {2475-9953},
  doi = {10.1103/PhysRevMaterials.1.034601},
  urldate = {2026-06-09},
  copyright = {http://link.aps.org/licenses/aps-default-license},
  langid = {english}
}

@article{wangVASPKITuserfriendlyinterface2021,
  title = {{{VASPKIT}}: {{A}} User-Friendly Interface Facilitating High-Throughput Computing and Analysis Using {{VASP}} Code},
  shorttitle = {{{VASPKIT}}},
  author = {Wang, Vei and Xu, Nan and Liu, Jin-Cheng and Tang, Gang and Geng, Wen-Tong},
  year = 2021,
  month = oct,
  journal = {Computer Physics Communications},
  volume = {267},
  pages = {108033},
  issn = {00104655},
  doi = {10.1016/j.cpc.2021.108033},
  urldate = {2026-06-09},
  langid = {english}
}

@article{woolfsonSolidstatephysics1973,
  title = {{\emph{Solid State Physics 3. }}{{{\emph{Theory}}}}{\emph{ of Lattice Dynamics in the Harmonic Approximation}} by {{A}}. {{A}}. {{Maradudin}}, {{E}}. {{W}}. {{Montroll}}, {{G}}. {{H}}. {{Weiss}} and {{I}}. {{P}}. {{Ipatova}}},
  author = {Woolfson, M. M.},
  year = 1973,
  month = may,
  journal = {Acta Crystallographica Section A},
  volume = {29},
  number = {3},
  pages = {314--314},
  issn = {0567-7394},
  doi = {10.1107/S0567739473000859},
  urldate = {2026-06-10},
  copyright = {http://journals.iucr.org/services/copyrightpolicy.html}
}

@article{wrightElasticpropertieszincblende1997,
  title = {Elastic Properties of Zinc-Blende and Wurtzite {{AlN}}, {{GaN}}, and {{InN}}},
  author = {Wright, A. F.},
  year = 1997,
  month = sep,
  journal = {Journal of Applied Physics},
  volume = {82},
  number = {6},
  pages = {2833--2839},
  issn = {0021-8979, 1089-7550},
  doi = {10.1063/1.366114},
  urldate = {2026-06-09},
  langid = {english}
}

@article{xiaStraincontrolledthermal2024,
  title = {Strain Controlled Thermal Regulator Realized in Two-Dimensional Black and Blue Phosphorene in-Plane Heterostructure},
  author = {Xia, Mingyue and Zhao, Luneng and Chang, Yuan and Liu, Hongsheng and Zhang, Gang and Zhou, Wuxing and Zhao, Jijun and Gao, Junfeng},
  year = 2024,
  month = mar,
  journal = {Physical Review B},
  volume = {109},
  number = {10},
  pages = {104106},
  issn = {2469-9950, 2469-9969},
  doi = {10.1103/PhysRevB.109.104106},
  urldate = {2026-06-09},
  langid = {english}
}

@article{yangRobustSiCcoated2026,
  title = {Robust {{SiC}} Coated {{C}}/{{SiOx}} Composites for High-Performance Lithium Storage},
  author = {Yang, Fan and Yin, Fei and Zhu, Fei and Zheng, Jing and Dong, Lu and Bian, Jiaming and Li, Jian and Wang, Hua and Jiang, Zhouyue and Hu, Ping},
  year = 2026,
  month = may,
  journal = {Journal of Power Sources},
  volume = {674},
  pages = {239772},
  issn = {03787753},
  doi = {10.1016/j.jpowsour.2026.239772},
  urldate = {2026-06-09},
  langid = {english}
}

@article{zhangAtomisticGreensFunction2007,
  title = {The {{Atomistic Green}}'s {{Function Method}}: {{An Efficient Simulation Approach}} for {{Nanoscale Phonon Transport}}},
  shorttitle = {The {{Atomistic Green}}'s {{Function Method}}},
  author = {Zhang, W. and Fisher, T. S. and Mingo, N.},
  year = 2007,
  month = mar,
  journal = {Numerical Heat Transfer, Part B: Fundamentals},
  volume = {51},
  number = {4},
  pages = {333--349},
  issn = {1040-7790, 1521-0626},
  doi = {10.1080/10407790601144755},
  urldate = {2026-11-28},
  langid = {english}
}

@article{zhangDisappearanceferroelectriccritical2014,
  title = {Disappearance of Ferroelectric Critical Thickness in Epitaxial Ultrathin {{BaZr O}} 3 Films},
  author = {Zhang, Yajun and Li, Gui-Ping and Shimada, Takahiro and Wang, Jie and Kitamura, Takayuki},
  year = 2014,
  month = nov,
  journal = {Physical Review B},
  volume = {90},
  number = {18},
  pages = {184107},
  issn = {1098-0121, 1550-235X},
  doi = {10.1103/PhysRevB.90.184107},
  urldate = {2026-06-09},
  copyright = {http://link.aps.org/licenses/aps-default-license},
  langid = {english}
}

@article{zhangImpactbondingenergy2019,
  title = {Impact of Bonding Energy on Thermal Conductance of Metal/Graphene/Metal Interfaces},
  author = {Zhang, Chunwei and Zhou, Hai and Xia, Siwei and Zeng, Yong and Zhan, Yuelin and Zou, Aihua and Wei, Zhiyong and Bi, Kedong},
  year = 2019,
  month = may,
  journal = {Materials Research Express},
  volume = {6},
  number = {8},
  pages = {085015},
  issn = {2053-1591},
  doi = {10.1088/2053-1591/ab185a},
  urldate = {2026-06-09}
}

@article{zhouTwodimensionalarseneneHfNBr2025,
  title = {Two-Dimensional Arsenene/{{HfNBr}} van Der {{Waals}} Heterojunction as Water Splitting Photocatalyst: {{First}}-Principles Predictions},
  shorttitle = {Two-Dimensional Arsenene/{{HfNBr}} van Der {{Waals}} Heterojunction as Water Splitting Photocatalyst},
  author = {Zhou, Bowei and Zhu, Zitao and Sun, Zhengdong and Zhang, Meng and Botella, Romain and Li, Taohai},
  year = 2025,
  month = jan,
  journal = {Computational Materials Science},
  volume = {246},
  pages = {113391},
  issn = {09270256},
  doi = {10.1016/j.commatsci.2024.113391},
  urldate = {2026-06-09},
  langid = {english}
}

%\printbibliography

\end{document}